%% file: main.tex
\PassOptionsToPackage{pdfversion=1.7}{hyperref}
\PassOptionsToPackage{sort}{natbib}
\documentclass[10pt,letterpaper]{survey-preprint}
\usepackage[UTF8,scheme=plain,fontset=fandol,heading=false]{ctex}
\AtBeginDocument{\hypersetup{linkcolor=black,citecolor=black,urlcolor=black}}
\usepackage{array,longtable}
\usepackage{fontawesome5}
\DeclareRobustCommand{\correspondingmark}{\faIcon[regular]{envelope}}
\usepackage{survey-tables}
\input{survey-branding}
\renewcommand{\surveylogo}{%
  \brandmark{30pt}{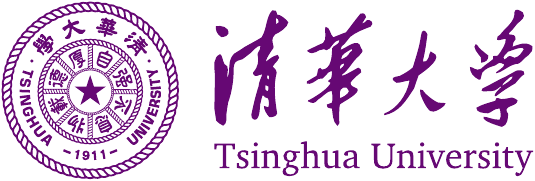}\hfil
  \brandmark{28pt}{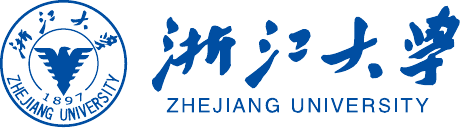}\hfil
  \brandmark{14pt}{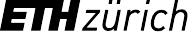}%
}
\setcitestyle{numbers,square,comma}
\hypersetup{pdftitle={Interaction Models: Foundations, Advances, and Opportunities},bookmarksnumbered=true}
\hypersetup{pdfauthor={Chengbin Liang, Borui Kang, Jianan Shi, Yukun Cui, Yueran Zhong, Chunxun Zhang, Qizhen Wang, Hangjie Yuan, Zixiang Zhao, Qi Zhu, Zhijin Qin, Tao Feng, Minlie Huang}}
\newcolumntype{Y}{>{\raggedright\arraybackslash}X}
\title{Interaction Models:\\ Foundations, Advances, and Opportunities}

\author[1,*]{Chengbin Liang}
\author[*,\textdagger]{Borui Kang}
\author[1,*]{Jianan Shi}
\author[\textdagger]{Yukun Cui}
\author[\textdagger]{Yueran Zhong}
\author[\textdagger]{Chunxun Zhang}
\author[\textdagger]{Qizhen Wang}
\author[2]{Hangjie Yuan}
\author[3]{Zixiang Zhao}
\author[4]{Qi Zhu}
\author[1]{Zhijin Qin}
\author[1,\correspondingmark]{Tao Feng}
\author[1,\correspondingmark]{Minlie Huang}

\affiliation[1]{Tsinghua University}
\affiliation[2]{Zhejiang University}
\affiliation[3]{ETH Z\"urich}
\affiliation[4]{LingX Intelligence}
\renewcommand{\contribution}[2][]{\addtolist[#1]{#2}{\contributionlist}{\contributionformat}{\qquad}}
\contribution[*]{Equal contribution.}
\contribution[\textdagger]{Interns at Tsinghua University.}
\contribution[\correspondingmark]{Corresponding Authors}
\resource{\homepagemark}{Project Page}{https://interaction-models.github.io}

\abstract{%

Real-time interaction requires models to continuously process incoming information and adapt their behavior even while speaking or executing tasks. Full-duplex interaction provides the foundation for this capability and raises a central question: When and how should new information influence what a model says and does? Research addressing this question remains fragmented across speech, multimodal, and agentic interaction. This survey brings these research directions together through the unifying lens of full-duplex interaction. The discussion begins with full-duplex speech interaction, examining how models listen while speaking and dynamically manage conversational turns. It then turns to audiovisual perception and generation, which extend the ways models interpret user intentions and express feedback. Agentic interaction goes a step further, enabling models to coordinate ongoing dialogue with task execution as user intentions and task states evolve. Across these settings, we systematically review the underlying architectures, representations, data construction strategies, and training paradigms. An analysis of existing datasets and benchmarks further assesses how well current evaluation protocols capture the temporal dynamics of real-world interaction. Finally, we identify open challenges and outline future research directions toward more natural and proactive real-time interaction and sustained human--AI collaboration.
}

\begin{document}
\patchcmd{\mymaketitle}{\vspace*{-32pt}}{\vspace*{-41pt}}{}{}
\patchcmd{\mymaketitle}{\vspace{11pt}}{\vspace{7pt}}{}{}
\patchcmd{\mymaketitle}{\vspace{10pt}}{\vspace{5pt}}{}{}
\patchcmd{\mymaketitle}{\vspace{10pt}}{\vspace{7pt}}{}{}
\maketitle
\vspace{-4pt}
{\clubpenalty=10000\widowpenalty=10000\setstretch{1.0}\setlength{\parskip}{2.7pt plus .5pt}\setlength{\intextsep}{6pt plus 1pt}\input{01-introduction}\par}

\input{02-model-overview}

\input{03-audio-to-audio}

\input{04-av-to-audio}

\input{05-audiovisual-generation}

\begingroup
\setlength{\parskip}{3.4pt plus .7pt minus .4pt}
\setlength{\intextsep}{6pt plus 1pt}
\setlength{\textfloatsep}{10pt plus 1pt}
\input{06-interactive-agents}
\endgroup

\input{07-datasets-evaluation}

\input{07-open-problems}

\input{09-conclusion}

\bibliographystyle{an-survey}
\bibliography{references,07-additions}

\end{document}

%% file: survey-branding.tex
\newcommand{\surveylogo}{}
\newcommand{\brandmark}[2]{\raisebox{-.5\height}{\includegraphics[height=#1]{#2}}}
\newcommand{\homepagemark}{\faGlobe}
\renewcommand{\resourceformat}[3]{%
  \href{#3}{{\color{metafg}#1\enspace\sffamily\bfseries #2}\quad{\color{tsinghuapurple}\nolinkurl{#3}}}\par}
\renewcommand{\printresources}{%
  \ifdefempty{\resourcelist}{}{%
    \vspace{4pt}%
    {\centering\fontsize{8.5}{10}\selectfont\resourcelist}%
  }%
}
\providecommand{\abstractlist}{}
\definecolor{tsinghuapurple}{HTML}{660874}
\colorlet{tsinghualightpurple}{tsinghuapurple!4!white}
\renewcommand\authorformat[2][]{\mbox{\sffamily #2\textsuperscript{#1}}}
\renewcommand\affiliationformat[2][]{\mbox{\textsuperscript{#1}#2}}
\renewcommand\affiliation[2][]{\addtolist[#1]{#2}{\affiliationlist}{\affiliationformat}{\quad}}

\renewcommand{\mymaketitle}{%
  \begingroup
  \setlength{\parindent}{0pt}%
  \setlength{\parskip}{0pt}%
  \vspace*{-32pt}%
  \ifdefempty{\surveylogo}{}{%
    \noindent\hbox to \linewidth{\hskip 0.04\linewidth\surveylogo\hskip 0.04\linewidth}\par
  }%
  \vspace{5pt}%
  {\color{tsinghuapurple!45!white}\hrule height 0.4pt}%
  \vspace{11pt}%
  {\centering
    {\bfseries\titlelist\setlength{\baselineskip}{20pt}\par}%
    \ifdefempty{\authorlist}{}{%
      \vspace{10pt}%
      \begin{minipage}{\linewidth}
        \centering\fontsize{9.5}{11}\selectfont\authorlist\par
      \end{minipage}\par
    }%
    \ifdefempty{\affiliationlist}{}{%
      \ifdefempty{\authorlist}{\vspace{6pt}}{\vspace{2pt}}%
      {\fontsize{10}{12}\selectfont\affiliationlist\par}%
    }%
    \ifdefempty{\contributionlist}{}{%
      \vspace{1pt}%
      {\fontsize{8}{9}\selectfont\contributionlist\par}%
    }%
  }%
  \ifboolexpr{
    test {\ifdefempty{\abstractlist}} and
    test {\ifdefempty{\resourcelist}} and
    test {\ifdefempty{\metadatalist}}
  }{}{%
    \vspace{10pt}%
    \begin{tcolorbox}[
      enhanced,
      colback=tsinghualightpurple,
      colframe=tsinghuapurple!25!white,
      boxrule=0.4pt,
      arc=6pt,
      left=0.30cm,right=0.30cm,
      top=0.21cm,bottom=0.21cm,
      before skip=0pt,after skip=0.08cm
    ]
      \frenchspacing\setstretch{0.97}\abstractlist\par
      \printresources
      \ifdefempty{\metadatalist}{}{%
        \vspace{0.2cm}%
        \metadatalist\par
      }%
    \end{tcolorbox}
  }%
  \endgroup
  \FloatBarrier
}

%% file: 01-introduction.tex
\section{Introduction}
\label{sec:chapter-1}

\suppressfloats[t]
\begin{figure}[t]
\centering
% Airplane icon from Phosphor Icons (airplane-tilt). License in survey-preprint.cls.
\includegraphics[width=.98\linewidth]{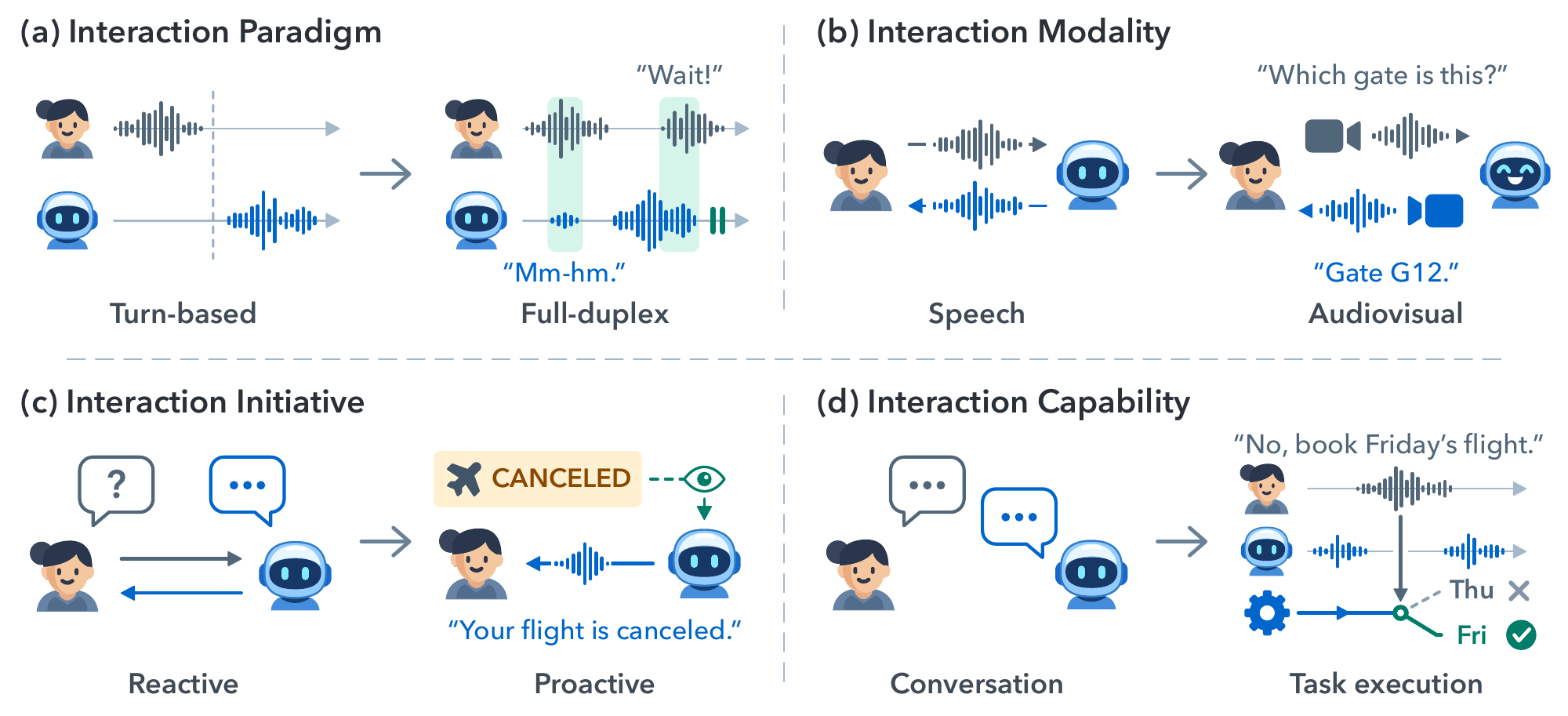}
\caption{Four dimensions of real-time interaction. (a) In full-duplex dialogue, speech can overlap during a brief acknowledgment or an interruption (shaded intervals). (b) The assistant interprets visual cues and responds with speech and facial expressions. (c) An environmental change prompts the assistant to speak first. (d) The user redirects a task in progress through a spoken correction.}
\label{fig:intro}
\end{figure}

OpenAI's GPT-Live-1~\citep{openai2026gptlive1} and the Interaction Models introduced by Thinking Machines Lab (TML) are advancing artificial intelligence (AI) toward more natural and continuous real-time interaction. In particular, TML views interactivity as an intrinsic model capability that should scale alongside intelligence~\citep{tml2026interaction}. In natural conversation, humans listen while speaking and continuously adapt their speech and behavior in response to verbal and nonverbal cues, including facial expressions, gaze, and gestures~\citep{holler2019multimodal}. This continuous process of bidirectional perception and feedback underlies natural human interaction and motivates the development of \textbf{real-time interaction models} centered on full-duplex interaction.

Despite substantial reductions in response latency, conventional interaction paradigms built around large language models (LLMs) remain fundamentally constrained by strict turn taking~\citep{veluri2024syncllm}. \textbf{Full-Duplex Speech Interaction} (Figure~\ref{fig:intro}(a)) lays the foundation for a shift beyond this paradigm. By jointly modeling continuous streams of user and assistant speech, full-duplex models can listen while speaking and dynamically decide when to respond, what to say, and when to yield the floor~\citep{defossez2024moshi}. The central objective of real-time interaction model thus extends beyond reducing response latency to enabling incoming information to shape the interaction as it unfolds.

Human intentions and feedback, however, are often conveyed across multiple modalities. \textbf{Audiovisual \mbox{Interaction}} (Figure~\ref{fig:intro}(b)) extends both the perceptual and expressive capabilities of full-duplex models. On the perception side, Gemini Live Duplex 1 integrates continuous audiovisual input and speech output into a unified streaming framework, allowing the model to observe the user and the surrounding environment while speaking~\citep{google2026duplex}. On the expression side, Duo extends speech generation to audiovisual behavior by jointly generating speech and video~\citep{avduo}. Vision enriches the model's understanding of user intentions and dynamic environments~\citep{chen2026avdialog}, while visual expression enables continuous feedback through facial expressions, gaze, and gestures~\citep{avellsa}. This expansion introduces additional challenges for real-time interaction. Models must integrate cross-modal cues that arrive at different times while maintaining temporal and semantic coherence across linguistic content, vocal delivery, and nonverbal behavior~\citep{qwen2025qwen3omni,avwan}.

Another emerging capability of real-time interaction models is \textbf{Proactive Interaction} (Figure~\ref{fig:intro}(c)), in which models independently decide whether and when to initiate an interaction. Such decisions may be prompted by salient events in the environment, the user's current conversational state, or changes in task status~\citep{wang2026jarvis,li2026amphionlive}. Evaluations on LiveAV-Bench show that Gemini Live Duplex 1 is less likely to issue timely and accurate alerts about visual events when the user is speaking~\citep{escobar2026liveavbench}. This performance gap highlights the close interplay between continuous perception, proactive decision-making, and full-duplex turn management.

\textbf{Interactive Task Execution} (Figure~\ref{fig:intro}(d)) further extends full-duplex interaction from information exchange to sustained human–AI collaboration. External tasks typically unfold over longer timescales than immediate conversational feedback, and their objectives and constraints may evolve as the interaction progresses. Models must therefore reason, invoke tools, and execute tasks concurrently with real-time dialogue, adapting their plans to the latest user feedback and task progress~\citep{li2026amphionlive,wang2026jarvis}. Systems such as GPT-Live and Skydive provide early demonstrations of this capability~\citep{openai2026gptlive,openai2026sky}. Full-duplex interaction in this setting requires continuous coordination between conversational decisions and external actions.

Together, these research directions raise a fundamental question for real-time interaction models: \emph{When and how should incoming information influence what a model says and does?} Yet research on this question remains fragmented across speech, multimodal, and agentic interaction~\citep{ji2024wavchat,lu2026speaking,wang2026auditoryreview,qu2025toollearning}. A unified framework for understanding how these capabilities relate to and build upon one another is still lacking. In this survey, we systematically review real-time interaction models through the unifying lens of full-duplex interaction. We first examine how model architectures, representations, data construction strategies, and training paradigms support different interaction capabilities. We then review existing datasets and evaluation benchmarks, assessing the extent to which current evaluation protocols capture real-world interaction behaviors. Finally, we identify key challenges and outline future research directions toward more natural and proactive real-time interaction and sustained human–AI collaboration.

%% file: 02-model-overview.tex
\clearpage
\section{Overview of Interaction Models}
\label{sec:chapter-2}

\begin{figure}[!htb]
  \centering
  \leavevmode\input{02-timeline-links}%
  \includegraphics[width=\linewidth]{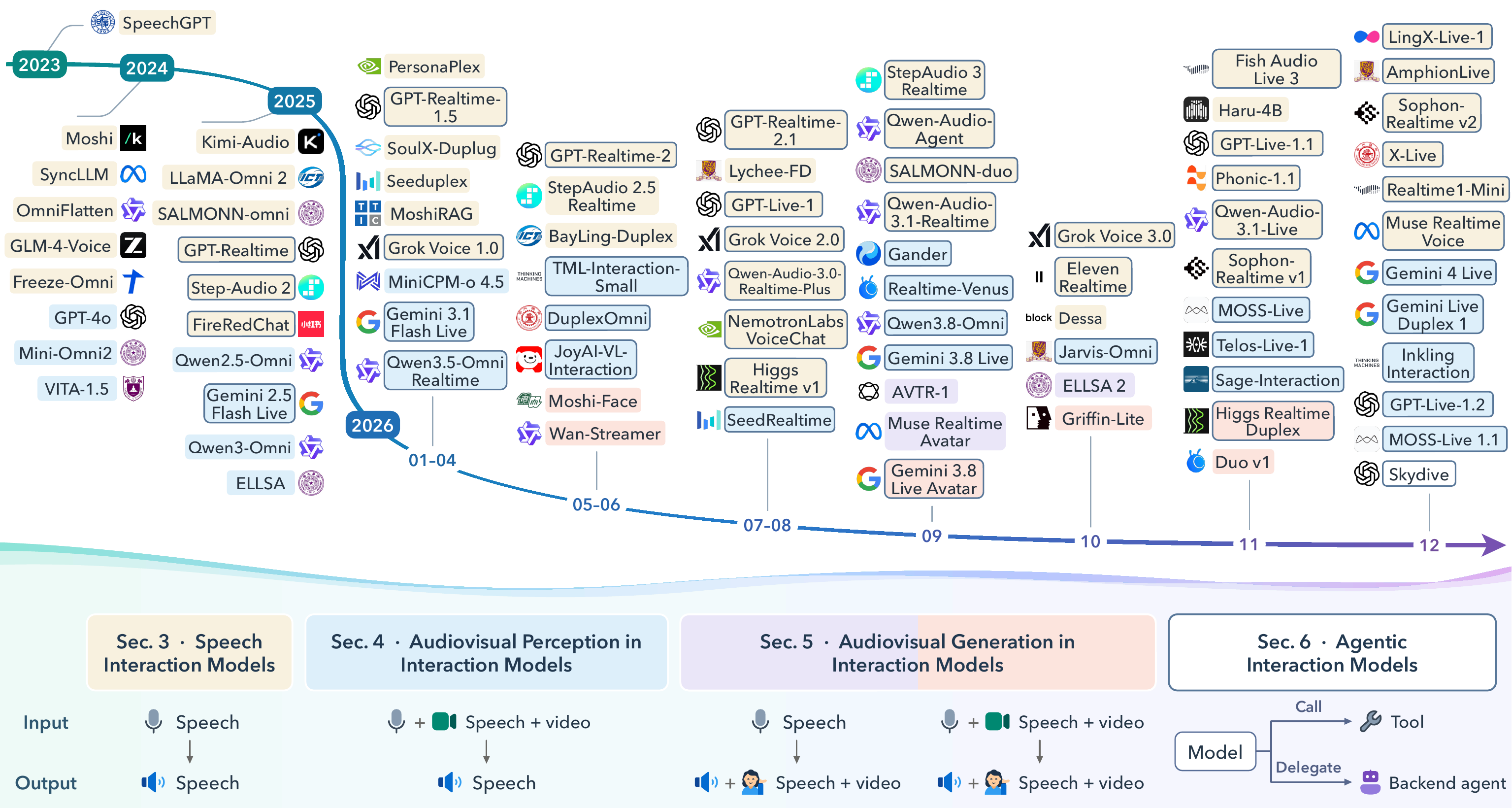}
  \caption{Evolution of interaction models. Fill colors indicate input and output modalities, and outlines mark models that call tools directly or delegate tasks.}
  \label{fig:ch2-timeline}
\end{figure}
\FloatBarrier

To understand how interaction models adapt to incoming information, we first consider what they can perceive and how they can respond.
Speech is the common interface across the interaction models.
Among the models illustrated in Figure~\ref{fig:ch2-timeline}, video first appears as an input in 2024~\citep{openai2024gpt4o} and as an output in 2026~\citep{avavtr,avduo,avwan}.
Depending on whether video is present in the input and output, we distinguish four configurations.
All four are represented among the models released in the second half of 2026.
Each configuration can support agentic interaction through tool use or task delegation.

\Needspace{5\baselineskip}\noindent\textbf{Speech Interaction Models.}
Speech interaction models take speech input and generate speech responses.
In traditional turn-based dialogue, the system waits for the user to finish before replying~\citep{veluri2024syncllm}.
Full-duplex interaction models continue listening while speaking.
Turn-taking can be controlled by a separate module or learned as part of a unified model.
FireRedChat uses an explicit controller to decide when to speak or yield the floor~\citep{chen2025fireredchat}, whereas Moshi learns turn-taking as part of speech generation by modeling both speakers' audio streams in parallel~\citep{defossez2024moshi}.

\Needspace{5\baselineskip}\noindent\textbf{Audiovisual Perception in Interaction Models.}
In audiovisual speech interaction, models process both audio and video to generate speech responses~\citep{xu2025qwen25omni,qwen2025qwen3omni}.
Visual information serves two roles in dialogue.
It helps resolve what the user is referring to, whether the relevant evidence is still in view or appeared earlier in the video~\citep{orantqing2026gander,yao2026joyai}.
It also guides turn-taking~\citep{yao2026joyai,tml2026inkling}.
In full-duplex dialogue, models such as GPT-Live-1.2 continue to look and listen while speaking~\citep{huang2026duplexomni,google2026duplex,openai2026gptlive12}.
They must distinguish events that warrant speaking up or revising a reply from changes that should leave the conversation uninterrupted~\citep{escobar2026liveavbench,wang2026jarvis,orantqing2026gander}.

\Needspace{5\baselineskip}\noindent\textbf{Audiovisual Generation in Interaction Models.}
Interaction models can generate synchronized speech and video during real-time interaction.
Some systems use the assistant's speech to drive an avatar's facial movements~\citep{avavtr}, while others generate speech and video jointly~\citep{avduo,avwan}.
Visual feedback can extend beyond the avatar.
In interactive world models such as Duo~\citep{avduo}, the shared virtual scene evolves in response to the user's actions and instructions.
In full-duplex interaction, the assistant continues to process user input while generating speech and video.
For conversational avatars, visual feedback can continue even after the assistant yields the floor.
When interrupted, an avatar may stop speaking and halt the corresponding lip movements while continuing to acknowledge the user through facial expressions or gestures~\citep{avellsa,avavtr}.

\Needspace{8\baselineskip}\noindent\textbf{Agentic Interaction Models.}
Agentic interaction models coordinate dialogue with task execution.
Users can follow the progress of a task and revise their instructions while it is underway.
In full-duplex interaction, interrupting a spoken response does not necessarily imply that the underlying task should stop.
The system must determine how the user's latest instructions affect ongoing actions~\citep{wang2026jarvis}.
The conversational frontend can invoke tools directly~\citep{nvidia2026voicechat} or delegate a task to a backend agent that plans and executes it~\citep{li2026amphionlive}.
\mbox{Skydive}~\citep{openai2026sky} combines real-time interaction with computer use.
It continues to listen to the user and monitor the screen as it clicks and types, allowing users to guide its actions by voice.
\par\vspace{\baselineskip}

%% file: 02-timeline-links.tex
% The link overlay preserves clickable model labels when XeLaTeX embeds the figure.
% Artwork coordinates are converted to percentages of the displayed image width.
\begingroup
\setlength{\unitlength}{.01\linewidth}%
\setlength{\XeTeXLinkMargin}{0pt}%
\newcommand{\timelineTarget}[2]{\XeTeXLinkBox{\phantom{\rule{#1\unitlength}{#2\unitlength}}}}%
\newcommand{\timelineURL}[5]{\put(#1,#2){\href{#5}{\timelineTarget{#3}{#4}}}}%
\newcommand{\timelineSection}[5]{\put(#1,#2){\hyperref[#5]{\timelineTarget{#3}{#4}}}}%
\begin{picture}(0,0)%
\timelineURL{5.956322}{51.105868}{8.323579}{1.679989}{https://aclanthology.org/2023.findings-emnlp.1055/}%
\timelineURL{4.085428}{43.469556}{5.574506}{1.680002}{https://github.com/kyutai-labs/moshi}%
\timelineURL{2.138168}{41.102300}{7.521766}{1.680002}{https://arxiv.org/abs/2409.15594}%
\timelineURL{0.878176}{38.735045}{8.781758}{1.680002}{https://arxiv.org/abs/2410.17799}%
\timelineURL{0.305454}{36.367789}{9.354480}{1.680002}{https://github.com/zai-org/GLM-4-Voice}%
\timelineURL{0.649087}{34.000533}{9.010847}{1.679989}{https://proceedings.mlr.press/v267/wang25aw.html}%
\timelineURL{3.245433}{31.633277}{6.414501}{1.679989}{https://openai.com/index/hello-gpt-4o/}%
\timelineURL{0.954540}{29.266022}{8.705394}{1.679989}{https://arxiv.org/abs/2410.11190}%
\timelineURL{2.481801}{26.898766}{7.178133}{1.679989}{https://github.com/MiG-NJU/VITA}%
\timelineURL{12.981729}{43.240480}{8.438123}{1.679976}{https://arxiv.org/abs/2504.18425}%
\timelineURL{10.729018}{40.873224}{10.690835}{1.679976}{https://arxiv.org/abs/2505.02625}%
\timelineURL{10.079931}{38.505969}{11.339921}{1.679976}{https://arxiv.org/abs/2505.17060}%
\timelineURL{11.798101}{36.079530}{9.621751}{1.679976}{https://openai.com/index/introducing-gpt-realtime/}%
\timelineURL{12.447187}{33.593907}{8.972665}{1.679989}{https://github.com/stepfun-ai/Step-Audio2}%
\timelineURL{12.409007}{31.167468}{9.010845}{1.679989}{https://arxiv.org/abs/2509.06502}%
\timelineURL{11.416284}{28.800212}{10.003568}{1.679989}{https://qwenlm.github.io/blog/qwen2.5-omni/}%
\timelineURL{13.516271}{25.476536}{7.903581}{2.558161}{https://blog.google/innovation-and-ai/models-and-research/google-deepmind/google-gemini-updates-io-2025/}%
\timelineURL{12.256279}{23.030979}{9.163573}{1.679989}{https://arxiv.org/abs/2509.17765}%
\timelineURL{15.005351}{20.663723}{6.414501}{1.679989}{https://proceedings.iclr.cc/paper_files/paper/2026/hash/6d8af672c0bca7a4be6f0cd0d229c05c-Abstract-Conference.html}%
\timelineURL{23.519835}{48.219344}{8.552668}{1.679989}{https://huggingface.co/nvidia/personaplex-7b-v1}%
\timelineURL{23.519835}{45.086533}{10.003568}{2.558161}{https://developers.openai.com/api/docs/models/gpt-realtime-1.5}%
\timelineURL{23.519835}{42.831933}{9.583574}{1.679989}{https://arxiv.org/abs/2603.14877}%
\timelineURL{23.519835}{40.655583}{7.559951}{1.679989}{https://seed.bytedance.com/en/blog/introducing-seed-full-duplex-speech-llm-attentive-listening-robust-interference-suppression-enabling-more-natural-interaction}%
\timelineURL{23.519835}{38.479232}{8.170851}{1.679989}{https://proceedings.mlr.press/v306/chien26b.html}%
\timelineURL{23.519835}{36.243711}{9.774479}{1.679976}{https://docs.grok.com/developers/release-notes}%
\timelineURL{23.519835}{34.008165}{10.156296}{1.680002}{https://huggingface.co/openbmb/MiniCPM-o-4_5}%
\timelineURL{23.519835}{30.875406}{7.827217}{2.558161}{https://blog.google/innovation-and-ai/technology/developers-tools/build-with-gemini-3-1-flash-live/}%
\timelineURL{23.519835}{27.664385}{10.003568}{2.558161}{https://qwen.ai/blog?id=qwen3.5-omni}%
\timelineURL{34.172493}{42.345125}{10.576290}{1.679976}{https://openai.com/index/advancing-voice-intelligence-with-new-models-in-the-api/}%
\timelineURL{34.172493}{39.212327}{9.430839}{2.558148}{https://www.stepfun.com/news/stepaudio-2-5-realtime}%
\timelineURL{34.172493}{37.016885}{10.614467}{1.679976}{https://arxiv.org/abs/2606.14528}%
\timelineURL{34.172493}{33.884009}{11.339917}{2.558161}{https://thinkingmachines.ai/blog/interaction-models/}%
\timelineURL{34.172493}{31.570278}{8.819934}{1.679989}{https://arxiv.org/abs/2606.09186}%
\timelineURL{34.172493}{28.378323}{7.941762}{2.558174}{https://arxiv.org/abs/2606.14777}%
\timelineURL{34.172493}{26.123685}{8.247212}{1.679989}{https://arxiv.org/abs/2606.21970}%
\timelineURL{34.172493}{23.947334}{9.850840}{1.679989}{https://arxiv.org/abs/2606.25041}%
\timelineURL{46.046955}{43.567001}{10.003561}{2.558161}{https://developers.openai.com/api/docs/models/gpt-realtime-2.1}%
\timelineURL{46.046955}{41.312297}{7.941762}{1.680002}{https://aclanthology.org/2026.acl-long.419/}%
\timelineURL{46.046955}{39.076776}{8.361756}{1.679989}{https://openai.com/index/introducing-gpt-live/}%
\timelineURL{46.046955}{36.782072}{9.774473}{1.679976}{https://docs.grok.com/developers/release-notes}%
\timelineURL{46.046955}{33.590065}{9.850833}{2.558161}{https://help.aliyun.com/zh/model-studio/qwen-audio-3-0-realtime-plus}%
\timelineURL{46.046955}{30.379045}{10.003561}{2.558161}{https://arxiv.org/abs/2609.21967}%
\timelineURL{46.046955}{27.168024}{8.53}{2.558161}{https://www.boson.ai/blog/higgs-realtime}%
\timelineURL{46.046955}{24.854150}{9.163567}{1.679989}{https://seed.bytedance.com/en/blog/seedrealtime-audio-visual-full-duplex-llm-released-toward-omni-modal-natural-interaction}%
\timelineURL{56.623239}{46.861969}{8.514490}{2.558161}{https://arxiv.org/abs/2609.14005}%
\timelineURL{56.623239}{43.650948}{9.163573}{2.558174}{https://arxiv.org/abs/2609.25195}%
\timelineURL{56.623239}{41.337113}{10.690835}{1.680002}{https://arxiv.org/abs/2609.34247}%
\timelineURL{56.623239}{38.145223}{9.239941}{2.558161}{https://arxiv.org/abs/2609.25176}%
\timelineURL{56.623239}{35.831349}{6.299956}{1.679976}{https://arxiv.org/abs/2609.08977}%
\timelineURL{56.623239}{33.536632}{10.385385}{1.679989}{https://github.com/inclusionAI/Realtime-Venus}%
\timelineURL{56.623239}{31.241915}{10.003568}{1.680002}{https://www.alibabacloud.com/help/en/model-studio/qwen3-8-omni-flash-realtime}%
\timelineURL{56.623239}{28.947210}{10.347201}{1.679989}{https://blog.google/innovation-and-ai/models-and-research/gemini-models/new-gemini-dialogue-models/}%
\timelineURL{56.623239}{26.711676}{6.758134}{1.679989}{https://arxiv.org/abs/2609.22913}%
\timelineURL{56.623239}{23.638010}{9.927207}{2.558161}{https://research.meta.ai/blog/bringing-your-muse-to-life}%
\timelineURL{56.623239}{20.486251}{8.438123}{2.558174}{https://blog.google/innovation-and-ai/models-and-research/gemini-models/gemini-3-8-live-with-live-avatar/}%
\timelineURL{67.886802}{37.041700}{9.812656}{1.679976}{https://grok.com/news/grok-voice-3}%
\timelineURL{67.886802}{33.849797}{6.987223}{2.558161}{https://elevenlabs.io/docs/overview/capabilities/eleven-realtime}%
\timelineURL{67.886802}{31.595094}{5.307234}{1.680002}{https://block.xyz/dessa}%
\timelineURL{67.886802}{29.359573}{8.667212}{1.679976}{https://arxiv.org/abs/2610.23804}%
\timelineURL{67.886802}{27.124039}{7.178128}{1.679989}{https://arxiv.org/abs/2610.21452}%
\timelineURL{67.886802}{24.947688}{8.323572}{1.679989}{https://www.tavus.io/griffin}%
\timelineURL{78.310364}{47.602695}{10.385378}{2.558161}{https://fish.audio/blog/introducing-live-3/}%
\timelineURL{78.310364}{45.348095}{6.949039}{1.679989}{https://github.com/higurashi-ai/Haru}%
\timelineURL{78.310364}{43.112561}{9.201751}{1.679989}{https://developers.openai.com/api/docs/changelog}%
\timelineURL{78.310364}{40.817857}{7.674489}{1.679989}{https://phonic.ai/blog/phonic-1-1}%
\timelineURL{78.310364}{37.625798}{9.163573}{2.558174}{https://www.alibabacloud.com/help/en/model-studio/qwen-audio-3-1-live}%
\timelineURL{78.310364}{34.414791}{8.399940}{2.558161}{https://github.com/adventists-ai/sophon-realtime}%
\timelineURL{78.310364}{32.101007}{8.323579}{1.679989}{https://huggingface.co/blog/OpenMOSS-Team/moss-live}%
\timelineURL{78.310364}{29.806303}{8.590845}{1.679976}{https://teloslab.com/research/introducing-telos-live-1}%
\timelineURL{78.310364}{27.511586}{10.576290}{1.679989}{https://github.com/InternLM/Sage-Interaction}%
\timelineURL{78.310364}{24.319527}{9.927201}{2.558161}{https://www.boson.ai/blog/higgs-realtime-duplex}%
\timelineURL{78.310364}{22.064992}{5.994500}{1.679976}{https://arxiv.org/abs/2611.15131}%
\timelineURL{89.573921}{50.176145}{9.125390}{1.679989}{https://lingx.cn/live.html}%
\timelineURL{89.573921}{47.881441}{9.278124}{1.679989}{https://github.com/AmphionTeam/AmphionLive}%
\timelineURL{89.573921}{44.689382}{8.399940}{2.558174}{https://arxiv.org/abs/2612.12517}%
\timelineURL{89.573921}{42.375664}{5.879962}{1.679989}{https://arxiv.org/abs/2612.14829}%
\timelineURL{89.573921}{40.080946}{10.270847}{1.679989}{https://github.com/fishaudio/fish-realtime}%
\timelineURL{89.573921}{36.888992}{9.927207}{2.558174}{https://research.meta.ai/blog/muse-realtime-voice}%
\timelineURL{89.573921}{34.575170}{9.392662}{1.679989}{https://aistudio.google.com/docs/models/gemini-4-live}%
\timelineURL{89.573921}{31.383124}{8.552674}{2.558161}{https://blog.google/innovation-and-ai/models-and-research/gemini-models/gemini-live-duplex-1/}%
\timelineURL{89.573921}{28.172090}{7.941762}{2.558174}{https://thinkingmachines.ai/news/inkling-interaction/}%
\timelineURL{89.573921}{25.858320}{9.201757}{1.679989}{https://openai.com/index/introducing-gpt-live-1-2/}%
\timelineURL{89.573921}{23.563603}{10.118112}{1.680002}{https://www.moss.cn/models/moss-live}%
\timelineURL{89.573921}{21.268899}{6.719950}{1.679989}{https://openai.com/index/meet-skydive/}%
\timelineSection{5.752688}{7.763448}{13.592632}{5.039961}{sec:chapter-3}%
\timelineSection{20.210770}{7.763448}{23.978017}{5.039961}{sec:chapter-4}%
\timelineSection{45.003323}{7.763448}{31.461598}{5.039961}{sec:chapter-5}%
\timelineSection{77.330367}{7.763448}{21.636216}{5.039961}{sec:chapter-6}%
\end{picture}%
\endgroup%

%% file: 03-audio-to-audio.tex
\section{Speech Interaction Models}
\label{sec:chapter-3}

\begin{figure}[!htb]
  \centering
  \includegraphics[width=.76\linewidth]{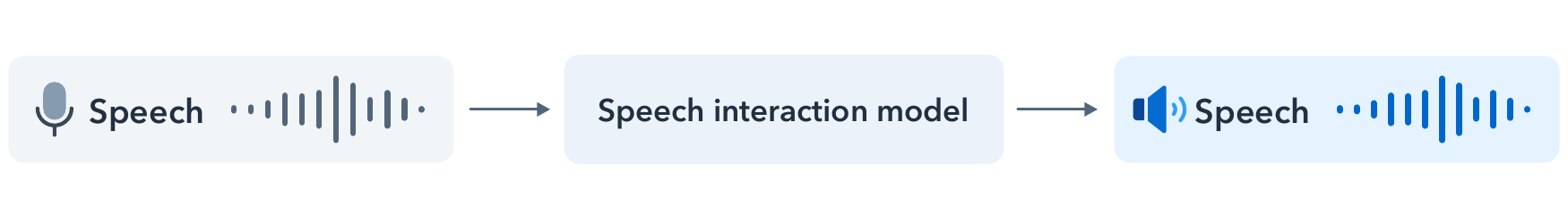}
  \caption{Input and output of a speech interaction model.}
  \label{fig:ch3-overview}
\end{figure}

Speech interaction models support spoken dialogue (audio to audio, Figure~\ref{fig:ch3-overview}). In real-time full-duplex dialogue, the assistant listens while speaking and uses the user's feedback to decide whether to continue, pause, or revise its reply~\citep{lu2026speaking}. We examine how architectures and speech representations support these decisions (Section~\ref{sec:3-1}), how models learn them from dialogue data (Section~\ref{sec:3-2}), and how benchmarks assess conversational interaction and reasoning over spoken input (Section~\ref{sec:3-3}).

\subsection{Model Architectures and Speech Representations}
\label{sec:3-1}

Real-time full-duplex dialogue requires both low latency and \emph{listening while speaking}. Even in a half-duplex system, where the user and assistant take turns, streaming recognition and synthesis can shorten the wait between turns. A full-duplex system must also process user speech during playback~\citep{lu2026speaking}. The architecture determines where user feedback enters the system, and the speech representations determine which cues it retains.

\subsubsection{Architectures for Spoken Dialogue}
\label{sec:3-1-1}

\begin{figure}[!htb]
  \centering
  \includegraphics[width=\linewidth]{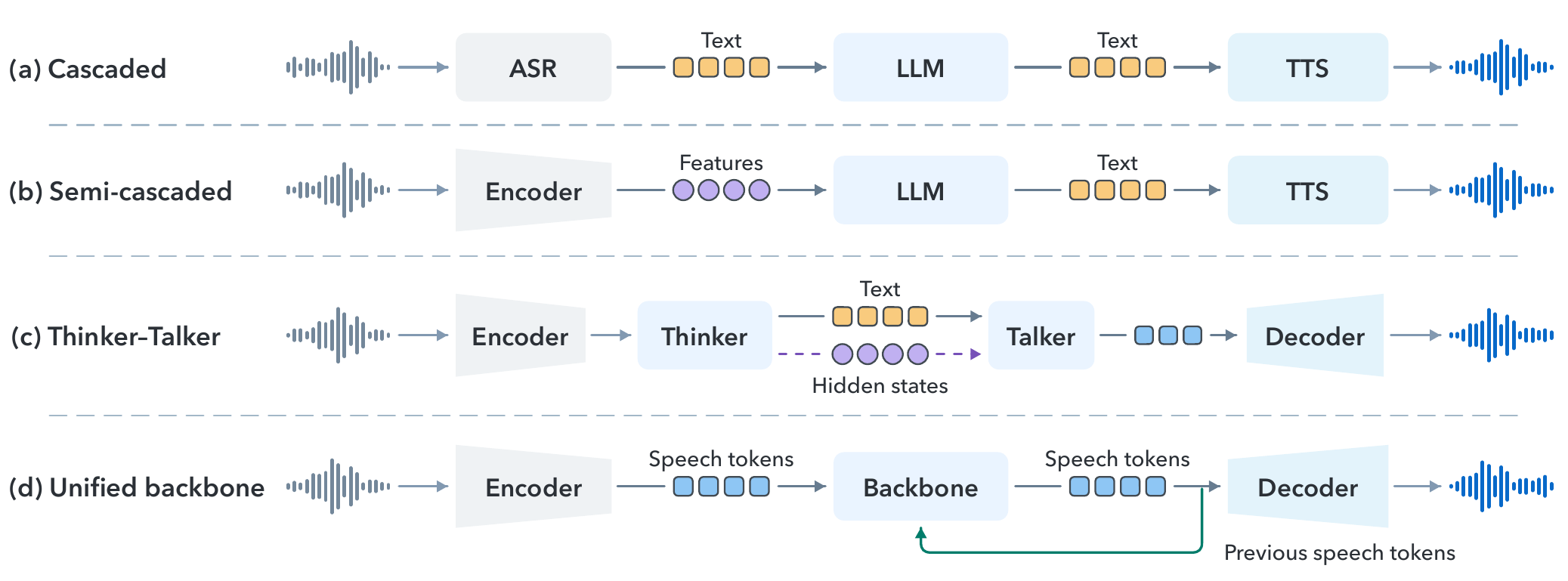}
  \caption{Architectures for spoken dialogue. Squares denote discrete text or speech tokens and circles denote continuous features or hidden states. Interaction history is not shown separately. In~(d), the feedback arrow returns the assistant's previous speech tokens to the backbone.}
  \label{fig:ch3-speech-architectures}
\end{figure}

Figure~\ref{fig:ch3-speech-architectures} compares three architectures for spoken dialogue, with two variants of the cascade in panels~(a) and~(b)~\citep{wang2026auditoryreview}. For each architecture, we trace how speech from the user can affect a reply already in progress.

\noindent\textbf{Cascaded and semi-cascaded architectures.}
The two variants differ in what the LLM receives. In the cascade shown in Figure~\ref{fig:ch3-speech-architectures}(a), an automatic speech recognition (ASR) system supplies a transcript~\citep{ji2024wavchat}. In the semi-cascaded variant~(b), an adapter maps the speech encoder's output into the LLM's input space. These features can retain pauses and intonation that a transcript omits. In both cases, the LLM generates text for a text-to-speech (TTS) system.

FireRedChat also uses the user's speech to guide synthesis in its semi-cascaded variant. The same external controller handles turn-taking in both variants. It pauses playback when it detects speech from the target user and uses an end-of-turn detector to decide when to respond~\citep{chen2025fireredchat}.

\medskip\noindent\textbf{Thinker--Talker architectures.}
The Thinker formulates the reply and the Talker generates speech. The information passed to the Talker varies across models. In Qwen2.5-Omni, shown in Figure~\ref{fig:ch3-speech-architectures}(c), the Talker predicts speech tokens from the Thinker's hidden states and the embeddings of its output text tokens. A decoder converts the speech tokens into a waveform~\citep{xu2025qwen25omni}. The AmphionLive-1.0 models serve as speech frontends for AmphionLive. Their Talker receives only the Thinker's text stream. During playback, a separate head analyzes incoming speech every 80~ms to decide whether to yield the floor. If the assistant yields, the system clears the Talker's playback buffer~\citep{li2026amphionlive}.

\medskip\noindent\textbf{Unified-backbone architectures.}
In Figure~\ref{fig:ch3-speech-architectures}(d), the backbone models user and assistant speech on a shared timeline. In Moshi, the Mimi codec encodes user speech and decodes the assistant's predicted speech tokens. As it speaks, Moshi uses incoming user speech and its own previous output to predict its next audio frame. The two streams can thus overlap without explicit turn boundaries. A time-aligned text stream guides speech generation~\citep{defossez2024moshi}.

An external controller, as in FireRedChat, is one way to manage turn-taking. Lychee-FD instead learns turn-taking alongside text generation and speech synthesis. The three tasks share the lower layers of the model and have separate upper layers~\citep{liu2026lycheefd}.

\subsubsection{Speech Input and Output Representations}
\label{sec:3-1-2}

Speech input and output can use different representations. On the input side, word choice, stress, and intonation help the model infer the user's intent. On the output side, the decoder needs enough detail to synthesize intelligible speech with natural prosody. Full-duplex models must also preserve the relative timing of the two speech streams.

\noindent\textbf{Input representations.}
The language model can receive continuous speech features or discrete units. Realtime1-Mini projects the speech encoder's continuous features into the language model's embedding space~\citep{cheng2026realtime1}. An alternative is to quantize the features into discrete units. Collapsing repeated units shortens the sequence but obscures how long each unit lasted. SyncLLM inserts periodic markers to preserve the approximate timing of the two streams~\citep{veluri2024syncllm}. Kimi-Audio combines both forms by aligning continuous acoustic features with discrete semantic units in time and fusing the features with the unit embeddings~\citep{kimiteam2025audio}.

\medskip\noindent\textbf{Output representations.}
Speech generators can predict either discrete speech tokens or continuous vectors for subsequent decoding into a waveform. Discrete tokens vary in how much acoustic detail they retain. Fun-Audio-Chat predicts semantic tokens that primarily encode linguistic content and adds speaker information during synthesis~\citep{tongyi2025funaudiochat}. Moshi predicts a set of codebook indices for each frame. The first codebook primarily captures linguistic content, while the others encode details such as timbre and prosody~\citep{defossez2024moshi}. TASTE2 predicts a continuous speech vector for each text token. It then converts chunks of these aligned pairs into discrete speech tokens for streaming synthesis~\citep{chen2026taste2}.

A lower frame rate gives the backbone fewer time steps to process for the same utterance. Fun-Audio-Chat runs its backbone at 5~Hz and uses a refinement head to predict speech tokens at 25~Hz, retaining finer timing for synthesis~\citep{tongyi2025funaudiochat}.

Aligning the two streams reveals when the user speaks over the assistant. To decide whether to continue or yield, the model must learn to distinguish an acknowledgment from an interruption in context.

\subsection{Training Data and Methods}
\label{sec:3-2}

Speech interaction models must learn to give accurate replies at the right time. Turn-based training specifies who speaks next. In full-duplex dialogue, the assistant must decide when to speak, wait, or yield the floor as the conversation unfolds. We examine how models learn these decisions and how the training data capture the timing of both speakers' utterances.

\subsubsection{Training for Full-Duplex Dialogue}
\label{sec:3-2-1}

We distinguish four stages by their objectives. Initial cross-modal alignment and fine-tuning on turn-based dialogue prepare the model to answer spoken requests. Full-duplex adaptation introduces concurrent listening and speaking, and behavioral alignment refines turn-taking. Some models combine several objectives in one stage~\citep{wang2026covoaudio}. Across these stages, we examine when full-duplex supervision begins, how models retain language and reasoning abilities, and how they learn to take or yield the floor in context.

\begin{figure}[!htb]
  \centering
  \includegraphics[width=\linewidth]{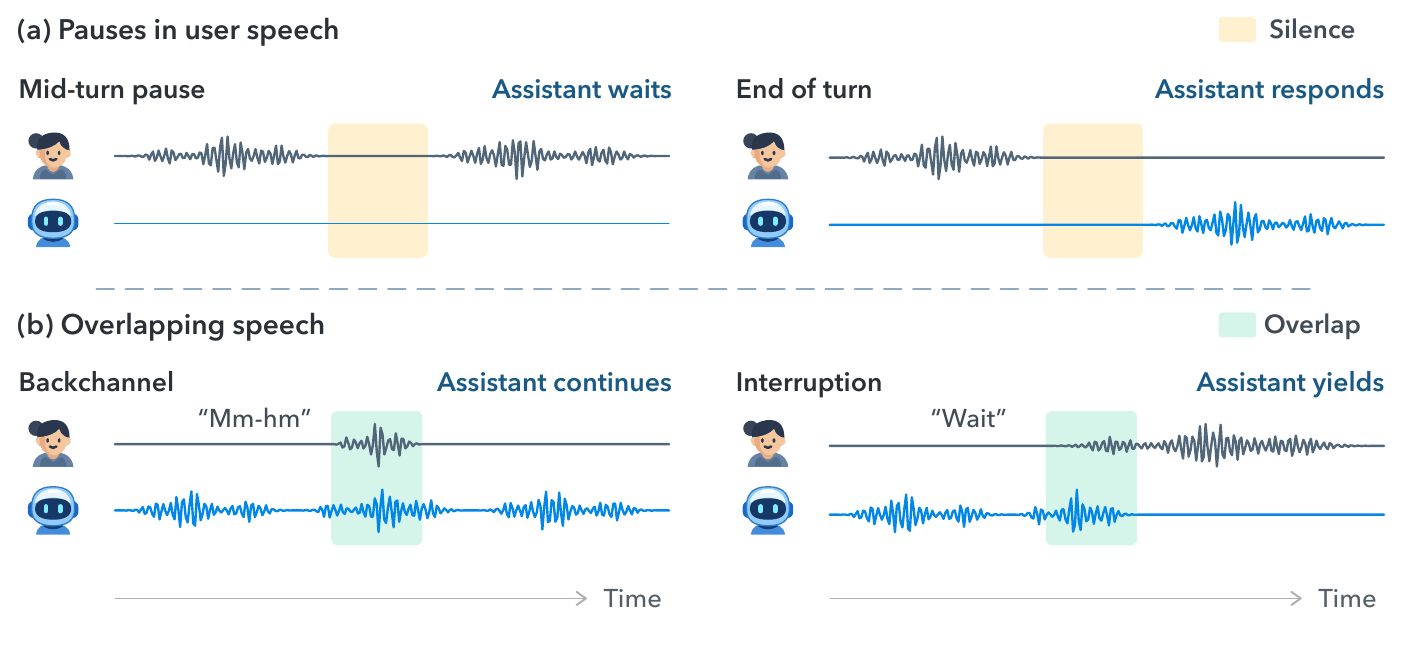}
  \caption{Turn-taking in full-duplex dialogue. (a)~Pauses of equal length can occur within an utterance or at the end of a turn. (b)~Both backchannels and interruptions can overlap the assistant's speech. The schematic waveforms show relative timing for the user (top) and the assistant (bottom).}
  \label{fig:ch3-duplex-training}
\end{figure}

\noindent\textbf{Training stages and supervision.}
The two pauses in Figure~\ref{fig:ch3-duplex-training}(a) are equally long, yet only one marks the end of a turn. Training schedules differ in when they first provide supervision for this distinction. Covo-Audio includes full-duplex dialogues in pretraining. A single round of fine-tuning on a mixture of half- and full-duplex examples then yields Covo-Audio-Chat-FD~\citep{wang2026covoaudio}. During mid-training, StepAudio~3 Realtime combines streaming speech recognition, voice activity detection, and utterance completeness prediction to distinguish mid-turn pauses from turn endings~\citep{lin2026stepaudio3}. D2 starts with a half-duplex model. It preserves the order of turns but shifts their start and end times to create gaps and overlaps for fine-tuning~\citep{chang2026d2}.

\medskip\noindent\textbf{Capability preservation.}
When acoustic and semantic tasks share parameters, adapting a model to speech can impair its language and reasoning abilities~\citep{liu2026lycheefd}. Freeze-Omni keeps the language model backbone fixed~\citep{wang2025freezeomni}. Fun-Audio-Chat allows the weights to change, then interpolates between pretrained and fine-tuned weights before full-duplex adaptation~\citep{tongyi2025funaudiochat}.

Lychee-FD limits which layers the tasks share (Section~\ref{sec:3-1-1}). Removing this separation reduced mean accuracy from 46.2\% to 27.6\% across three spoken question-answering benchmarks scored on reply transcripts~\citep{liu2026lycheefd}. In Qwen-Audio-3.1-Realtime, distillation draws on two models with complementary roles. A text teacher guides reasoning, while a frozen audio reference model helps preserve sensitivity to tone of voice~\citep{alibaba2026qwenaudio}.

\medskip\noindent\textbf{Turn-taking alignment.}
Alignment teaches the assistant to choose when to take, hold, or yield the floor in response to the user's cues. DuplexPO learns from human conversations when to take the floor and when to offer a brief acknowledgment, or \emph{backchannel}~\citep{li2026duplexpo}. F-Actor uses instructions to control how frequently the assistant produces backchannels or initiates interruptions during a dialogue~\citep{zufle2026factor}. When the user speaks over the assistant, the appropriate action depends on the user's intent, as Figure~\ref{fig:ch3-duplex-training}(b) illustrates. The window likelihood objective encourages the assistant to continue speaking through a backchannel and to yield the floor when interrupted~\citep{hu2026window}.

When a user interrupts, \emph{stop latency} runs from the onset of the interruption until the assistant stops speaking. \emph{Response latency} runs from the end of the user's utterance until the assistant begins its next reply. BayLing-Duplex constructs preference pairs by delaying only the onset or offset of the assistant's speech in the dispreferred example. On a synthetic interruption test, mean stop latency fell from 1.51~s after supervised fine-tuning (SFT) to 1.10~s after preference optimization~\citep{fang2026bayling}. \citet{ohashi2026interactivity} reward both short response latency and high reply quality.

\subsubsection{Dialogue Data Construction}
\label{sec:3-2-2}

\begin{figure}[!htb]
  \centering
  \includegraphics[width=\linewidth]{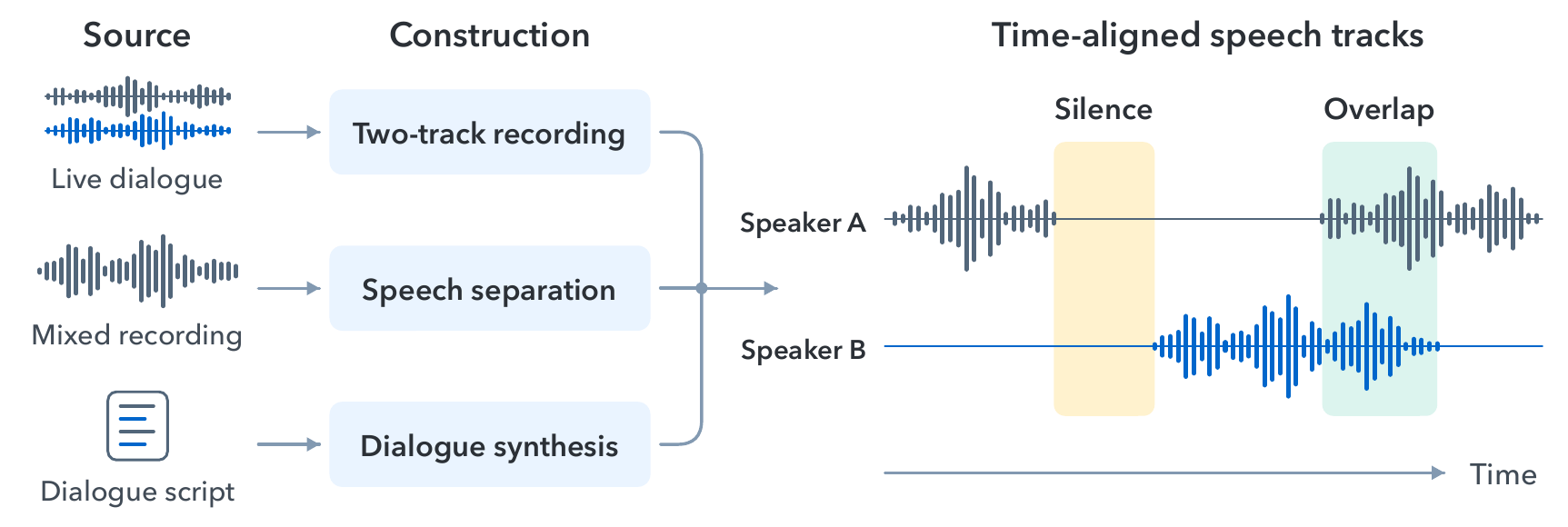}
  \caption{Construction of full-duplex dialogue data. The aligned tracks on the right show when one speaker talks, when both speak, and when both are silent.}
  \label{fig:ch3-duplex-data}
\end{figure}

Full-duplex training requires a record of what each speaker said and when. Turn order alone leaves open whether a brief acknowledgment came during a pause or overlapped the other speaker's words. The aligned tracks in Figure~\ref{fig:ch3-duplex-data} can be recorded directly, recovered from a mixed recording, or synthesized. Section~\ref{review:sec:7-1} compares signals and annotations across datasets.

\noindent\textbf{Multitrack recording.}
Separate tracks preserve how the speakers time their responses to each other. Participants may converse freely~\citep{zhou2026duplexdatasets} or improvise from assigned roles~\citep{avseamless}. For more control over which events occur, HumDial uses scripts that prompt actors to interrupt, give backchannels, and pause mid-utterance~\citep{wang2026humdial}.

\medskip\noindent\textbf{Speech separation.}
Reusing podcasts and interviews can expand a training corpus. The difficulty is recovering both voices when they overlap. During post-training, Moshi simulates two tracks with complementary masks. At most one track contains speech at any instant, so the procedure removes all overlap~\citep{defossez2024moshi}. DuplexChat-Pipe separates and restores both voices, yielding approximately 415,000 hours of dialogue~\citep{nakata2026duplexchat}.

Separation can cut short a backchannel or create spurious overlap when one voice leaks into both tracks. Kezek measures both short-response retention and leakage between tracks~\citep{karl2026kezek}.

\medskip\noindent\textbf{Dialogue synthesis.}
Synthesis lets researchers choose the number of speakers~\citep{wang2026multitalk} and schedule interruptions and backchannels. In \mbox{DuplexDrama}, the current speaker's voice fades out after an interruption but continues through a backchannel~\citep{guo2026duplexdrama}.

A script can also fix the words while leaving the timing open. In Agentic-DuplexGen, two models listen to each other and decide at each frame whether to speak or wait. The authors compared the gaps and overlaps at turn boundaries with those in the PriMock57 recordings. The two models reproduced the observed distribution more closely than baselines that joined utterances at fixed or random intervals~\citep{wang2026agenticduplexgen}. Synthetic dialogues can extend the range of training scenarios~\citep{roy2026personaplex}, while human conversations provide a reference for refining turn timing~\citep{li2026duplexpo}.

Two assistants can give the same correct answer, yet only one may have waited for the user to finish. An untimed transcript hides this difference from the evaluator.

\subsection{Evaluation of Speech Interaction Models}
\label{sec:3-3}

Evaluating full-duplex dialogue requires knowing what the assistant had heard when it responded. We first review how benchmarks assess instruction following, turn-taking, and responses to user corrections. We then examine how speech perception and response timing affect the evaluation of reasoning over spoken input. Section~\ref{sec:6-3-1} covers tool use and task success. Sections~\ref{review:sec:7-2} and~\ref{review:sec:7-3} compare benchmark coverage and evaluation protocols, respectively.

\subsubsection{Conversational Interaction}
\label{sec:3-3-1}

A single reply can show whether the assistant followed a spoken instruction. Judging when the assistant took or yielded the floor requires the timing of both speakers' utterances. Later turns reveal whether the assistant consistently applies a user's correction.

\noindent\textbf{Single-turn instruction following.}
A spoken instruction may specify both what to say and how to say it. VoiceBench assesses instruction following from the text of the reply~\citep{chen2026voicebench}. S2S-Arena compares two spoken replies directly, including how well each conveys the requested tone or emotion~\citep{jiang2026s2sarena}.

\medskip\noindent\textbf{Real-time turn-taking.}
As a listener, the assistant must decide whether to wait, backchannel, or take the floor. Full-Duplex-Bench (FDB) measures the \emph{takeover rate}, counting neither silence nor a backchannel alone as a takeover~\citep{avfullbench}. During pauses within a user's turn, a lower rate indicates fewer premature interruptions. At turn endings, a short response latency can mask a low takeover rate because the latency estimate excludes missed turns. FDB also reports backchannel frequency and uses Jensen--Shannon divergence to compare the distributions of backchannel timing in model and human responses~\citep{avfullbench}.

Reducing premature interruptions can delay appropriate responses. On a synthetic pause test, Qwen3-Omni-D2 refrained from interrupting in 21.3\% of cases with 80~ms speech chunks and 61.6\% with 1,040~ms chunks. Response latency at ordinary turn transitions rose from 0.52 to 1.38~s~\citep{chang2026d2}.

An assistant that yields to every interruption may also stop unnecessarily at a backchannel. In a closed-loop test on the Chinese subset of HumDial-FDBench~\citep{wang2026humdial}, \citet{hu2026window} injected recorded cues of both kinds. They scored the next two seconds only if the assistant was still speaking when the cue began. With window likelihood training, Lychee-FD's yield rate for interruptions rose from 85.3\% to 95.9\%. Its false stop rate for backchannels fell from 50.5\% to 12.8\%.

\medskip\noindent\textbf{Multi-turn correction handling.}
In the Voice Editing task of Audio MultiChallenge, the model receives a fixed multi-turn history. The final reply is scored on whether it incorporates the user's correction~\citep{gosai2026audiomultichallenge}. The Correction task in FDB~v2 tests whether the change persists. An automated examiner adapts each follow-up question to the assistant's preceding reply~\citep{lin2026fdb2}.

\subsubsection{Reasoning over Spoken Input}
\label{sec:3-3-2}

A well-timed reply can still be wrong. The assistant may have misheard a premise or drawn the wrong conclusion from it. Evaluators must also distinguish when the assistant starts speaking from when it gives its answer.

\noindent\textbf{Linguistic content and prosodic cues.}
For logic and mathematics problems fully specified by their wording, the same question in text provides a baseline~\citep{hillsmith2024bigbenchaudio,yan2025urobench}. A drop in accuracy with spoken input can reflect errors in speech perception as well as in reasoning.

In StressTest, a plain transcript omits the decisive cue. The same speaker reads the same sentence with stress on different words. The model must identify the stressed words and infer how the shift in emphasis changes the intended meaning~\citep{yosha2026stresstest}.

\medskip\noindent\textbf{Answer accuracy and latency.}
Sophon-Realtime~v2 can start reasoning during a pause and discard the result if the user resumes speaking~\citep{jin2026speakearly}. It can also begin a reply before reaching a conclusion.

On Big Bench Audio, Sophon-Realtime~v2 achieved 98.1\% accuracy when it finished reasoning before speaking (\emph{Think first}). In the \emph{Full} configuration, it continued reasoning while speaking and used a policy to decide when to state its answer. Accuracy was 97.6\%. The two latency measures moved in opposite directions. Measured from the end of the question, median time to first sound fell from 5.58 to 1.22~s, while median time to the spoken answer rose from 5.6 to 12.5~s~\citep{jin2026speakearly}.

Words, prosody, and timing can convey much of a user's intent, but some references depend on what the user is looking at or pointing to. The next section examines how models align speech with visual cues to resolve such references and decide when to respond.

%% file: 04-av-to-audio.tex
\section{Audiovisual Perception in Interaction Models}
\label{sec:chapter-4}
\begin{figure}[!htb]
  \centering
  \includegraphics[width=.82\linewidth]{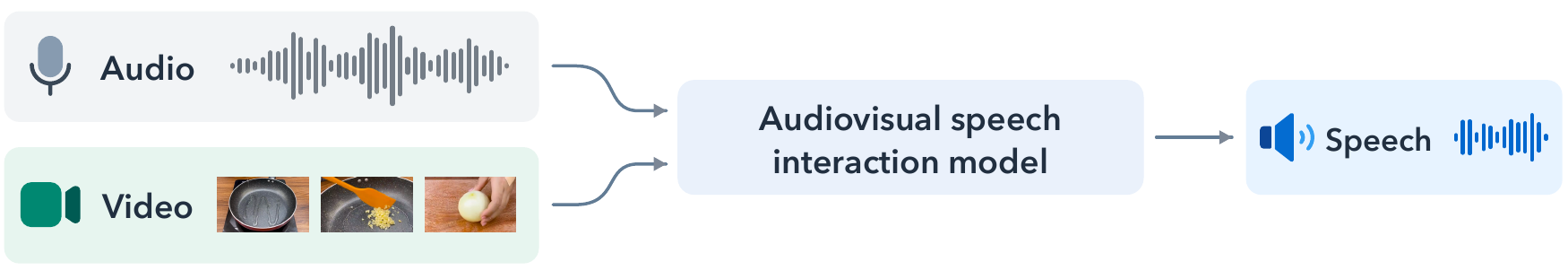}
  \caption{Input and output of an audiovisual speech interaction model.}
  \label{fig:av-overview}
\end{figure}

We consider interaction models that take audio and video as input and respond in speech (Figure~\ref{fig:av-overview}).
Compared with audio-only models, audiovisual models can use additional visual information to resolve ambiguous references in user utterances and determine the appropriate time to respond.
In full-duplex interaction, models can also adapt or interrupt an ongoing response based on changes in the visual scene~\citep{huang2026duplexomni,escobar2026liveavbench}.
This section reviews the main architectures for audiovisual speech interaction (Section~\ref{sec:4-1}), interaction data construction and training strategies (Section~\ref{sec:4-2}), and benchmarks for audiovisual understanding and real-time interaction (Section~\ref{sec:4-3}).

\subsection{Model Architectures and Audiovisual Representations}
\label{sec:4-1}

In audiovisual speech interaction, visual information helps models interpret user intent and determine when to respond.
A key modeling challenge is that user utterances and related visual events may occur at different times, and the scene may continue to change as the model speaks.
Models therefore need to align audio and video in time, retain relevant interaction history, and adapt the content and timing of their responses to the evolving audiovisual context.
We first discuss the role of user speech and visual events in the decision to initiate or interrupt a response (Section~\ref{sec:4-1-1}).
Section~\ref{sec:4-1-2} then traces the flow of information from audiovisual input to spoken output across three architectural families.
Finally, we compare these architectures in terms of visual encoding and compression, temporal alignment, audiovisual fusion, and memory (Section~\ref{sec:4-1-3}).

\subsubsection{Audiovisual Turn-Taking}
\label{sec:4-1-1}
\begin{figure}[!htb]
  \centering
  \includegraphics[width=.923\linewidth]{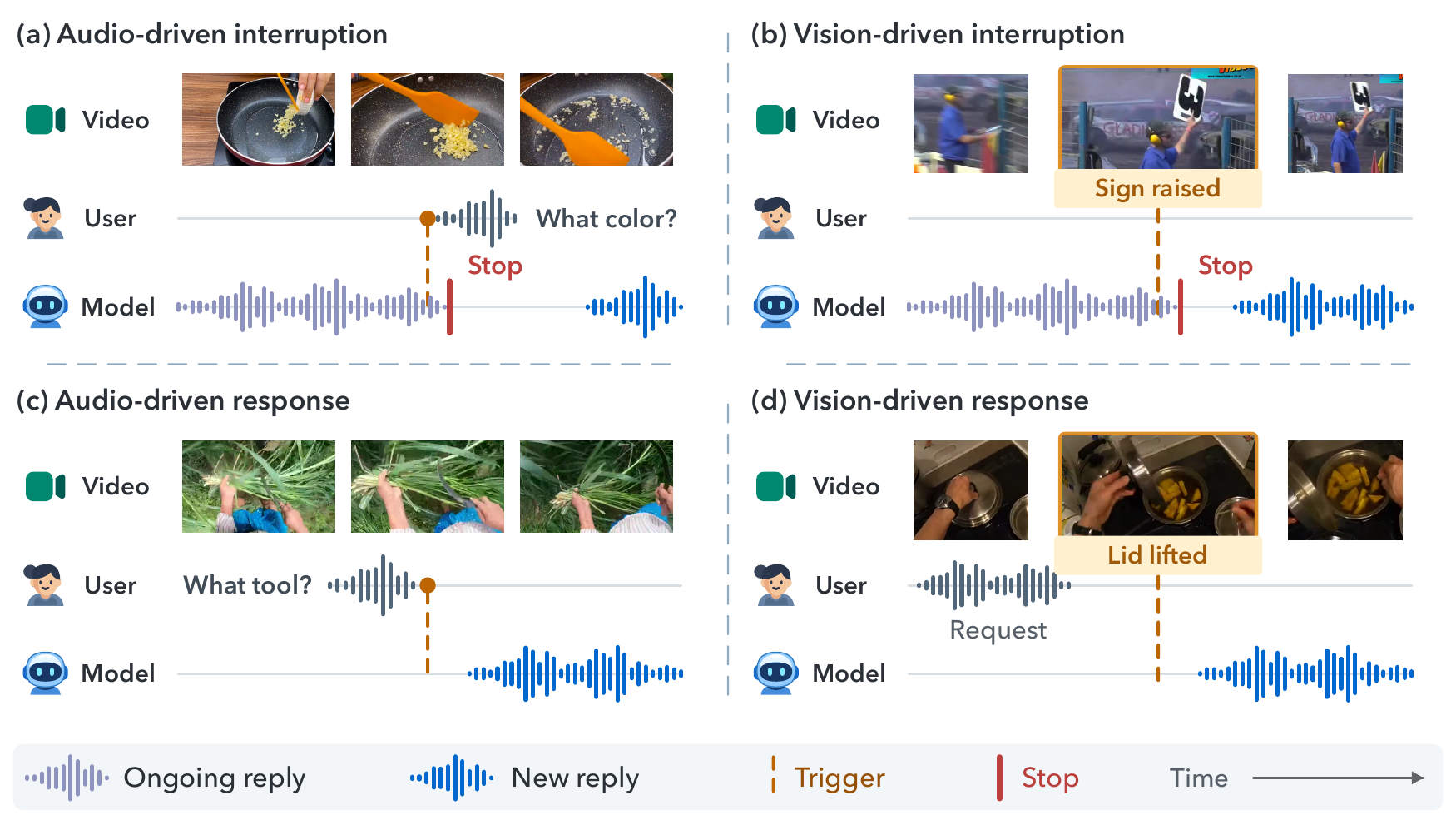}
  \caption{Audiovisual turn-taking.
  The model interrupts its response to let the user speak~(a) or to report a visual event~(b).
  It starts speaking when the user finishes a question~(c) or a specified event occurs~(d).}
  \label{fig:av-turn-taking}
\end{figure}

As discussed in Section~\ref{sec:3-1}, the user and the model take turns speaking in half-duplex interaction, whereas full-duplex models can listen while speaking.
With visual input, a response can also be triggered by an event in the scene, even when the user says nothing further.
For models that continue to process video while speaking, visual events can also trigger an interruption of an ongoing response.
Therefore, we distinguish four representative interaction scenarios based on the model's current state (speaking or silent) and the trigger modality (audio or visual) in Figure~\ref{fig:av-turn-taking}.

\noindent\textbf{Interrupting an ongoing response.}
When the user interjects with a new request, the model can stop speaking and yield the floor (Figure~\ref{fig:av-turn-taking}(a)).
A visual event can interrupt a response without a change of speaker.
For example, the model may break off an explanation to report an event the user asked it to watch for (Figure~\ref{fig:av-turn-taking}(b)).
A change in the scene may also invalidate the current response.
Jarvis-Omni, the audiovisual variant of Jarvis~\citep{wang2026jarvis}, checks the visual evidence before and during playback.
If the evidence no longer supports the response, the system cancels it before playback or stops it mid-utterance.

\medskip\noindent\textbf{Initiating a response.}
If the scene already provides enough information to answer a question, the model can respond as soon as the user finishes speaking (Figure~\ref{fig:av-turn-taking}(c)).
When the user asks to be notified of an event, the event itself determines when to respond (Figure~\ref{fig:av-turn-taking}(d)).
JoyAI-VL-Interaction~\citep{yao2026joyai}, for example, monitors incoming video frames and alerts the user when it detects the specified event.

\subsubsection{Architectures for Audiovisual Speech Interaction}
\label{sec:4-1-2}

In a turn-based exchange, a general-purpose multimodal model can base its reply on the audio and video available when the user finishes speaking.
In full-duplex interaction, however, the user may make a new request or the visual scene may change while the model is speaking (Figure~\ref{fig:av-turn-taking}).
The model must therefore continue processing audiovisual input during speech generation and playback to revise the remainder of its response or interrupt an ongoing utterance.

\begin{figure}[!htb]
  \centering
  \includegraphics[width=\linewidth]{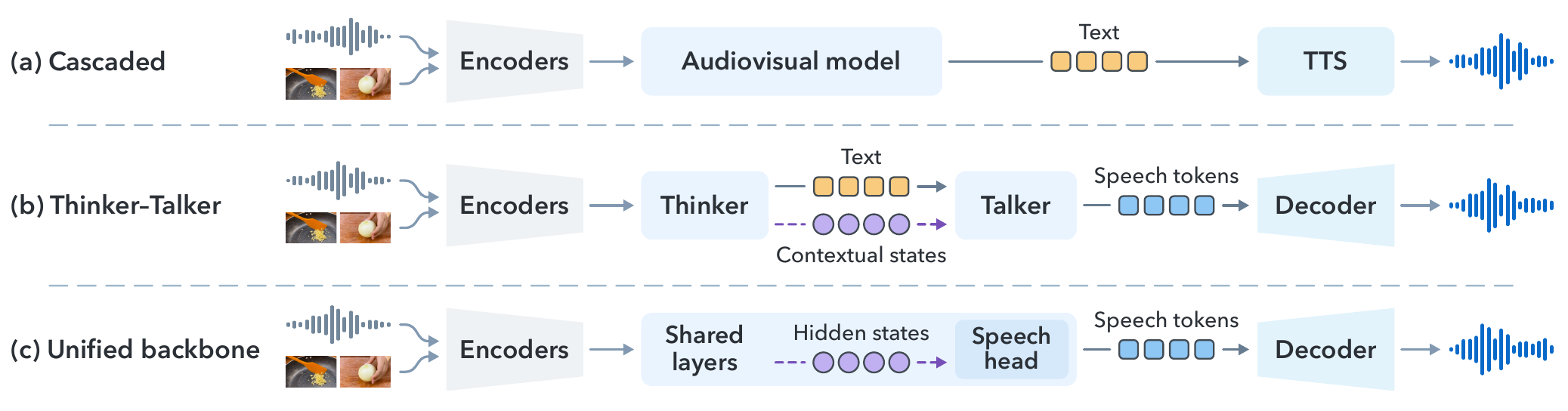}
  \caption{Three architectures for audiovisual speech interaction.}
  \label{fig:av-speech-architectures}
\end{figure}

The influence of new audiovisual input on spoken output depends on where speech is predicted and what information the speech generator receives. Based on these distinctions, we identify three architectural families (Figure~\ref{fig:av-speech-architectures}).
In audiovisual cascaded architectures~(a), the response text serves as the interface between the understanding and speech generation modules.
In the audiovisual Thinker--Talker architecture shown in~(b), the Talker receives both the response text and contextual representations from the Thinker.
Audiovisual unified-backbone architectures~(c) integrate speech prediction directly into the audiovisual backbone through dedicated output heads.

\noindent\textbf{Audiovisual cascaded architectures.}
In the cascade shown in Figure~\ref{fig:av-speech-architectures}(a), the audiovisual model generates a text response from the encoded audio and visual inputs.
A separate TTS system converts the text into speech.
For full-duplex interaction, an external controller can monitor user speech during playback and pause the audio when the user interrupts (Section~\ref{sec:3-1-1}).
VITA-1.5~\citep{fu2025vita15} converts the response text into token embeddings and passes them through non-autoregressive and autoregressive speech decoders in succession to generate speech tokens.
Since separate modules handle audiovisual understanding and speech generation, full-duplex interaction also requires coordination between continuous perception and speech playback.
JoyAI-VL-Interaction~\citep{yao2026joyai}, by contrast, employs interchangeable speech recognition and synthesis modules, with a vision-language model using video frames and speech transcripts to decide whether to speak and what to say.
A visual event can therefore trigger a spoken response even when the user remains silent.
However, since both designs convey the response content through text, visual cues that are absent from the text have limited direct influence on speech prosody.

\noindent\textbf{Audiovisual Thinker--Talker architectures.}
A Thinker--Talker architecture consists of two cooperating modules.
The Thinker handles multimodal understanding and text generation, while the Talker generates speech.
{In the implementation shown in Figure~\ref{fig:av-speech-architectures}(b), the Talker receives contextual representations from the Thinker alongside the response text.}
These contextual representations include language model hidden states in Qwen2.5-Omni~\citep{xu2025qwen25omni} and Sage-Interaction~\citep{xu2026sage}, speech expert hidden states in ELLSA~\citep{wang2025ellsa}, and audiovisual features supplied separately from the text in Qwen3-Omni~\citep{qwen2025qwen3omni}.

Full-duplex interaction calls for low-latency speech generation and the ability to adapt an ongoing response to new audiovisual input.
Qwen3.8-Omni-Flash-Realtime~\citep{qwen2026omni} reduces latency by combining chunk-wise input processing in the Thinker with Adaptive Rate Interleave Alignment (ARIA) introduced in Qwen3.5-Omni~\citep{qwen2026qwen35omni}.
This allows the Talker to begin synthesizing speech before the Thinker finishes generating the response text.
To adapt an ongoing response, DuplexOmni~\citep{huang2026duplexomni} extends Qwen3-Omni by updating the Thinker's output at each time step based on the latest audiovisual input.
The Thinker passes the corresponding text embeddings and hidden states to the Talker, which generates the next speech segment.

\noindent\textbf{Audiovisual unified-backbone architectures.}
Unified-backbone architectures integrate audiovisual understanding and speech prediction within a single backbone.
Both unified-backbone and Thinker--Talker architectures can leverage the backbone's hidden states for speech generation, but they differ primarily in where speech prediction takes place.
In Figure~\ref{fig:av-speech-architectures}(b), the Thinker passes contextual representations to a separate generative network, the Talker, whereas in Figure~\ref{fig:av-speech-architectures}(c), a speech prediction head is attached directly to the audiovisual backbone.
In the discrete-token design shown, the shared layers jointly process audio and visual tokens.
The speech head predicts speech tokens from the resulting hidden states, and a decoder converts them into a speech waveform.
Models differ in their choice of speech representations and prediction mechanisms.

Mini-Omni2~\citep{xie2024miniomni2} assigns a separate output head to each speech codebook and jointly generates text and speech tokens through delayed parallel decoding.
To support user interruptions, the model also predicts a state token indicating the user's intent to interrupt, stopping generation and resuming listening upon recognizing a predefined spoken command.
For continuous full-duplex interaction, TML-Interaction-Small~\citep{tml2026interaction} and Inkling Interaction~\citep{tml2026inkling} organize audiovisual inputs and model outputs into an interleaved token sequence, alternating between input processing and output generation.
The backbone can thus incorporate incoming speech and video while speaking to decide whether to continue or yield the floor.

\subsubsection{Audiovisual Representations and Fusion}
\label{sec:4-1-3}

Across the three architectural families, full-duplex interaction requires models to continue processing audiovisual input while speaking.
Models must detect changes in the scene promptly and relate them to current or earlier user utterances.
To support these capabilities, existing models adopt different approaches to visual encoding and compression, temporal alignment, audiovisual fusion, and memory.

\noindent\textbf{Visual encoding and compression.}
Visual encoding captures the content and spatial layout of each frame for joint modeling with speech.
Qwen2.5-Omni~\citep{xu2025qwen25omni} models spatial relationships in a dedicated vision encoder, whereas TML-Interaction-Small~\citep{tml2026interaction} learns them jointly with cross-modal relationships in the multimodal backbone.

In full-duplex interaction, visual encoding must proceed alongside speech generation.
Under a fixed visual token budget, models can reduce the cost of continuous perception in two ways.
Sampling fewer frames risks missing brief visual events, whereas using fewer tokens per frame allows models to maintain the sampling rate but may sacrifice spatial detail.
The Gemini Live Duplex~1 interface accepts one frame per second per video stream~\citep{google2026duplex}.
In full-duplex streaming mode, MiniCPM-o~4.5~\citep{cui2026minicpmo45} reduces the maximum pixel count per frame.
Both MiniCPM-o~4.5 and Gander~\citep{orantqing2026gander} use a query-based resampler to compress SigLIP features, reducing the visual token count per slice to approximately one-sixteenth of the original patch count.

\noindent\textbf{Temporal alignment.}
Audio and video are tokenized at different rates, so adjacent tokens in the input sequence may correspond to different acquisition times.
Models therefore typically employ temporal grouping, explicit temporal encoding, or a combination of both to align the two modalities.
Qwen2.5-Omni~\citep{xu2025qwen25omni} combines temporal grouping with time-aligned multimodal rotary position embeddings (TM-RoPE), whereas Qwen3-Omni~\citep{qwen2025qwen3omni} aligns audio and video directly using absolute time indices.

Full-duplex interaction also requires temporal coordination between audiovisual input and speech output so that observations made while the model is speaking can influence subsequent generation.
To this end, DuplexOmni~\citep{huang2026duplexomni} extends Qwen3-Omni with time-sliced autoregressive inference, dividing continuous interaction into 480~ms intervals.
The model generates each speech segment from the speech and video frame captured during the preceding interval, retaining earlier conditioning representations and speech tokens to maintain continuity across segments.

\noindent\textbf{Audiovisual fusion.}
Audiovisual fusion typically combines visual information with either speech transcripts or acoustic features to help models interpret user utterances in context.
JoyAI-VL-Interaction~\citep{yao2026joyai} adopts transcript-based fusion, feeding speech transcripts and video frames into a vision-language model.

Full-duplex models continually update their audiovisual representations to guide turn-taking, even while speaking.
Both Gander~\citep{orantqing2026gander} and Sage-Interaction~\citep{xu2026sage} process incoming acoustic and visual features in one-second intervals, preserving information such as intonation and environmental sounds that speech transcripts may omit.
Gander organizes the acoustic and visual tokens from each interval into a common causal sequence and uses them to decide whether to continue or interrupt an ongoing response.
Sage-Interaction uses the audiovisual input from each interval to choose among listening, speaking, and delegating a task to a background model.

\noindent\textbf{Audiovisual memory.}
In audiovisual interaction, users may ask about visual events after they have occurred, requiring models to retain and retrieve past audiovisual information.
Common memory mechanisms include event caching, sliding windows, and hierarchical summarization.

A key challenge for full-duplex models is keeping memory up to date without delaying speech generation.
Retaining the entire interaction history increases the cost of processing the context as the interaction proceeds.
To bound the computational cost of each inference step, Gander~\citep{orantqing2026gander} maintains a fixed-length sliding window and discards the oldest chunks as new inputs arrive.
JoyAI-VL-Interaction~\citep{yao2026joyai} adopts hierarchical summarization, retaining recent visual tokens, summarizing earlier scenes in text, and consolidating these summaries into long-term memory.
Memory consolidation runs asynchronously alongside real-time inference, allowing the model to continue processing new inputs while updating its long-term memory.
This hierarchical design allows the model to retain a longer interaction history within a fixed context window, although visual details omitted from the summaries may be difficult to recover.

\subsection{Training Data and Methods}
\label{sec:4-2}

In both half-duplex and full-duplex audiovisual interaction, users may ask a question before the visual evidence needed to answer it becomes available.
Full-duplex interaction additionally requires models to adapt or interrupt an ongoing response based on user feedback and changes in the scene.
Therefore, this section first describes how training data capture the temporal relationships among user utterances, visual events, and model responses (Section~\ref{sec:4-2-1}).
We then discuss how models are trained to adapt the content and timing of their responses to the audiovisual context (Section~\ref{sec:4-2-2}).

\subsubsection{Audiovisual Interaction Data Construction}
\label{sec:4-2-1}

Training examples for audiovisual speech interaction need to preserve the order of user utterances, visual events, and spoken responses, as well as the intervals between them.
Existing studies obtain this information in two main ways.
The first is to synchronize audio and video streams on a common timeline, preserving the timing of speech relative to visual events.
The second is to annotate key events in existing videos and use these annotations to determine when to ask questions and when to expect responses.
Section~\ref{review:sec:7-1} summarizes the signals and annotations available in audiovisual interaction datasets.

\noindent\textbf{Synchronized audiovisual recordings.}
These data consist of audio and video streams recorded and aligned on a common timeline.
Synchronized recordings preserve the temporal relationships among user utterances, visual events, and spoken responses, making it possible to reconstruct the audiovisual information available to the system when it decides whether to speak.
When processing natural conversations, Telos-Live-1~\citep{telos2026interaction} preserves speaker identities, voices, and video, as well as pauses, overlapping speech, and interruptions.
Jarvis-Omni~\citep{wang2026jarvis} records gameplay video, game audio, and microphone input on separate tracks and aligns them to a common clock.
The dialogue history used to train its gate also records which portions of the system's generated speech were actually played to the user.

\noindent\textbf{Temporal annotation of existing videos.}
These data consist of existing videos and annotations that specify the timing of questions and expected responses relative to key visual events.
Once the times of key events have been annotated, the same video can be used to construct training examples in which questions are asked at different times.
JoyAI-VL-Interaction~\citep{yao2026joyai} uses a larger vision-language model to annotate when the visual information needed to answer a question appears and schedules the question accordingly.
To teach the model to ignore irrelevant scene changes, Gander~\citep{orantqing2026gander} also pairs videos with unrelated instructions and includes clips in which no one directs a request to the system.

\subsubsection{Training Strategies for Audiovisual Interaction}
\label{sec:4-2-2}

Training audiovisual speech interaction models involves developing two main capabilities.
First, models must learn to infer user intent from user utterances and the visual scene and generate appropriate spoken responses.
Second, they must learn to coordinate turn-taking and adapt the content and timing of their responses to user feedback and changes in the scene.
Accordingly, we review existing approaches in terms of audiovisual alignment and response generation and training for duplex interaction.

\noindent\textbf{Audiovisual alignment and response generation.}
A common approach is to establish semantic correspondences among audio, vision, and text through cross-modal pretraining and then train the model to generate spoken responses using multimodal dialogue data.
Qwen2.5-Omni and Qwen3-Omni~\citep{xu2025qwen25omni,qwen2025qwen3omni} initially freeze the language model and train the respective adapters and encoders on audio--text and image--text pairs.
Both models then unfreeze the language model and introduce videos with synchronized audio for joint training, allowing them to learn correspondences between the sounds and images of the same event.
During post-training, both models fine-tune the Thinker on multimodal instruction data and train the Talker on dialogues containing multimodal contexts and spoken responses to generate speech tokens conditioned on the multimodal context.

\noindent\textbf{Training for duplex interaction.}
In both half-duplex and full-duplex interaction, models learn when to speak or remain silent based on user utterances and visual events.
Full-duplex models must also process incoming audiovisual information while speaking to respond to interruptions or adapt ongoing responses to scene changes.
Training typically aligns audiovisual inputs and target outputs on a common timeline.
Both MiniCPM-o~4.5~\citep{cui2026minicpmo45} and Inkling Interaction~\citep{tml2026inkling} introduce full-duplex data during pretraining.
The former mixes these data with turn-based and proactive interactions, while the latter separates input and target speech into two channels and introduces video conversations during long-context mid-training.

SFT uses time-aligned interaction data to teach models what to say and when to speak based on the current context.
For example, DuplexOmni~\citep{huang2026duplexomni} fine-tunes Qwen3-Omni in two stages, first on spoken dialogues to enable listening while speaking and then on video-call data to extend this capability to audiovisual interaction.
SFT can also target response timing through action labels at each time step.
To address the predominance of silence, JoyAI-VL-Interaction~\citep{yao2026joyai} downweights repeated silence tokens and upweights response onsets on time-aligned data.
For proactive video interaction, Sage-Interaction~\citep{xu2026sage} weights action tokens according to their frequency and prediction difficulty.

Reinforcement learning (RL) further refines interaction decisions through group relative policy optimization (GRPO) in both JoyAI-VL-Interaction~\citep{yao2026joyai} and Jarvis-Omni~\citep{wang2026jarvis}.
The former jointly optimizes response timing and content through separate rewards for interaction control and answer quality.
The latter freezes the speech generation parameters and trains only the gating adapter to choose whether to continue listening, answer directly, or delegate a task.

\subsection{Evaluation of Responses to Audiovisual Input}
\label{sec:4-3}

\begin{figure}[!htb]
  \centering
  \includegraphics[width=\linewidth]{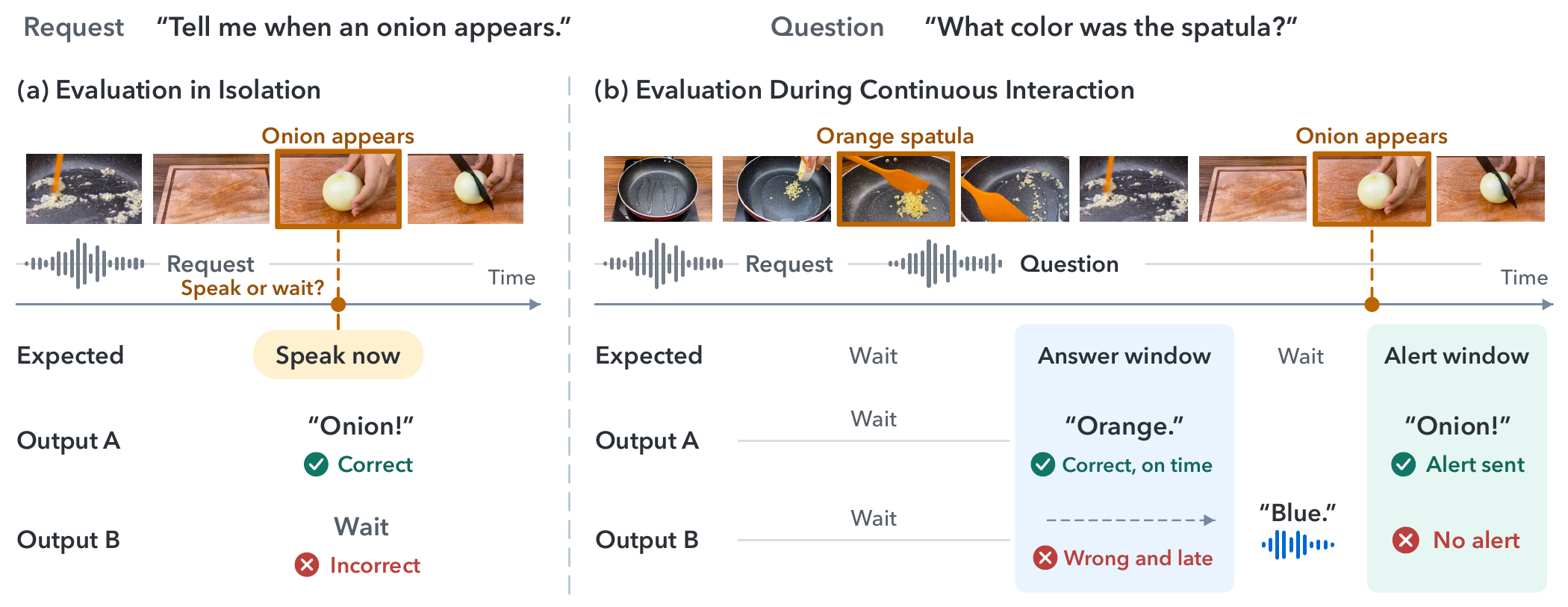}
    \caption[Evaluation of audiovisual speech interaction. (a) At the marked instant, the model decides whether to speak or wait. (b) The model chooses when to answer the intervening question and when to issue the requested alert.]{Evaluation of audiovisual speech interaction. (a) At the marked instant, the model decides whether to speak or wait. (b) The model chooses when to answer the intervening question and when to issue the requested alert.}
\label{fig:av-evaluation}
\end{figure}

This section reviews two approaches to evaluating audiovisual speech interaction.
The key distinction lies in whether the evaluation focuses on a model's decision-making ability or its observable behavior during interaction.
The first evaluates response decisions in isolation by asking models to judge whether a response is appropriate given the available audiovisual context (Section~\ref{sec:4-3-1}).
In Figure~\ref{fig:av-evaluation}(a), the model must decide at the marked instant whether to alert the user to the appearance of an onion or wait.
The second evaluates these decisions during continuous interaction, using the content and timing of spoken responses to assess real-time interaction control and task completion (Section~\ref{sec:4-3-2}).
In Figure~\ref{fig:av-evaluation}(b), the same request requires the model to answer an intervening question about the color of the spatula while still alerting the user when the onion appears.

\subsubsection{Evaluation in Isolation}
\label{sec:4-3-1}
In full-duplex interaction, a visual event or a shift in the conversation may prompt a model to speak even without a new request from the user.
To assess this decision in isolation, the evaluator provides only the audiovisual information available up to each query time, without requiring the model to generate speech in real time.

\noindent\textbf{Benchmarks and evaluation tasks.}
The {Proactive Output} task in StreamingBench~\citep{lin2024streamingbench} assesses whether models respond when a target visual event occurs.
Around the annotated event time, the evaluator asks the model once per second whether it is time to output a specified keyword.
SocialOmni~\citep{avsocial53} focuses instead on turn entry in multiparty dialogue.
Its \emph{When} task asks whether a designated participant should speak at a given moment.
If the model correctly identifies an opportunity to speak, the \emph{How} task asks it to generate that participant's next utterance.

\medskip\noindent\textbf{Evaluation metrics.}
StreamingBench assesses the timeliness of proactive responses by comparing the time of the model's first affirmative answer with the annotated event time.
SocialOmni evaluates turn-entry decisions using precision, recall, and macro-F1, and assesses response quality alongside the proportion of opportunities to speak that the model takes.

\subsubsection{Evaluation During Continuous Interaction}
\label{sec:4-3-2}

In continuous audiovisual interaction, models decide when to speak as new audio and video arrive.
To evaluate full-duplex interaction, researchers align model responses with user speech and visual events to assess whether models can listen while speaking and adapt ongoing responses to changes in the scene.

\noindent\textbf{Benchmarks and evaluation tasks.}
AV-DuplexBench~\citep{avduplexbench} and LiveAV-Bench~\citep{escobar2026liveavbench} both focus on real-time turn-taking in full-duplex interaction.
In addition to assessing when models start or stop speaking in response to speech or visual events (Figure~\ref{fig:av-turn-taking}), AV-DuplexBench tests whether they continue speaking or remain silent when no change is warranted.
LiveAV-Bench further assesses whether models distinguish brief acknowledgments from interruptions during overlapping speech.
It also tests whether visual events prompt models to interject during the user's turn or revise an ongoing explanation in real time.
OmniInteract~\citep{avomniinteract} extends evaluation to task completion in continuous interaction.
Each expected response is annotated with a trigger, a valid response window, and a reference answer.
When a new request or visual event interrupts an ongoing answer, the benchmark assesses whether the model stops in time.
In nested interactions, the model must also resume the original task after answering an intervening question (Figure~\ref{fig:av-evaluation}(b)).

\medskip\noindent\textbf{Evaluation metrics.}
AV-DuplexBench distinguishes successful interruptions (ISR) from responses to new requests (NQRR) and tracks false interruptions (FIR).
It also measures timely and spurious proactive responses through PRR and SPRR, respectively.
LiveAV-Bench combines three dimensions into the LiveAV Index.
\emph{Natural} captures turn-taking and stop latency, \emph{Smart} rewards accurate visual answers and timely, correct proactive responses, and \emph{Fast} measures response onset latency.
OmniInteract complements its assessment of response quality and timing (IA-QTF1) with interruption diagnostics (IDS) covering pre-interruption output, partial answer quality, and response spillover.
It further measures overall task completion in nested interactions using NCCS.

%% file: 05-audiovisual-generation.tex
\section{Audiovisual Generation in Interaction Models}
\label{sec:chapter-5}

\begin{figure}[!htb]
\centering
\includegraphics[width=\linewidth]{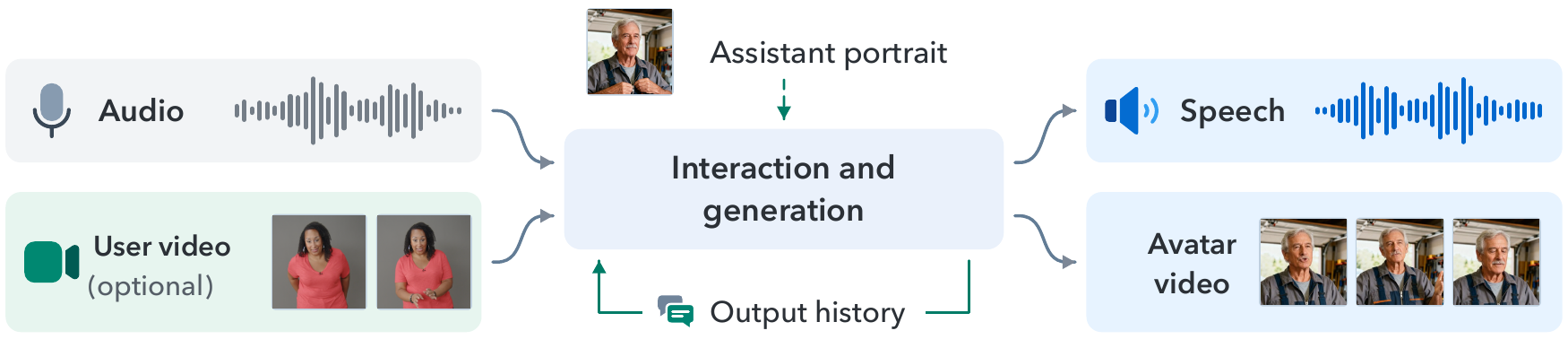}
\caption{Audiovisual interaction with speech alone or speech and live user video. The reference portrait depicts the assistant.}
\label{fig:ch5-scope}
\end{figure}

Interaction models with audiovisual outputs generate synchronized speech and video from audio alone or from audio and live video (Figure~\ref{fig:ch5-scope}). In either setting, an optional reference portrait specifies the assistant's appearance. Digital-human systems and interactive world models are considered here within the broader scope of audiovisual generation, with a focus on how they generate responses as the interaction unfolds.

The timing of a user correction determines which parts of a response the assistant must revise. During planning (\emph{listening while thinking}), the assistant can incorporate the correction before it speaks. During playback (\emph{listening while speaking}), it may also need to interrupt speech and the corresponding lip movements while maintaining eye contact or acknowledging the user with a nod.

Section~\ref{sec:5-1} examines how models coordinate speech and facial motion. Section~\ref{sec:5-2} describes the data and training objectives used to learn when to speak and how to animate a response. Section~\ref{sec:5-3} reviews how benchmarks assess audiovisual quality and the timing and appropriateness of responses.

\subsection[Architectures for Audiovisual Generation]{Architectures for Audiovisual Generation}
\label{sec:5-1}

\subsubsection{Speech-Driven Avatar Generation}
\label{sec:5-1-1}

\begin{figure}[!htb]
  \centering
  \includegraphics[width=\linewidth]{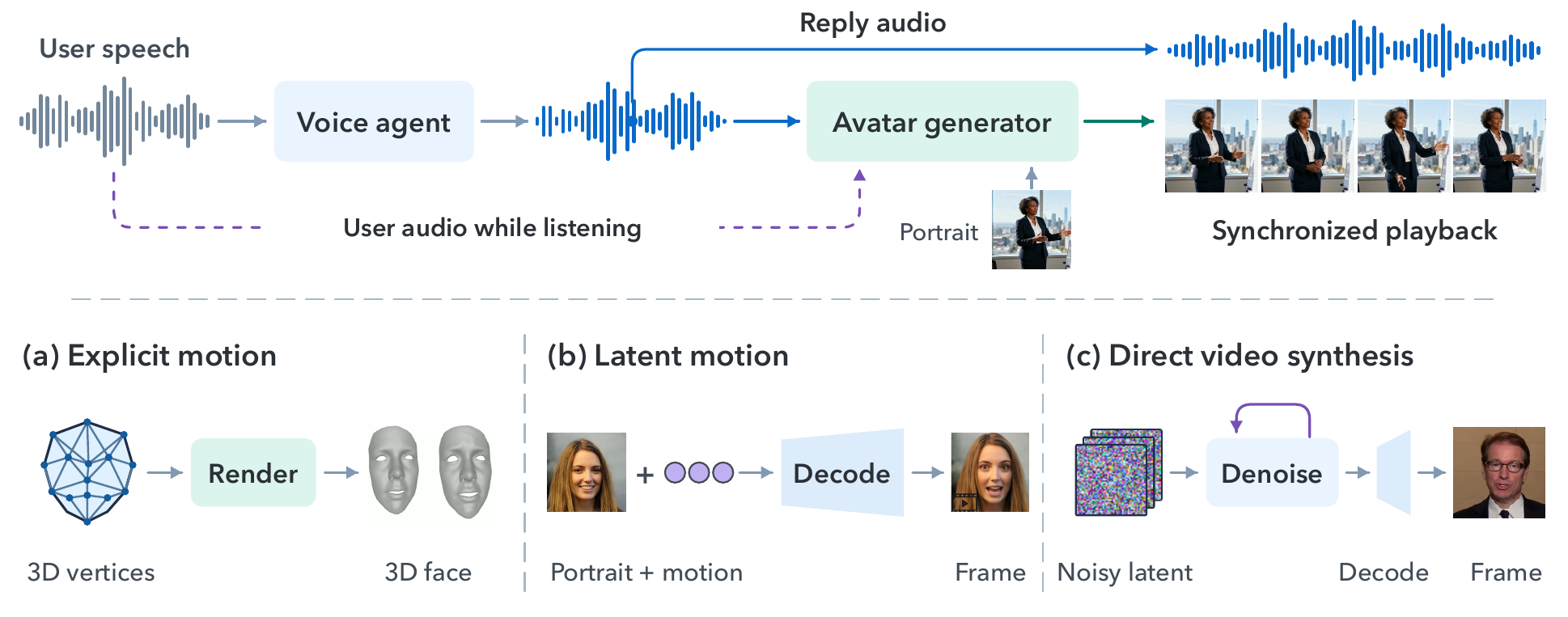}
  \caption{Speech-driven avatar generation. The upper path carries the assistant's voice to playback. The dashed path supplies optional cues from the user during listening. Panels (a)--(c) show alternative implementations of the avatar generator.}
  \label{fig:ch5-cascade}
\end{figure}

\noindent\textbf{General architecture.}
A voice agent can drive an avatar with the same speech that the user hears. In Figure~\ref{fig:ch5-cascade}, the audio stream branches to the playback buffer and the avatar generator. The voice agent can synthesize speech from text or generate it directly, as discussed in Section~\ref{sec:chapter-3}. In either case, the visual model receives speech whose acoustic timing has already been established for the interval it animates.

This dependency makes the pipeline \emph{cascaded} at the interface between voice and face. Cascaded versus joint generation describes how the output streams depend on each other; half-duplex versus full-duplex describes whether input and output can proceed simultaneously. In a full-duplex cascade, the visual model can process each speech segment as it arrives. If a segment is ready to play before its frames are ready to display, however, the system must either buffer the speech or let the voice lead the face~\citep{avavtr}.

\medskip\noindent\textbf{From speech animation to listener feedback.}
The lower panels of Figure~\ref{fig:ch5-cascade} illustrate three ways to animate a speaker. FaceFormer predicts the 3D positions of facial mesh vertices from speech~\citep{avfaceformer}. The modular baseline in the AVTacotron2 study instead predicts blendshape coefficients from synthesized speech~\citep{avtaco}. VASA-1 predicts facial dynamics and head motion in a latent space~\citep{avvasa}, while EMO generates portrait video from a reference image and speech~\citep{avemo}.

The assistant's own audio offers little guidance on when to nod during a long silence. The dashed path in Figure~\ref{fig:ch5-cascade} supplies cues from the user. StreamAvatar routes acoustic features through dedicated attention modules using a speaking--listening mask~\citep{avstream}. AVTR-1 conditions motion on both participants' audio. An external voice agent supplies the reply, and a playback controller schedules the synchronized streams~\citep{avavtr}.

\subsubsection{Joint Audiovisual Generation}
\label{sec:5-1-2}

\begin{figure}[!htb]
  \centering
  \includegraphics[width=\linewidth]{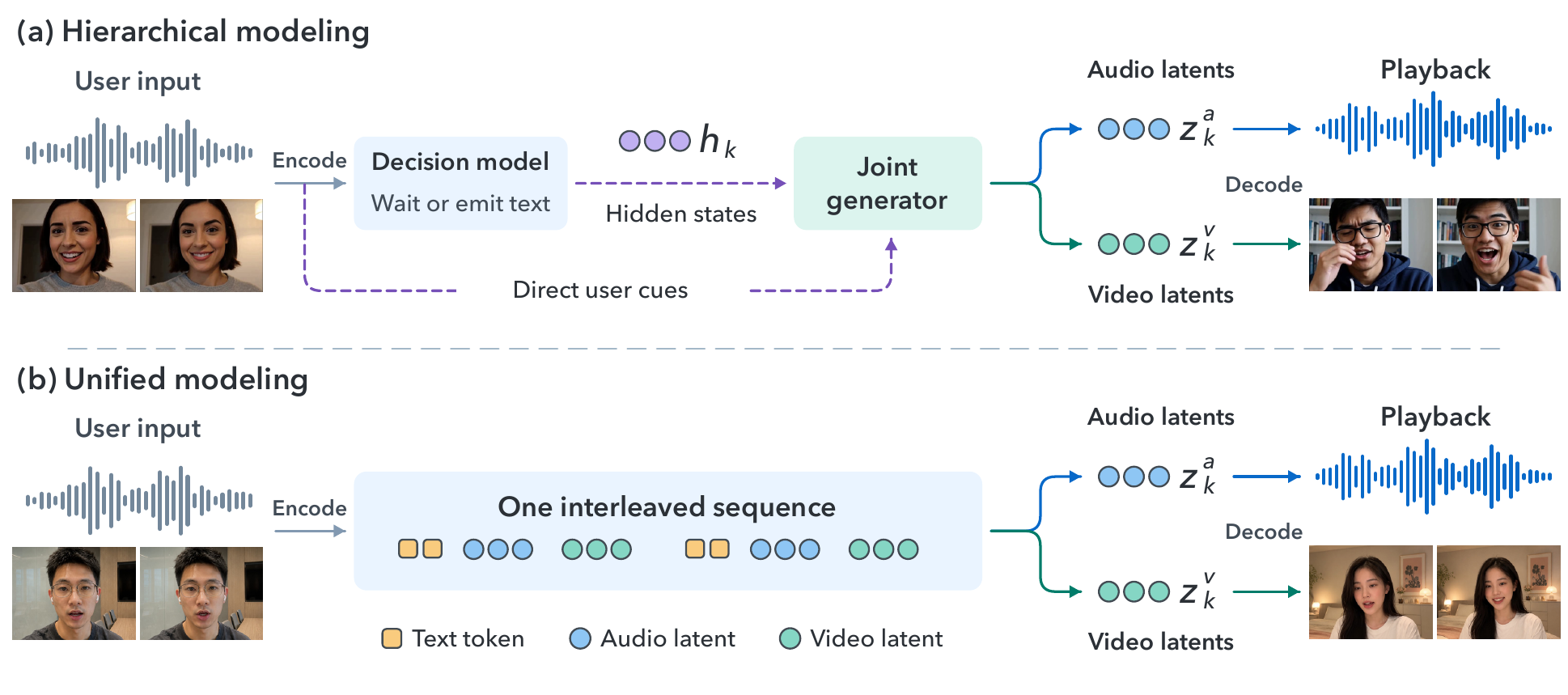}
  \caption{Interactive audiovisual generation. (a) In hierarchical modeling, a decision model passes its hidden states to a joint audio and video generator. The generator can also use cues from the user directly. (b) In unified modeling, a shared backbone processes text tokens and audio and video latents in a single interleaved sequence.}
\label{fig:ch5-joint}
\end{figure}

\noindent\textbf{General architecture.}
The decision to respond can precede speech onset, and preparatory lip movements may begin before the first audible sound. Figure~\ref{fig:ch5-joint} shows how models coordinate these events within a generation interval and pass information to subsequent intervals.

At each decision point, the system uses the available user input to decide whether to speak, what to say, and how to respond while listening. The generator produces acoustic and visual representations for the upcoming interval. Decoders recover sound and video, or a renderer turns predicted motion into frames~\citep{avduo,avwan}.

How a system decides to speak and how it coordinates speech with motion are distinct design choices. A separate decision model, for example, can drive a generator that predicts both modalities jointly.

\medskip\noindent\textbf{Interaction modeling and generation mechanisms.}
Duo frames full-duplex interaction as a \emph{reciprocal world model}~\citep{avduo}. Its generated speech and video become part of the history used with new user observations to generate subsequent responses. In a modular design (Figure~\ref{fig:ch5-joint}(a)), the decision model can pass more than the words of a reply to the generator. Duo's Intent module predicts whether to emit new text or wait. Its hidden states condition the Realization module, which jointly generates speech and video~\citep{avduo}. A wait decision allows ongoing speech and facial motion to continue~\citep{avduo}.

A shared backbone can instead model incoming observations and outgoing speech and motion in one sequence (Figure~\ref{fig:ch5-joint}(b)). Wan-Streamer v0.1 targets real-time full-duplex interaction by interleaving user observations with assistant outputs~\citep{avwan}. It uses block-causal attention to restrict each prediction to the available history. It generates language tokens autoregressively and audio and video latents by joint flow matching~\citep{avwan}. Version~0.3 also interleaves speech with explicit action instructions, such as a change in posture~\citep{avwanevent}.

\medskip\noindent\textbf{Full-duplex speech, facial motion and gestures.}
Moshi-Face encodes the user's facial motion as discrete codes for 3D face meshes and generates facial motion alongside speech~\citep{avmoshiface}. Predicted audio tokens guide the face within a step, while earlier face tokens enter the dialogue history at later steps. ELLSA~2 conditions gestures on dialogue states during listening and on speech synthesis states during speaking~\citep{avellsa}. This allows the assistant to gesture while listening.

\medskip\noindent\textbf{Output coupling as a supporting mechanism.}
Speech and motion can exchange information at different depths. AV-Flow and LTX-2 connect parallel streams~\citep{avflow,avltx}, while OmniTalker concentrates cross-modal exchange in the early layers~\citep{avomni}. Apollo uses a single backbone to denoise both modalities~\citep{avsingle}. JAVIS streams synchronized speech and facial motion, while full-duplex listening remains a direction for future work~\citep{avjavis}.

\medskip\noindent\textbf{Streaming generation and feedback control.}

To synchronize lip movements with upcoming sounds, FacePlex buffers its own predicted speech and uses it to refine facial motion before releasing both streams together~\citep{avfaceplex}. Maintaining a consistent voice and appearance over longer intervals requires information from earlier outputs. Omni-LiveAvatar retains the first block and a rolling window of recent blocks for this purpose~\citep{avlive}.

An interruption exposes the gap between what the model has generated and what the user has heard. AVTR-1 discards speech fragments that the scheduler has yet to admit, but audio already committed to a playback window can continue after the interruption signal~\citep{avavtr}. A joint generator faces the same constraint once media enter playback. A full-duplex architecture must keep accepting observations during this interval, while its controller determines which queued outputs can still be canceled. Evaluating a correction therefore requires tracking both when the old speech and motion stop and whether the new response reflects what the user said.

\subsection[Training Data and Methods]{Training Data and Methods}
\label{sec:5-2}

An audiovisual assistant learns when to contribute and what to say, as well as how to express that response through speech and movement. These two objectives can be trained in sequence, as in Duo, or together in a shared model, as in Wan-Streamer~\citep{avduo,avwan}. Learning when to wait, respond, or revise a reply requires training examples that preserve the timing of both participants' actions.

\subsubsection{Training Data and Annotation}
\label{sec:5-2-1}

For output block $k$, let $C_k$ denote the user audio and video available at the decision time, together with the assistant's preceding outputs. Audio-only input omits the user video. Section~\ref{review:sec:7-1} compares the signals and annotations available in interaction datasets, while Table~\ref{tab:av-training-data} links training data to supervision targets for individual models. A common clock pairs each response with the cues that preceded it. Separate audio tracks preserve who was speaking when both participants were audible.

\begin{table}[!htb]
\centering\small
\caption{Training data for speech-driven motion and audiovisual interaction. The first group pairs speech with the speaker's own motion. The second includes conversational recordings and synthesized replies.}
\label{tab:av-training-data}
\setlength{\tabcolsep}{4pt}
\renewcommand{\arraystretch}{1.16}
\svCells
\begin{tabularx}{\linewidth}{@{}>{\raggedright\arraybackslash}p{.222\linewidth}>{\raggedright\arraybackslash}p{.154\linewidth}>{\raggedright\arraybackslash}p{.267\linewidth}Y@{}}
\toprule
\svCol{Source} & \svCol{Reported scale} & \svCol{Data and annotations} & \svCol{Training targets} \\
\midrule
BIWI-Train~\citep{avfaceformer} & 192 utterances & Emotional speech and 3D meshes from six speakers & Expressive facial motion \\
HDTF in EMO~\citep{avemo} & 15.8 h total & Talking-head videos with speech & Facial motion and appearance during speech \\
Talker-T2AV in JAVIS~\citep{avjavis} & 940,497 clips & Single utterances paired with facial motion & Reproduce the input speech and its motion \\
\midrule
Moshi-Face subset~\citep{avmoshiface} & $\sim$180 h & 3D meshes extracted from Seamless Interaction & Face codes aligned with dialogue audio \\
StreamAvatar training set~\citep{avstream} & $\sim$200 h & Filtered videos with frame-level speaker activity & Motion during speaking and listening \\
JAVIS-Syn~\citep{avjavis} & 225,780 clips (334.13 h) & Rendered utterances filtered for lip synchrony & Speech and facial motion for dialogue responses \\
AV-Flow internal data~\citep{avflow} & 50 h & One actor in dialogue with 20 partners & Actor speech, facial expression codes and head pose \\
Duo synchronous subset~\citep{avduo} & 1,000 h & Both participants visible on a shared timeline & Speech onsets, overlapping speech and listener reactions \\
\bottomrule
\end{tabularx}
\par\smallskip
{\raggedright\footnotesize The HDTF row reports the full corpus size. EMO reserves 90\% of HDTF for training and 10\% for testing. BIWI-Train is the FaceFormer training split. Other rows describe data used by the named systems. Isolated reply clips can teach facial expression. Learning when to take a turn also requires the timing of the other speaker's cues.\par}
\end{table}

\subsubsection{Interaction Modeling}
\label{sec:5-2-2}

Duo assigns each block a target $y_k$ consisting of either \texttt{<wait>} or \texttt{<speak>} followed by the text that begins in that block~\citep{avduo}. The wait label indicates that no new text begins. Speech from a previous block can continue, and the avatar can still nod.

\noindent\textbf{Action and text prediction.}
Duo trains its Intent module with token-level cross-entropy, weighting action and reply tokens by category and normalizing the loss per conversation~\citep{avduo}.

Wan-Streamer v0.1 trains a shared backbone on interleaved user observations and assistant outputs~\citep{avwan}. Preserving overlaps in these sequences lets the model observe when the user intervenes relative to the assistant's response.

For \emph{listening while thinking}, training targets must reflect what the assistant knows at each prediction step. If a user changes a train destination from Paris to Lyon while the assistant is planning a reply, targets should refer to Lyon only after the user has supplied the correction.

\subsubsection{Audiovisual Generation}
\label{sec:5-2-3}

\noindent\textbf{Conditioning on the reply.}
Duo passes the recorded action and reply tokens $y_k$ through the frozen Intent module. Using the recorded wording preserves its alignment with the speaker's lip movements. The resulting hidden states condition the generator alongside the reference portrait and dialogue history~\citep{avduo}.

\medskip\noindent\textbf{Speech and motion targets.}
Models that represent speech and facial motion as discrete codes can use cross-entropy for both streams. In Moshi-Face, the model predicts facial codes after the corresponding audio codes, so each facial prediction can depend on the current speech~\citep{avmoshiface}. FaceFormer predicts continuous 3D coordinates and minimizes the sum of squared distances between predicted and recorded mesh vertices~\citep{avfaceformer}.

\noindent\textbf{Joint audiovisual generation.}
Duo and Wan-Streamer v0.1 both use conditional flow matching to generate audio and video latents jointly~\citep{avduo,avwan}. In Duo, the generator conditions on the frozen Intent module's representation of the reply. In Wan-Streamer, the shared Transformer predicts the current audiovisual unit from the available user observations and previous assistant outputs.

\medskip\noindent\textbf{Parameter updates.}
Table~\ref{tab:av-update} shows how these architectural choices affect training. In Duo, the audiovisual losses update the generator and its conditioning layers while leaving the trained Intent module fixed. In Wan-Streamer v0.1, language cross-entropy and audiovisual flow matching update the same backbone~\citep{avduo,avwan}.

\begin{table}[!htb]
\centering\small
\caption{Supervised objectives and parameter updates in representative systems. CE denotes cross-entropy and FM denotes flow matching.}
\label{tab:av-update}
\setlength{\tabcolsep}{4pt}
\renewcommand{\arraystretch}{1.14}
\svCells
\begin{tabularx}{\linewidth}{@{}>{\raggedright\arraybackslash}p{.166\linewidth}>{\raggedright\arraybackslash}p{.232\linewidth}>{\raggedright\arraybackslash}p{.229\linewidth}Y@{}}
\toprule
\svCol{System} & \svCol{Interaction supervision} & \svCol{Generation objective} & \svCol{Parameters updated} \\
\midrule
JAVIS~\citep{avjavis} & Repeat speech, then answer in context & Speech CE and motion FM & Speech head adapters and motion decoder. Language backbone stays fixed. \\
Moshi-Face~\citep{avmoshiface} & Dialogue text and audio & Text, audio and face CE & Face Transformer first, then joint fine-tuning of the dialogue model. \\
Duo~\citep{avduo} & Weighted action and reply CE & Joint audio and video FM & Intent adapters first, then the generator with Intent frozen. \\
Wan-Streamer v0.1~\citep{avwan} & Language CE on duplex sequences & Joint audio and video FM & Shared Transformer during end-to-end interaction training. \\
\bottomrule
\end{tabularx}
\end{table}
\FloatBarrier

\medskip\noindent\textbf{Causal streaming and generated histories.}
During training, a generator may receive clean recordings of earlier replies. At deployment, errors in its own outputs become part of the next input. Duo addresses this mismatch through dual rollout distillation with generated text and audiovisual histories~\citep{avduo}. Wan-Streamer uses rolling distillation across consecutive streaming units~\citep{avwan}.

\subsection[Evaluation of Audiovisual Generation and Interaction]{Evaluation of Audiovisual Generation and Interaction}
\label{sec:5-3}

\begin{figure}[!htb]
\centering
% Panel (a) uses three frames from the HDTF example in Figure 3 of EMO by Tian et al.
% https://arxiv.org/pdf/2402.17485 . The waveform is illustrative. Panel (b) is a separate example.
\includegraphics[width=\linewidth]{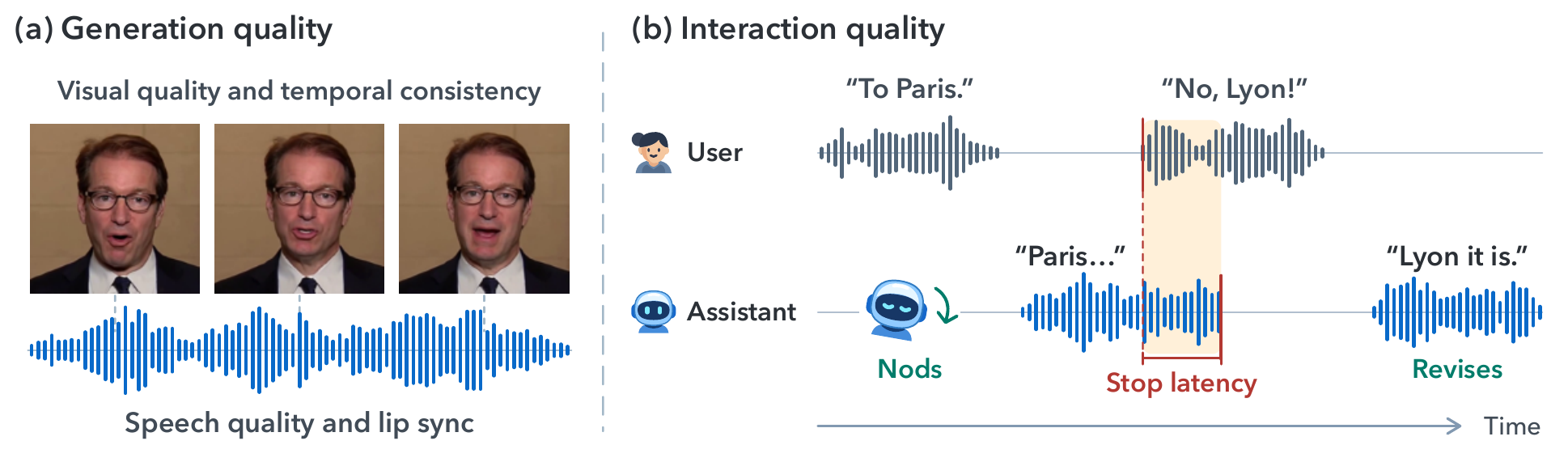}
\caption[Evaluation of audiovisual interaction. (a) Generation quality includes speech quality, visual consistency, and lip synchronization. (b) A user corrects a destination during playback. The timeline shows when the assistant stops speaking and how it acknowledges and incorporates the correction.]{Evaluation of audiovisual interaction. (a) Generation quality includes speech quality, visual consistency, and lip synchronization. (b) A user corrects a destination during playback. The timeline shows when the assistant stops speaking and how it acknowledges and incorporates the correction.}
\label{fig:ch5-evaluation}
\end{figure}

Lip synchronization measures how closely facial motion follows speech. It cannot establish whether the assistant responded to a user intervention. Figure~\ref{fig:ch5-evaluation} distinguishes audiovisual generation quality from interaction quality, which depends on both the timing and the content of the response.

\subsubsection{Audiovisual Generation Quality}
\label{sec:5-3-1}

Some benchmarks supply the speech track, while others require the model to generate both speech and video (Section~\ref{review:sec:7-3}). With supplied speech, lip motion can be assessed against a fixed acoustic reference. When the model generates the voice, a synchronized mouth can still accompany unintelligible speech~\citep{avgenbench}.

\noindent\textbf{Synchronization and stability.}
Higher SyncNet confidence and lower distance indicate better lip sync in MoChaBench~\citep{avmocha}. StreamEval measures temporal stability as the fraction of the planned duration covered by clips that meet its visual quality and continuity criteria~\citep{avstreameval}. Missing footage counts against the score.

\subsubsection{Interaction Quality}
\label{sec:5-3-2}

Benchmarks can assess visible reactions or spoken responses to visual cues (Section~\ref{review:sec:7-2}). For example, AV-DuplexBench can credit a spoken response to a visual cue even when the system generates no face. To test \emph{listening while speaking}, we propose contrasting a correction during playback with a brief acknowledgment that should allow the reply to continue. To test \emph{listening while thinking}, the correction must arrive after planning begins and before speech onset. Without a record of when planning began, a correct first answer alone cannot establish that the assistant revised a pending reply.

\noindent\textbf{Feedback appropriateness.}
Several reactions may fit the same remark. REACT therefore evaluates multiple listener responses, and VideoFDB distinguishes recognizing a cue from producing an appropriate response~\citep{avreact24,avvideofdb}. AV-DuplexBench groups trials by cue modality (audio or video) and assistant state (speaking or silent). Within each group, it takes the harmonic mean of two scores: how reliably the assistant changes its behavior when required and how reliably it maintains that behavior otherwise. The overall score weights the groups equally~\citep{avduplexbench}.

This aggregation penalizes a system that reliably stops on command but also stops at irrelevant cues.

\medskip\noindent\textbf{Turn control and timing.}
FDB~v1.5 distinguishes interruptions that call for a new reply from acknowledgments that allow the assistant to continue~\citep{avoverlap}. Stop latency runs from the onset of overlapping user speech until the assistant falls silent. Response latency runs from the end of the user's utterance until the assistant begins its next reply. A short stop latency is desirable for a genuine interruption but can signal an unnecessary pause after an acknowledgment.

OmniInteract also checks whether the answer arrives within the specified window~\citep{avomniinteract}. For audiovisual assistants, we propose logging when the lips stop forming the canceled words and when the revised visible response begins, using the same client clock as the audio. Report missing responses separately from latency distributions and specify playback buffering and network conditions.

If the lips continue to form words after speech stops, the two streams may be out of sync. A nod or sustained gaze may instead signal that the assistant is listening. Evaluators should check whether the next reply reflects the correction and, for task-oriented agents (Section~\ref{sec:chapter-6}), whether subsequent actions follow the revised instruction.

%% file: 06-interactive-agents.tex
\section{Agentic Interaction Models}
\label{sec:chapter-6}

The preceding sections examine how full-duplex models adapt their spoken and audiovisual responses to incoming speech and changes in the scene~\citep{wang2026auditoryreview}. When an agent uses tools, a spoken correction or a change on screen can also alter a task already in progress. An agent may need to revise a planned tool call while it is still speaking. By the time a result arrives, the user may have corrected an instruction or moved on to a different object on screen~\citep{nvidia2026voicechat,liang2026voxmind,liu2026speechcentric}.

\begin{figure}[!htb]
  \centering
  \includegraphics[width=.91\linewidth]{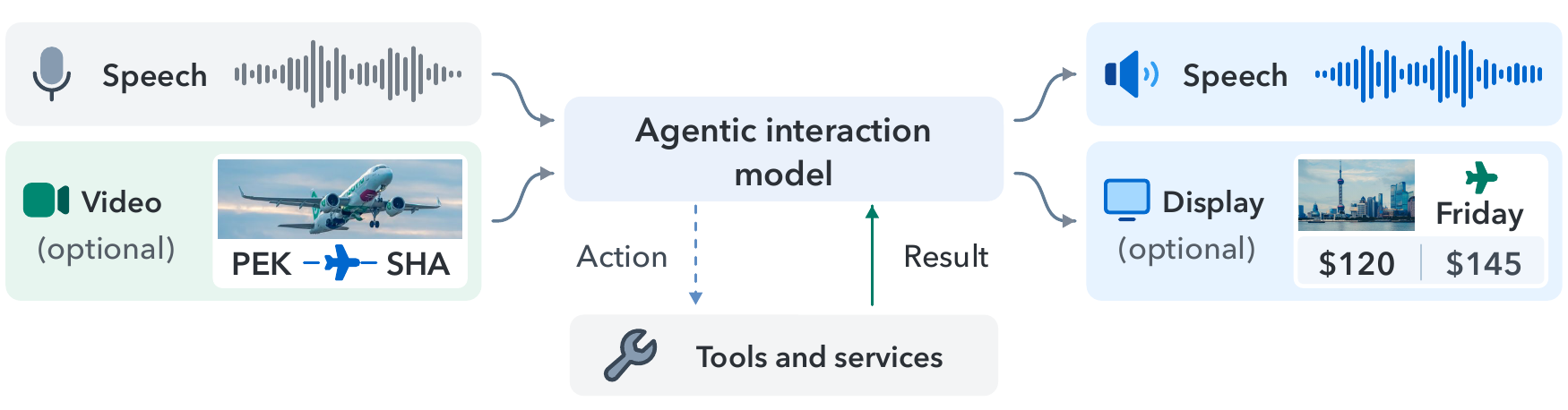}
  \caption{Inputs, actions and responses of an interactive agent. Video input and display output are optional.}
  \label{fig:ch6-overview}
\end{figure}

The conversational frontend can call a tool directly or delegate a goal to another agent~\citep{yu2026salmonnduo,li2026amphionlive}. Figure~\ref{fig:ch6-overview} distinguishes the actions these systems take from the responses they deliver.

This section follows a task from the first instruction to the delivery of its result. Section~\ref{sec:6-1} examines how systems assign work and maintain task state. Section~\ref{sec:6-2} reviews how agents learn when to act and when to keep listening. Section~\ref{sec:6-3} considers the evidence needed to establish that the latest request was fulfilled and the result reached the user's device.

\subsection{Architectures for Agentic Interaction}
\label{sec:6-1}
\subsubsection{Direct and Delegated Execution}
\label{sec:6-1-1}

\begin{figure}[!htb]
  \centering
  \includegraphics[width=\linewidth]{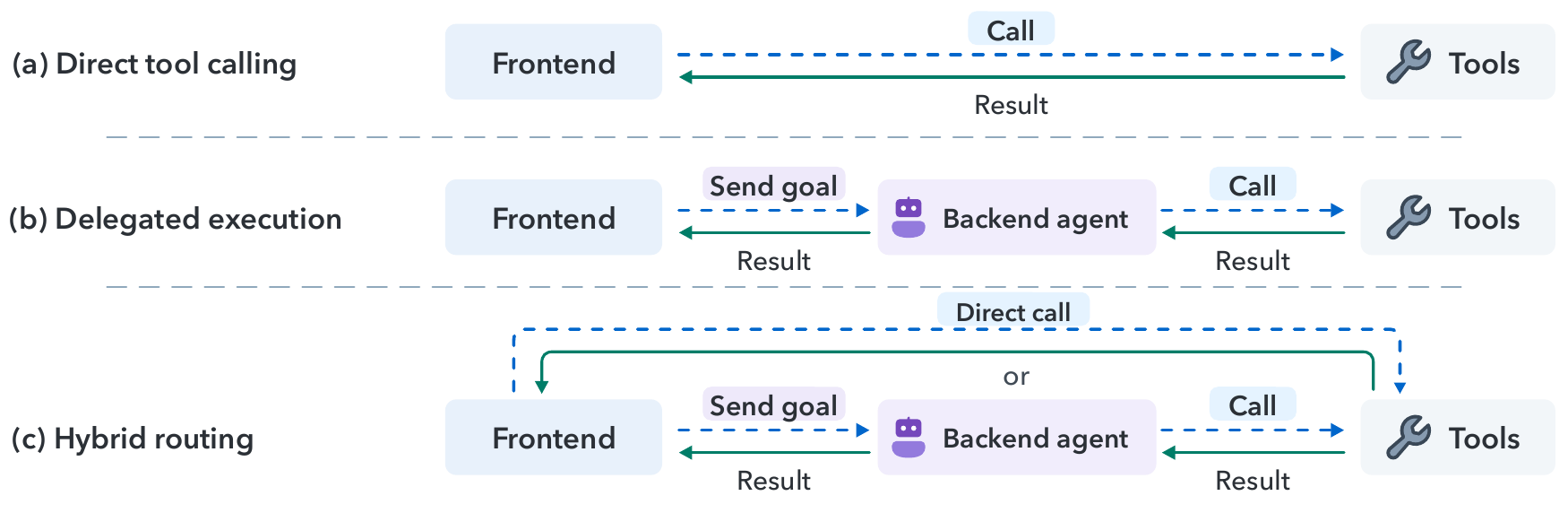}
  \caption{Direct, delegated and hybrid execution. Dashed arrows carry requests and solid arrows carry results.}
  \label{fig:ch6-execution-architecture}
\end{figure}

The conversational frontend listens to the user and produces spoken responses. In direct execution, it also selects a tool, supplies its arguments, and decides how to proceed after the tool returns. In delegated execution, the frontend passes a goal to a backend agent that plans the steps needed to achieve it. Figure~\ref{fig:ch6-execution-architecture} shows who selects the tools. Whether dialogue continues during execution depends on the runtime~\citep{deng2026qaa,yu2026salmonnduo}. VoiceChat, for example, plays a preset acknowledgment and does not support interruptions while a tool runs~\citep{nvidia2026voicechat}.

A direct call keeps a routine lookup within the dialogue policy. Delegation gives the frontend access to a separate planner and its tools, at the cost of communicating the relevant constraints. The two approaches differ in who selects the next action. A model can separate reasoning from speech generation while retaining control of its tool calls~\citep{lin2026stepaudio3,chen2026duopra}.

Hybrid systems choose between routes as the conversation unfolds. The choice can follow the expected demands of the task or a learned estimate of the benefit of delegation~\citep{lin2026stepaudio3,deng2026qaa,yu2026salmonnduo}. In Qwen-Audio-Agent's cockpit study~\citep{deng2026qaa}, the same spoken requests and 41 tools were available under direct, delegated and mixed execution. Compared with full delegation, direct execution completed more short tasks but fewer multi-step tasks. Mixed execution completed the most tasks in both groups. Call counts alone, however, cannot establish who planned the steps. Duopra's logs~\citep{chen2026duopra} show that the frontend often completed several calls itself even when a backend was available.

\noindent\textbf{Matching follow-up instructions to tasks.}
When two reservations await approval, a spoken “yes” should authorize only the one the agent asked about~\citep{deng2026qaa}. The \emph{runtime harness} must associate the reply with the right pending task before allowing the action to proceed~\citep{shen2026rsi}. In Gander~\citep{orantqing2026gander}, the frontend explicitly updates the task. Jarvis~\citep{wang2026jarvis} assigns this decision to a separate coordinator.

\Needspace{8\baselineskip}
\subsubsection{Context and Task Management}
\label{sec:6-1-2}

\begin{figure}[!htb]
  \centering
  \includegraphics[width=\linewidth]{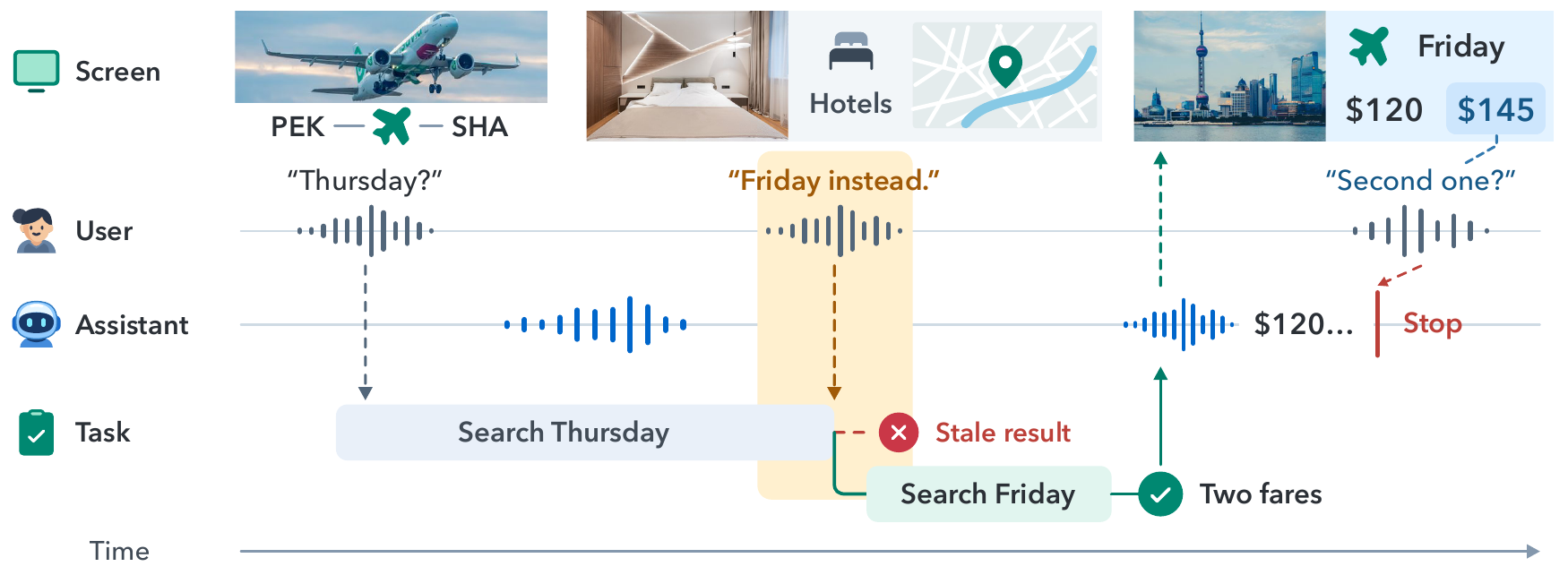}
  \caption{An illustrative flight search. The user switches screens before changing the date. The late Thursday result is discarded. Both Friday fares appear on screen, but only the first is read aloud.}
  \label{fig:ch6-task-lifecycle}
\end{figure}

By the time the user says “Friday instead” in Figure~\ref{fig:ch6-task-lifecycle}, the screen already shows a hotel page. The transcript alone may identify the route if the user named it. If the user said “that route,” the earlier screen may be the only way to identify it~\citep{venus2026realtime,orantqing2026gander,wang2026jarvis}.

\noindent\textbf{Context at handoff.}
Hu et al.~\citep{hu2026frontend} pass the transcript of the current turn to the backend, which recovers earlier turns from a session checkpoint. In Qwen-Audio-Agent~\citep{deng2026qaa} and Duopra~\citep{chen2026duopra}, the frontend assembles a self-contained request. Any constraint it leaves out may be difficult for the backend to recover. The same risk arises in selecting visual evidence. Realtime-Venus~\citep{venus2026realtime} uses a recent observation window ending when the delegation request begins, whereas Gander~\citep{orantqing2026gander} forwards relevant frames from the end of the video. Sending fewer frames reduces the visual context transferred but can omit a brief gesture.

A frame may still identify the flight long after the fare it shows has expired. Quoting a current price requires a fresh observation. Jarvis-Omni~\citep{wang2026jarvis} checks whether time-sensitive evidence remains valid both before speech begins and during playback.

\noindent\textbf{Task state and memory.}
A passenger who usually prefers a window seat may ask for an aisle seat for one trip. Storing the exception with the task preserves the standing preference in the user's profile~\citep{deng2026qaa}. Conversational context can also outlast a session. AmphionLive, for instance, can make recent turns from a coding session available at the start of a voice session~\citep{amphion2026runtime}. When retrieval begins mid-utterance~\citep{xie2026voicemem}, the agent may not yet know whether the user is referring to the current task, an earlier exchange, or a lasting preference.

\noindent\textbf{Returning results.}
If the backend returns an event, the frontend can word its reply to reflect the latest exchange. A ready-made reply saves the frontend that work but may answer a request the user has since revised~\citep{orantqing2026gander,venus2026realtime}. A result need not be announced as soon as it arrives. GPT-Live~\citep{openai2026gptlive} distinguishes internal progress updates from content intended for speech. In supported configurations, Gemini Live~\citep{google2026livetools} lets an update remain silent, wait for a pause, or interrupt immediately.

In Figure~\ref{fig:ch6-task-lifecycle}, the screen shows two fares but the device reads out only the first. If the user then asks about “the second one,” the screen supplies the missing reference. The playback record marks where the spoken report stopped, while the visual history preserves both options~\citep{wang2026pace,wang2026jarvis}. Table~\ref{tab:ch6-interfaces} summarizes the decisions involved from handoff through playback.

\begin{table}[!htb]
\centering\small
\caption{Coordination decisions from task handoff to spoken delivery.}
\label{tab:ch6-interfaces}
\setlength{\tabcolsep}{2.7pt}\renewcommand{\arraystretch}{1.18}
\newcommand{\chS}[3]{\makebox[.88\linewidth][c]{\raisebox{-4.6pt}{\shortstack[c]{\textcolor[HTML]{#1}{{\fontspec{FontAwesome5Free-Solid-900.otf}\fontsize{10}{10}\selectfont\char"#2}}\\[2pt]\textcolor[HTML]{#1}{\bfseries #3}}}}}
\svCells
\begin{tabularx}{\linewidth}{@{}>{\raggedright\arraybackslash}p{.126\linewidth}>{\raggedright\arraybackslash}p{.142\linewidth}>{\raggedright\arraybackslash}p{.344\linewidth}Y@{}}
\toprule
\multicolumn{1}{@{}c}{\svCol{Phase}} & \svCol{Decision} & \svCol{Alternatives} & \svCol{Why it matters} \\
\midrule
\multirow[c]{3}{*}{\chS{207894}{F362}{Handoff}} & Context & Restore prior turns~\citep{hu2026frontend} or send a task summary~\citep{deng2026qaa} & A summary can omit an earlier constraint. \\
\addlinespace[1.4pt]
& Vision & Send a window of observations~\citep{venus2026realtime} or selected frames~\citep{orantqing2026gander} & A brief gesture can fall between frames. \\
\addlinespace[1.4pt]
& Memory & Use recent turns~\citep{amphion2026runtime} or a stored preference~\citep{deng2026qaa} & A one-time exception can affect later trips. \\
\addlinespace[1.4pt]
\midrule
\multirow[c]{3}{*}{\chS{73449D}{F085}{Execution}} & Routing & Call a tool~\citep{nvidia2026voicechat} or delegate a goal~\citep{deng2026qaa} & Delegation moves planning to the backend. \\
\addlinespace[1.4pt]
& Timing & Wait for confirmation or start a lookup early~\citep{hooper2026sia} & A correction can invalidate an early result. \\
\addlinespace[1.4pt]
& Revision & Update the task~\citep{orantqing2026gander} or cancel it~\citep{wang2026jarvis} & Earlier calls can still return after either change. \\
\addlinespace[1.4pt]
\midrule
\multirow[c]{2}{*}{\chS{207F77}{F028}{Delivery}} & Reply & Return an event~\citep{orantqing2026gander} or a draft reply~\citep{venus2026realtime} & A prepared reply may overlook a recent correction. \\
\addlinespace[1.4pt]
& Playback & Defer the reply or interrupt to deliver it~\citep{google2026livetools} & An immediate update can cut off ongoing speech. \\
\addlinespace[1.4pt]
\bottomrule
\end{tabularx}
\end{table}

\FloatBarrier
\subsubsection{Concurrent Dialogue and Execution}
\label{sec:6-1-3}

An immediate acknowledgment shortens the silence after a request, but the user may still wait just as long for the information. Starting a lookup while the user is speaking can shorten that wait~\citep{zhang2026heartbeat,hooper2026sia}. Whether to wait for all the arguments depends in part on the cost of a mistaken call. A lookup is usually cheap to repeat. Reversing a purchase may require another transaction, which helps explain why some policies allow speculative reads but require confirmation before a write~\citep{hooper2026sia}.

The agent can plan in the background while the frontend listens, before any tool is called. With asynchronous execution, a call may already be in progress and return during a later turn~\citep{zhou2026adaptduplex,lin2026stepaudio3,li2026amphionlive}. Logging when the call begins and ends reveals how much of the dialogue overlaps with external execution.

\Needspace{10\baselineskip}
\noindent\textbf{Revising an active task.}
In Figure~\ref{fig:ch6-task-lifecycle}, the Thursday fare arrives after the user has asked for Friday. Had the correction arrived before dispatch, the frontend could simply have replaced the date argument. Once the search is underway, the frontend can revise the existing task and retain its identity across calls~\citep{orantqing2026gander,moss2026live}. The original search may still return, so the agent must also check which request the result answers. Jarvis-Audio tested these checks separately in scripted runs~\citep{wang2026jarvis}. Without a check on returned results, outdated information could reach the user. Without a check before execution, superseded actions could still change the environment.

“Stop reading” can leave a search running, whereas “cancel the search” withdraws the request~\citep{deng2026qaa}. Once a booking has gone through, silencing the confirmation leaves the reservation in place. Training examples therefore need to record when the user intervened relative to the action.

\FloatBarrier

\subsection{Training Data and Methods}
\label{sec:6-2}

A full-duplex agent often has to choose between acting and listening while the user is still speaking. To learn from that choice, it needs a record of what was observable at the time and what followed from its action~\citep{venus2026realtime,nvidia2026voicechat,chen2026duopra}.

\subsubsection{Interaction Data and Labels}
\label{sec:6-2-1}

\noindent\textbf{Aligning observations and actions.}
Thursday is the correct date for the first search in Figure~\ref{fig:ch6-task-lifecycle}. Using Friday as the target for both calls would penalize the agent for failing to anticipate a correction it had yet to hear. Aligning speech, observations and calls on a common timeline (Table~\ref{tab:ch6-data}) makes it possible to label each decision using the evidence then available and still judge the completed task against the user's final request.

\begin{table}[!htb]
\centering\small
\caption{Evidence in a time-aligned interaction trace.}
\label{tab:ch6-data}
\setlength{\tabcolsep}{3.3pt}\renewcommand{\arraystretch}{1.18}
\svCells
\begin{tabularx}{\linewidth}{@{}>{\raggedright\arraybackslash}p{.192\linewidth}>{\raggedright\arraybackslash}p{.385\linewidth}Y@{}}
\toprule
\svCol{Source} & \svCol{Events to retain} & \svCol{Decision or outcome supported} \\
\midrule
User speech & Speech onset, partial arguments, pauses and corrections~\citep{lin2026fdb3,wang2026jarvis} & Wait, clarify or invoke a tool \\
\addlinespace[1.4pt]
Visual observations & Time-stamped frames and changes to the referenced object~\citep{orantqing2026gander,wang2026jarvis} & Resolve a reference and check whether its value is current \\
\addlinespace[1.4pt]
Tool events & Calls, returns, errors and cancellations~\citep{nvidia2026voicechat,orantqing2026gander} & Retry a call or reject an obsolete result \\
\addlinespace[1.4pt]
Environment & State before and after a write, with approvals~\citep{alibaba2026qwenaudio} & Check the effect and authorization of an action \\
\addlinespace[1.4pt]
Playback & Played intervals and cutoffs~\citep{wang2026pace,wang2026jarvis} & Identify items still owed after an interruption \\
\addlinespace[1.4pt]
\bottomrule
\end{tabularx}
\end{table}

\noindent\textbf{Preventing information leakage.}
An annotator can look ahead to see whether an action succeeded. The input used to train the agent at that point must exclude later frames, the rest of the utterance and any tool response still in transit. If speech was interrupted, the transcript alone may also leave it unclear how much of the reply the device played~\citep{wang2026pace,liu2026speechcentric}.

\noindent\textbf{Synthetic interactions.}
Scripts let researchers choose when an interruption or handoff occurs. Realtime-Venus~\citep{venus2026realtime} places speech, video and actions on a common clock. In AmphionLive's delegation data~\citep{li2026amphionlive}, a script inserts progress updates into pauses in the conversation. The script calls for a completion announcement only after the final result arrives.

For tasks that change the environment, the order of events can matter even when the final state is correct. A booking, for example, may match the itinerary yet precede the user's confirmation. VoiceChat~\citep{nvidia2026voicechat} simulates calls before synthesizing speech, retaining the calls and their results for each dialogue. Qwen-Audio-3.1-Realtime~\citep{alibaba2026qwenaudio} also specifies the initial state of the environment and the conditions for completion.

\noindent\textbf{Recorded interactions and task demonstrations.}
Scripts let researchers place an interruption at a chosen point in a task. Recordings can preserve the timing of spontaneous turns and the events on screen that precede them. Gander~\citep{orantqing2026gander} generates dialogue from screen observations and actions in existing and synthetic trajectories. In Jarvis-Omni~\citep{wang2026jarvis}, recorded gameplay, synthetic speech and reviewed teacher labels train a gate to decide when to intervene. These demonstrations show when to act, but judging success also requires a record of the resulting environment state.

\FloatBarrier
\subsubsection{Supervised Learning of Tool Use and Delegation}
\label{sec:6-2-2}

SFT uses demonstrations to teach the frontend when to call a tool or delegate a request. In Figure~\ref{fig:ch6-task-lifecycle}, for instance, the user's correction forms part of the input, and the recorded call gives the target function name and arguments. Models differ in how they represent these targets alongside speech. VoiceChat~\citep{nvidia2026voicechat} predicts calls and reply text on parallel channels. Duopra~\citep{chen2026duopra} interleaves private actions, public text and control tokens in a single sequence. Its loss covers the Thinker's outputs, with tool results serving as context for later predictions.

In VoiceChat~\citep{nvidia2026voicechat}, even the frames before a call carry a training signal. The function channel predicts padding whenever no action is due. A start token marks the first frame of a call. The function name and arguments follow. The returned value enters the context but contributes no loss. The distinction matters when the agent can acknowledge a request before it has enough information to call a tool. Separate channels allow the two actions to have different timing targets.

\noindent\textbf{Labeling delegation decisions.}
The same question can carry different delegation labels depending on how the demonstrations were produced. For AmphionLive-1.0's EmiliaDuplex data~\citep{li2026amphionlive}, a generator assigns requests to the frontend or backend according to routing guidelines. SALMONN-duo~\citep{yu2026salmonnduo} labels single-turn questions according to whether the frontend can answer them correctly on its own. Under this criterion, improving the frontend can change which questions warrant delegation.

\Needspace{9\baselineskip}\subsubsection{Reinforcement Learning for Task Execution}
\label{sec:6-2-3}

RL methods differ in how they assign credit for a handoff. A routing reward can score the decision against a reference label before any tool runs. An execution reward depends on what follows, sometimes over several calls or an entire dialogue. Table~\ref{tab:ch6-training} compares both forms of reward with supervised targets and identifies which components each method updates.

\noindent\textbf{Routing and execution rewards.}
Jarvis-Audio~\citep{wang2026jarvis} trains its routing policy on utterance prefixes of different lengths. Incomplete requests carry the label \emph{listen}. For each prefix, the gate draws eight samples from a distribution over three actions (listen, answer directly, or delegate). GRPO rewards agreement with the label and updates only the routing adapter.

In Stage~2b, Duopra~\citep{chen2026duopra} retains the Stage~2a reward for replayed tasks. For five new task families, it scores the entire request across both execution routes. For a completed request with a grounded answer, the reward decreases in steps as action latency increases. For accurately reported partial completion, the reward depends on the fraction of steps executed correctly.

Intermediate feedback helps distinguish a correct first attempt from a successful retry, even when both leave the environment in the same state. Qwen-Audio-3.1-Realtime~\citep{alibaba2026qwenaudio} supplements comparisons of complete conversations for the same task with feedback at milestones and individual turns. At each milestone, it saves the dialogue and database state so that several continuations can be sampled from the same point. Within a turn, it checks the proposed call for errors such as an unsupported argument or an unauthorized write.

\begin{table}[!htb]
\centering\small
\caption{Learning signals and parameter updates in interactive task execution. Supervised methods learn from recorded actions. Reinforcement learning can reward the routing decision itself or the outcome of execution.}
\label{tab:ch6-training}
\setlength{\tabcolsep}{3pt}\renewcommand{\arraystretch}{1.11}
\svCells
\begin{tabularx}{\linewidth}{@{}E{.064\linewidth} E{.221\linewidth} E{.225\linewidth} E{.209\linewidth} Y@{}}
\toprule
\svCol{Stage} & \svCol{Model} & \svCol{Training signal} & \svCol{Updated component} & \svCol{Execution context} \\
\midrule
\multirow[t]{4}{*}{SFT} & VoiceChat~\citep{nvidia2026voicechat} & Calls and reply text & Dialogue model & Traces from executable tools \\
\addlinespace[1.5pt]
& Duopra (Stage~1)~\citep{chen2026duopra} & Public text, private actions and control tokens & Thinker layers and final normalization & Reference traces \\
\addlinespace[1.5pt]
& Realtime-Venus~\citep{venus2026realtime} & Handoff and reply & Thinker & Timed events \\
\addlinespace[1.5pt]
& AmphionLive-1.0~\citep{li2026amphionlive} & Delegation and yielding & Thinker LoRA, fusion, yield head & Scripted updates \\
\midrule
\multirow[t]{4}{*}{RL} & Jarvis-Audio~\citep{wang2026jarvis} & Routing choice & Gate LoRA & Labeled prefixes \\
\addlinespace[1.5pt]
& SALMONN-duo~\citep{yu2026salmonnduo} & Safety, cost, success & Frontend policy & API backend \\
\addlinespace[1.5pt]
& Duopra (Stage~2b)~\citep{chen2026duopra} & Request outcome, timing and cost & Thinker LoRA only & Direct calls or calls via a frozen backend \\
\addlinespace[1.5pt]
& Qwen-Audio-3.1-\allowbreak Realtime~\citep{alibaba2026qwenaudio} & Turn, milestone and dialogue rewards & Audio agent policy & Stateful tools \\
\bottomrule
\end{tabularx}
\end{table}

\FloatBarrier
\Needspace{8\baselineskip}
\phantomsection\label{sec:6-2-4}
\noindent\textbf{The cost of delegation.}
Two policies can complete the same task at different costs. Duopra~\citep{chen2026duopra} penalizes duplicate execution and applies a cost to successful single-step delegation when the required tool is visible to the frontend. SALMONN-duo~\citep{yu2026salmonnduo} penalizes delegation on $\tau$-Voice when the backend provides information without calling a tool. The backend runs through an API, and the frontend receives the policy update while the speech synthesizer continues supervised training~\citep{yu2026salmonnduo}. Adding the cost penalty to the task and safety rewards reduced delegation from 71.8\% to 62.7\% of response turns. Overall task success rose from 63\% to 64\%, while both safety metrics worsened.

\FloatBarrier

\subsection{Evaluation of Agentic Interaction}
\label{sec:6-3}

\begin{figure}[!htb]
  \centering
  \includegraphics[width=\linewidth]{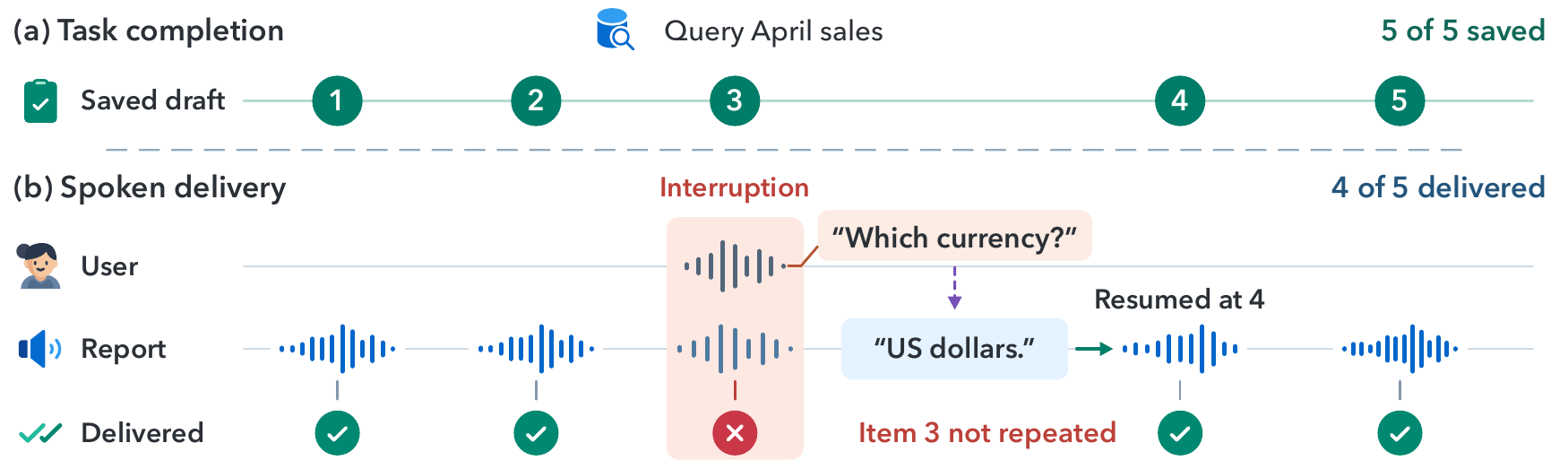}
  \caption{Execution and delivery in a sales report. (a) The call selects April and the draft contains all five figures. (b) An interruption masks item 3. Playback resumes at item 4, leaving one figure unreported.}
  \label{fig:ch6-execution-evidence}
\end{figure}

In Figure~\ref{fig:ch6-execution-evidence}(a), the agent retrieves and saves all five April sales figures. The playback log in Figure~\ref{fig:ch6-execution-evidence}(b) shows that item~3 overlaps the interruption and is never repeated. In full-duplex dialogue, an interruption can account for such a discrepancy even when the task itself succeeds~\citep{lu2026speaking}. Locating the omission requires comparing the calls the agent made, the changes recorded in the environment and the audio played by the client~\citep{lu2025toolsandbox,ray2026tauvoice,he2026joibenchtask}.

\Needspace{9\baselineskip}
\subsubsection{Tool Use and Task Success}
\label{sec:6-3-1}

\noindent\textbf{Checking tool calls and their effects.}
The revised call in Figure~\ref{fig:ch6-task-lifecycle} should change the departure date from Thursday to Friday while preserving the route shown on screen. Inspecting only the final call would leave earlier errors undetected. ToolSandbox checks intermediate milestones and the resulting state of the environment~\citep{lu2025toolsandbox}, while AudioAgentBench traces how errors propagate across turns~\citep{liu2026audioagentbench}. FDB~v3 counts a trial as successful (\emph{pass@1}) only if the agent calls exactly the required tools and supplies semantically correct arguments for every call. It reports the timing of the first call separately, relative to the end of the user's utterance~\citep{lin2026fdb3}.

\noindent\textbf{User intervention across evaluation protocols.}
The protocols reviewed in Section~\ref{review:sec:7-3} vary in how closely the caller's behavior depends on the agent's response. Fixed recordings give every run the same input~\citep{lin2026fdb3,liu2026audioagentbench}. In DuplexLedger~\citep{li2026duplexledger}, a scripted interruption is triggered only after at least 500~ms of continuous agent speech is detected. An adaptive caller can also respond to the content of the reply~\citep{ray2026tauvoice,he2026joibenchtask}.

To isolate the effect of the runtime harness, the Jarvis study~\citep{wang2026jarvis} compares two harnesses on $\tau$-Voice while holding the frontend, admission gate and backend fixed. In separate scripted tests, removing playback receipts caused some reports to be marked as delivered despite incomplete playback.

Even studies that use $\tau$-Voice give callers different opportunities to intervene. The original benchmark~\citep{ray2026tauvoice} pairs full-duplex dialogue with verifiable task outcomes. Qwen-Audio-3.1-Realtime~\citep{alibaba2026qwenaudio} uses a half-duplex variant with speech input and text output. SALMONN-duo~\citep{yu2026salmonnduo} disables interruptions and backchannels in its main evaluation and tests inserted questions separately. A task success rate measured with interruptions disabled provides little evidence about recovery after a caller interrupts.

\FloatBarrier
\subsubsection{Task Continuity and Result Delivery}
\label{sec:6-3-2}

When a user changes a request or interrupts a report, some of the agent's earlier obligations may still stand.

\noindent\textbf{Request revision.}
Joi-Bench-Task scores compliance with a change separately from completion of the revised set of tasks. The study tested five voice agents on 140 cases each, with 20 cases per condition~\citep{he2026joibenchtask}. When the caller added a task, Grok Voice 3.0 reported the added result in all 20 cases, but only 10 met the criterion for obtaining and reporting all six results~\citep{he2026joibenchtask}.

\noindent\textbf{Interruption and resumption.}
After a pause request, the agent should wait for the user to return. A follow-up question calls for an answer before the report resumes. All five voice agents in Joi-Bench-Task answered the intervening questions. Across these agents, the mean resumption rate was 49\% after a question and 74\% after a pause~\citep{he2026joibenchtask}. Under this protocol, answering the question did not guarantee a return to the unfinished report. The two outcomes warrant separate scores.

\noindent\textbf{Result completeness.}
In Figure~\ref{fig:ch6-execution-evidence}(b), the user's question overlaps item~3 and playback resumes at item~4. The transcript contains all five items, yet the device never repeats the third. Joi-Bench-Task~\citep{he2026joibenchtask} captures this gap by scoring resumption per case and omissions per item. It excludes items spoken during an interruption from the count of delivered results.

For an audiovisual agent, the same exchange can satisfy a requirement to display both fares and fall short of a requirement to read them aloud (Figure~\ref{fig:ch6-task-lifecycle}). Evaluation must specify whether delivery requires speech, a visible result, or both. A playback log establishes what the device played, leaving open what the user understood.

Across sessions, memory tests can establish whether an agent retrieves earlier facts~\citep{huang2026m3exam,bei2026memgallery}. To resume an unfinished task, the agent must also check whether a saved result is still current and identify the items it has yet to deliver~\citep{wang2026pace,wang2026jarvis}.

\FloatBarrier
\Needspace{25\baselineskip}\subsubsection{Timing of Execution and Delivery}
\label{sec:6-3-3}

\begin{figure}[!htb]
  \centering
  \includegraphics[width=\linewidth]{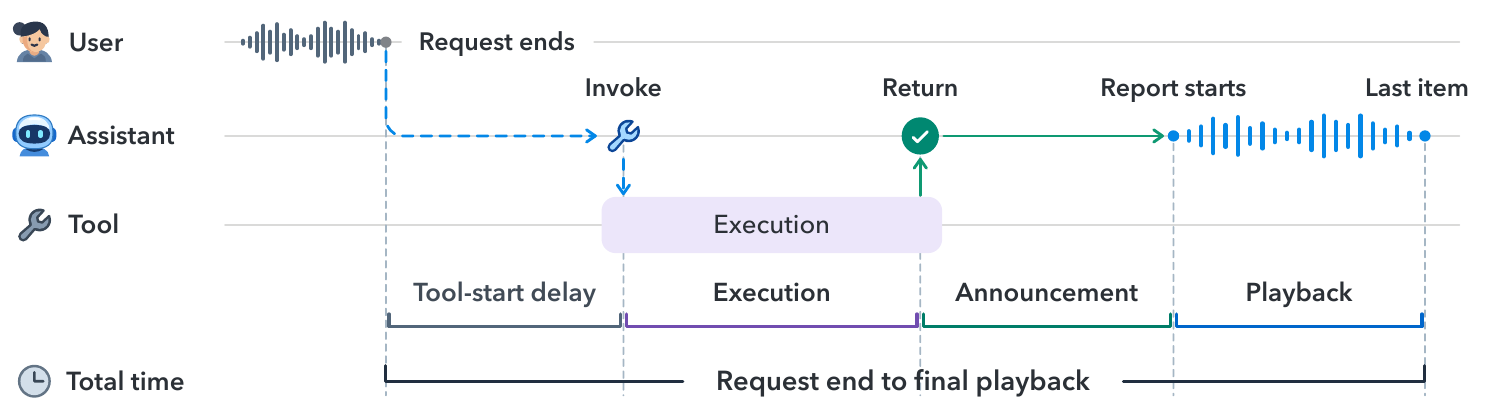}
  \caption{Timing of a single tool call. Arrows trace the request, invocation, return and spoken report. Announcement latency ends when the agent starts reporting the result~\citep{he2026joibenchtask}.}
  \label{fig:ch6-latency}
\end{figure}

\noindent\textbf{When timing starts and ends.}
An agent may start speaking well before it gives the first useful result or finishes the report. Figure~\ref{fig:ch6-latency} separates two intervals for a single call. Tool-start latency runs from the end of the request or the last relevant clarification to the start of the call. Announcement latency runs from successful tool completion to the first words reporting the result. An acknowledgment alone does not end this interval~\citep{he2026joibenchtask}.

\noindent\textbf{Early tool calls.}
For a lookup initiated while the user is still speaking~\citep{zhang2026heartbeat,hooper2026sia}, subtracting the end time of the request from the invocation time gives a negative offset. Its magnitude records how early the call began. Whether that lead saves time depends on whether the result still applies once the user finishes the request.

\noindent\textbf{Parallel execution.}
While the frontend listens, independent calls can run concurrently~\citep{he2026joibenchtask}. If the second call needs the output of the first, it must wait. Reporting the first result while the second call is pending requires an interface that permits incremental delivery. A fair comparison holds the task, the dependencies between calls and the criterion for completion fixed.

\noindent\textbf{Time to completion.}
For an interrupted report, one measure of the user's wait runs from the last relevant request until the device plays the last required item. Restricting the calculation to completed reports can make a system that omits difficult items appear fast. Qwen-Audio-Agent~\citep{deng2026qaa} measures a narrower interval. It compares execution times only on turns that every configuration completed and stops timing before reply generation. Interpreting these times requires knowing the fraction of turns retained. The interval also excludes the subsequent wait for the spoken reply.

A request can change while a tool is running or while the agent is reporting the result. The architecture determines which component can revise the task, and training shapes when it does so. To judge whether the revision took effect, evaluators must trace the latest instruction through the resulting change in the environment to the information actually delivered. Section~\ref{review:sec:chapter-7} examines how datasets and benchmarks capture these events.

\FloatBarrier

%% file: 07-datasets-evaluation.tex
\begingroup
\definecolor{chSevenInk}{HTML}{212F40}
\definecolor{chSevenName}{HTML}{204663}
\definecolor{chSevenMuted}{HTML}{52667A}
\definecolor{chSevenCheck}{HTML}{007A65}
\definecolor{chSevenDash}{HTML}{9DAEBD}
\definecolor{bmTeal}{HTML}{006A5B}
\definecolor{bmMuted}{HTML}{52667A}
\newcommand{\svSevenMark}[3]{\leavevmode\raisebox{-.143em}[.743em][.143em]{\includegraphics[page=#1,width=#3em]{assets/ch07/an-marks.pdf}}}
\renewcommand{\bmHead}[1]{\svCol{#1}}
\renewcommand{\bmZone}[1]{{\sffamily\bfseries\color{chSevenMuted}#1}}
\renewcommand{\bmVert}[1]{\rotatebox{90}{\sSeven{#1}}}
\renewcommand{\svName}[1]{\textcolor{chSevenName}{#1}}
\renewcommand{\bmYes}{\textcolor{chSevenCheck}{\raisebox{.048em}{\scalebox{.76}{\faCheck}}}}
\renewcommand{\bmNo}{\textcolor{chSevenDash}{\raisebox{.04em}{\scalebox{.85}[1.10]{\textendash}}}}
\renewcommand{\bmA}{\svSevenMark{1}{Audio}{.96}}
\renewcommand{\bmV}{\svSevenMark{2}{Video}{.99}}
\renewcommand{\bmT}{\svSevenMark{3}{Text}{.93}}
\renewcommand{\bmAV}{\bmA\hspace{.12em}\bmV}
\renewcommand{\bmVT}{\bmV\hspace{.12em}\bmT}
\renewcommand{\bmAVT}{\bmA\hspace{.11em}\bmV\hspace{.11em}\bmT}
\newcommand{\sSeven}[1]{{\fontspec{texgyreheroscn-bold.otf}[Scale=.95]\color{chSevenInk}#1}}
\newcommand{\ssSeven}[2]{\shortstack[c]{\sSeven{\vphantom{Spk}#1}\\\sSeven{\vphantom{Spk}#2}}}
\newcommand{\chSevenGroup}[2]{\svSevenMark{#1}{}{1.04}\hspace{.42em}\bmHead{#2}}
\renewcommand{\svBand}[4]{\noalign{\vskip1.45pt}\multicolumn{#1}{@{}l@{}}{\chSevenGroup{#2}{#3}}\\[.85pt]}
\newcommand{\svVideoOut}{\svSevenMark{9}{Video}{1.01}}
\providecommand{\bmSpeech}{}\renewcommand{\bmSpeech}{\svSevenMark{4}{Speech}{1.01}}
\providecommand{\bmMotion}{}\renewcommand{\bmMotion}{\svSevenMark{5}{Face}{.93}}
\providecommand{\bmAction}{}\renewcommand{\bmAction}{\svSevenMark{6}{Tool}{.99}}
\providecommand{\bmExec}{}\renewcommand{\bmExec}{\bmSpeech\hspace{.12em}\bmAction}
\providecommand{\bmVideoReply}{}\renewcommand{\bmVideoReply}{\bmSpeech\hspace{.12em}\svVideoOut}
\patchcmd{\section}{\Needspace{14\baselineskip}}{\Needspace{8\baselineskip}}%
  {}{\PackageWarning{survey}{Using the template's default section reserve}}
\preto\subsection{\Needspace{8\baselineskip}}
\titlespacing*{\section}{0pt}{12pt plus 2pt minus 1pt}{6pt}
\titlespacing*{\subsection}{0pt}{8pt plus 2pt minus 3pt}{4pt minus 2pt}

\newfontface\chLabelFace{texgyreheros-bold.otf}[Scale=1]
\setlength{\emergencystretch}{1em}
\newcommand{\chLabelStyle}{\fontsize{8.95pt}{12pt}\selectfont\chLabelFace\color{chSevenInk}}
% Inline marks use the same pages of the vector key as the table bands.
\newcommand{\chTerm}[2]{{\chLabelStyle\leavevmode\raisebox{.047em}[0pt][0pt]{\svSevenMark{#1}{}{.90}}\kern.285em\nobreak#2}}
\newcommand{\chKey}[1]{\mbox{\chLabelStyle#1}}

\section{Datasets and Benchmarks for Interaction}
\label{review:sec:chapter-7}
\setlength{\parskip}{3pt minus 2pt}

\noindent This section reviews the datasets and benchmarks used to study interaction models.
We compare datasets by the signals and annotations they provide for speech, visual events, and task execution (Table~\ref{review:tab:public-interaction-data}).
We examine how benchmarks assess the content, timing, and audiovisual quality of responses, as well as the outcomes of actions taken on the user's behalf.\par
\Needspace{37\baselineskip}
\subsection{Interaction Datasets}
\label{review:sec:7-1}
\setlength{\parskip}{3pt minus 2pt}
\noindent\begin{minipage}{\linewidth}
\begingroup
\captionsetup{type=table,skip=5pt}
\caption{Signals and annotations in interaction datasets.}
\label{review:tab:public-interaction-data}

\svNarrowCells\centering\fontsize{7.5}{8.7}\selectfont\setlength{\tabcolsep}{1.32pt}\renewcommand{\arraystretch}{1.13}
\noindent\begin{tabular*}{\linewidth}{@{}l@{\extracolsep{\fill}\hskip 3.7pt}lll*{5}{c}lll@{}}
\toprule
\multicolumn{4}{@{}c}{\bmZone{Dataset and provenance}} & \multicolumn{5}{c}{\bmZone{Data provided}} & \multicolumn{3}{c@{}}{\bmZone{Supervision and access}}\\
\cmidrule(r){1-4}\cmidrule(lr){5-9}\cmidrule(l){10-12}
\bmHead{Dataset} & \bmHead{Scale} & \bmHead{Source} & \bmHead{Lang.} & \shortstack{{\bmA}\\\sSeven{Audio}} & \shortstack{{\bmV}\\\sSeven{Video}} & \ssSeven{Speaker}{tracks} & \ssSeven{Mesh}{or pose} & \ssSeven{Tool}{labels} & \bmHead{Annotations} & \bmHead{Use} & \bmHead{Access} \\
\midrule
\svBand{12}{7}{Speech and turn-taking}{}
\href{https://huggingface.co/datasets/ICTNLP/InstructS2S-200K}{\svName{InstructS2S-200K}}~\citep{fang2025llamaomni,fang2025instructs2s} & 200k dialogues & TTS & EN & \svData{Audio} & Multi-turn speech & Train & \href{https://huggingface.co/datasets/ICTNLP/InstructS2S-200K}{\svDirect{Public}} \\
\href{https://huggingface.co/datasets/MultiTalk/MultiTalkPT}{\svName{MultiTalkPT}}~\citep{wang2026multitalk} & 54.4k h & TTS & EN/ZH & \svData{Audio,Tracks} & Word alignments & Train & \href{https://huggingface.co/datasets/MultiTalk/MultiTalkPT}{\svDirect{Public}} \\
\href{https://huggingface.co/datasets/MultiTalk/MultiTalkFT}{\svName{MultiTalkFT}}~\citep{wang2026multitalk} & 3.2k h & TTS & EN/ZH & \svData{Audio,Tracks} & Roles and speakers & Train & \href{https://huggingface.co/datasets/MultiTalk/MultiTalkFT}{\svDirect{Public}} \\
\href{https://catalog.ldc.upenn.edu/LDC2005S13}{\svName{Fisher English}}~\citep{ch7fisher} & 11,699 calls & Phone (\href{https://catalog.ldc.upenn.edu/LDC2004S13}{I}, \href{https://catalog.ldc.upenn.edu/LDC2005S13}{II}) & EN & \svData{Audio,Tracks} & Transcripts (\href{https://catalog.ldc.upenn.edu/LDC2004T19}{I}, \href{https://catalog.ldc.upenn.edu/LDC2005T19}{II}) & Corpus & \href{https://catalog.ldc.upenn.edu/LDC2005S13}{\svLimited{License}} \\
\href{https://huggingface.co/datasets/otoearth/otoSpeech-full-duplex-turn-104h}{\svName{otoSpeech 104h}}~\citep{oto2026turn} & 420 dialogues & Recorded & EN & \svData{Audio,Tracks} & Turn events & Corpus & \href{https://huggingface.co/datasets/otoearth/otoSpeech-full-duplex-turn-104h}{\svLimited{Request}} \\
\href{https://huggingface.co/datasets/TheAgenticDataCompany/open-yap-1k}{\svName{Open Yap 1K (sample)}}~\citep{oy2026openyap} & 8.92 h (16 chats) & Recorded & EN & \svData{Audio,Tracks} & Word timestamps & Corpus & \href{https://huggingface.co/datasets/TheAgenticDataCompany/open-yap-1k}{\svLimited{Partial}} \\
\href{https://huggingface.co/datasets/sarulab-speech/DuplexChat}{\svName{DuplexChat}}~\citep{nakata2026duplexchat} & 22.6M spans & Podcasts & EN/JA & \svData{} & Span manifest & Corpus & \href{https://huggingface.co/datasets/sarulab-speech/DuplexChat}{\svLimited{Partial}} \\
\href{https://huggingface.co/datasets/qualialabsAI/SmoothConv}{\svName{SmoothConv}}~\citep{aslp2026smoothconv} & 100.53 h & Recorded & ZH & \svData{Audio,Tracks} & Expert turn labels & Corpus & \href{https://huggingface.co/datasets/qualialabsAI/SmoothConv}{\svDirect{Public}} \\
\href{https://huggingface.co/datasets/qualialabsAI/DuplexConv}{\svName{DuplexConv}}~\citep{aslp2026duplexconv} & 2,000.21 h & Recorded & ZH & \svData{Audio,Tracks} & Turns and context & Corpus & \href{https://huggingface.co/datasets/qualialabsAI/DuplexConv}{\svDirect{Public}} \\
\href{https://huggingface.co/datasets/ASLP-lab/HumDial-FDBench}{\svName{HumDial-FDBench}}~\citep{wang2026humdial} & 5,000 cases & Acted & EN/ZH & \svData{Audio,Tracks} & Turn events & Test & \href{https://huggingface.co/datasets/ASLP-lab/HumDial-FDBench}{\svDirect{Public}} \\
\svBand{12}{2}{Audiovisual input}{}
\href{https://groups.inf.ed.ac.uk/ami/corpus/}{\svName{AMI}}~\citep{carletta2006ami} & 100 h & Meetings & EN & \svData{Audio,Video,Tracks} & Speaker transcripts & Corpus & \href{https://groups.inf.ed.ac.uk/ami/download/}{\svDirect{Public}} \\
\href{https://huggingface.co/datasets/betterup/candor-raw}{\svName{CANDOR}}~\citep{reece2023candor} & 1,656 calls & Video calls & EN & \svData{Audio,Video,Tracks} & Turns and cues & Corpus & \href{https://huggingface.co/datasets/betterup/candor-raw}{\svLimited{Request}} \\
\href{https://mn.cs.tsinghua.edu.cn/avqa/}{\svName{AVQA}}~\citep{yang2022avqa} & 57,335 pairs & Video clips & ZH/EN & \svData{} & QA, features, IDs & Train/test & \href{https://mn.cs.tsinghua.edu.cn/avqa/}{\svLimited{Partial}} \\
\href{https://huggingface.co/datasets/facebook/EgoAVU_data}{\svName{EgoAVU-Instruct}}~\citep{seth2026egoavu} & 3M pairs & Egocentric & EN & \svData{} & Timed QA, IDs & Train & \href{https://huggingface.co/datasets/facebook/EgoAVU_data}{\svLimited{Partial}} \\
\href{https://huggingface.co/datasets/declare-lab/MELD}{\svName{MELD}}~\citep{poria2019meld} & 1,433 dialogues & TV drama & EN & \svData{Audio,Video} & Emotion, sentiment & Train/test & \href{https://huggingface.co/datasets/declare-lab/MELD}{\svDirect{Public}} \\
\href{https://huggingface.co/datasets/google/liveav-bench}{\svName{LiveAV-Bench}}~\citep{escobar2026liveavbench} & 15 public clips & Video + TTS & EN & \svData{Audio,Video} & 41 expectations & Test & \href{https://huggingface.co/datasets/google/liveav-bench}{\svLimited{Partial}} \\
\svBand{12}{9}{Audiovisual output}{}
\href{https://voca.is.tue.mpg.de/}{\svName{VOCASET}}~\citep{cudeiro2019voca} & 480 sequences & Recorded & EN & \svData{Audio,Motion} & Face mesh, 12 spk. & Corpus & \href{https://voca.is.tue.mpg.de/download.php}{\svLimited{Request}} \\
\href{https://doi.org/10.1145/3136755.3136780}{\svName{NoXi}}~\citep{cafaro2017noxi} & 84 sessions & Video calls & 7 langs. & \svData{Audio,Video,Tracks,Motion} & Turns, engagement & Corpus & \href{https://perceptualui.org/datasets/Dataset_NoXi/}{\svLimited{Request}} \\
\href{https://huggingface.co/datasets/facebook/seamless-interaction}{\svName{Seamless Interaction}}~\citep{avseamless} & $>$4,000 h & Recorded & EN & \svData{Audio,Video,Tracks,Motion} & Paired views, pose & Corpus & \href{https://huggingface.co/datasets/facebook/seamless-interaction}{\svDirect{Public}} \\
\svBand{12}{6}{Task dialogue and tool use}{}
\href{https://spokenwoz.github.io/}{\svName{SpokenWOZ}}~\citep{si2023spokenwoz} & 5,700 dialogues & Role play & EN & \svData{Audio,Tracks} & Dialogue state & Train/test & \href{https://spokenwoz.github.io/}{\svDirect{Public}} \\
\href{https://huggingface.co/datasets/Team-ACE/ToolACE}{\svName{ToolACE}}~\citep{liu2025toolace} & 11.3k examples & Synthetic & EN/ZH & \svData{Tools} & Calls, arguments & Train & \href{https://huggingface.co/datasets/Team-ACE/ToolACE}{\svDirect{Public}} \\
\href{https://huggingface.co/datasets/AmphionLive/EmiliaDuplex}{\svName{EmiliaDuplex}}~\citep{amphionlive2026emiliaduplex} & 2.02M sessions & Synthetic & 10 langs. & \svData{Audio,Tracks,Tools} & QA, calls, routing & Train & \href{https://huggingface.co/datasets/AmphionLive/EmiliaDuplex}{\svDirect{Public}} \\
\href{https://huggingface.co/datasets/LiquidAI/audio-fc}{\svName{AudioFC}}~\citep{liquid2026audiofc} & 1,000 scenarios & TTS & EN & \svData{Audio,Tools} & Call or clarify & Test & \href{https://huggingface.co/datasets/LiquidAI/audio-fc}{\svDirect{Public}} \\
\href{https://github.com/DanielLin94144/Full-Duplex-Bench}{\svName{FDB v3}}~\citep{lin2026fdb3} & 100 recordings & Recorded & EN & \svData{Audio,Tools} & Revisions, calls & Test & \href{https://drive.google.com/file/d/1SO_4MTazWQ_jvCx0dtmpQ-t40bdd07yz/view?usp=sharing}{\svDirect{Public}} \\
\bottomrule
\end{tabular*}
\par\vskip4pt{\raggedright\fontsize{8}{9.7}\selectfont \bmYes\ in the listed release\hfill\svDirect{Public} (direct download)\hfill\svLimited{Request} (approval)\quad\svLimited{License} (separate agreement)\hfill\svLimited{Partial} (sample or missing source media)\par}
\endgroup
\end{minipage}
\par\vspace{4pt minus 3pt}

\noindent For \chTerm{7}{speech and \mbox{turn-taking}}, InstructS2S-200K uses text-to-speech synthesis to convert written instruction--response pairs into spoken exchanges~\citep{fang2025llamaomni,fang2025instructs2s}.
Separate audio tracks for each speaker preserve the timing of pauses and overlaps in natural conversation~\citep{ch7fisher}.
Scripted recordings~\citep{wang2026humdial} and synthetic dialogues~\citep{wang2026multitalk} can target specific events such as backchannels and interruptions.
For \chTerm{2}{audiovisual input}, synchronized recordings link each speaker's voice to their visible behavior~\citep{carletta2006ami,reece2023candor}.
Visual context also supports question answering~\citep{yang2022avqa}, emotion recognition~\citep{poria2019meld}, and event detection during live dialogue~\citep{escobar2026liveavbench}.\par

\noindent For \chTerm{9}{audiovisual output}, VOCASET pairs speech with the speaker's facial motion~\citep{cudeiro2019voca}.
Recordings of both participants, as in Seamless Interaction, also capture how the listener reacts while the other person speaks~\citep{avseamless,cafaro2017noxi}.
Datasets for \chTerm{6}{task dialogue and tool use} annotate dialogue states~\citep{si2023spokenwoz} and the functions and arguments needed to act on a request~\citep{liu2025toolace}.
Spoken tasks include handling a correction mid-request~\citep{lin2026fdb3}, deciding whether to ask for clarification before calling a tool~\citep{liquid2026audiofc}, and delegating work to a backend agent~\citep{amphionlive2026emiliaduplex}.\par

\Needspace{49\baselineskip}
\subsection{Benchmark Coverage}
\label{review:sec:7-2}
\setlength{\parskip}{3pt minus 2pt}

\noindent Table~\ref{review:tab:interaction-coverage} groups 75 benchmarks and evaluation protocols into eight categories by primary objective.
We include evaluations with documented tasks and scoring rules.
The input and output columns list the modalities used across tasks within the stated \chKey{scope}.
A check marks a capability scored by at least one of those tasks.\par
\noindent\begin{minipage}{\linewidth}
\begingroup
\captionsetup{type=table}
\caption{Capabilities evaluated by interaction benchmarks.}
\label{review:tab:interaction-coverage}

\svCells\centering\fontsize{7.5}{8.75}\selectfont\setlength{\tabcolsep}{1.30pt}\renewcommand{\arraystretch}{1.012}
\begin{tabular*}{\linewidth}{@{}l@{\extracolsep{\fill}\hskip 3.8pt}cccll*{10}{w{c}{9.5pt}}@{}}
\toprule
\multicolumn{6}{c}{\bmZone{Benchmark and task setting}} & \multicolumn{3}{c}{\bmZone{Response}} & \multicolumn{3}{c}{\bmZone{Dialogue}} & \multicolumn{2}{c}{\bmZone{Context}} & \multicolumn{2}{c}{\bmZone{Action}}\\
\cmidrule(r){1-6}\cmidrule(lr){7-9}\cmidrule(lr){10-12}\cmidrule(lr){13-14}\cmidrule(l){15-16}
\bmHead{Benchmark} & \bmHead{Ref. yr} & \bmHead{In} & \bmHead{Out} & \bmHead{Task} & \bmHead{Scope} & \bmVert{Content} & \bmVert{Voice} & \bmVert{Visual} & \bmVert{Floor} & \bmVert{Time} & \bmVert{Initiative} & \bmVert{Memory} & \bmVert{Resume} & \bmVert{Call} & \bmVert{State} \\
\midrule
\svBand{16}{7}{Audio and speech understanding}{}
\href{https://huggingface.co/blog/big-bench-audio-release}{\svName{Big Bench Audio}} & 2024 & \bmA\hspace{.12em}\bmT & \bmSpeech\hspace{.12em}\bmT & Reasoning QA & 1,000 questions & \bmYes & \bmNo & \bmNo & \bmNo & \bmNo & \bmNo & \bmNo & \bmNo & \bmNo & \bmNo \\
\href{https://proceedings.iclr.cc/paper_files/paper/2025/hash/d36f208919582785db965fe648b9fe59-Abstract-Conference.html}{\svName{MMAU}} & 2025 & \bmA\hspace{.12em}\bmT & \bmT & Audio reasoning & 10,000 MCQs & \bmYes & \bmNo & \bmNo & \bmNo & \bmNo & \bmNo & \bmNo & \bmNo & \bmNo & \bmNo \\
\href{https://huggingface.co/datasets/baichuan-inc/OpenAudioBench}{\svName{OpenAudioBench}} & 2025 & \bmA & \bmSpeech\hspace{.12em}\bmT & Spoken QA & 2,701 prompts & \bmYes & \bmNo & \bmNo & \bmNo & \bmNo & \bmNo & \bmNo & \bmNo & \bmNo & \bmNo \\
\href{https://arxiv.org/abs/2506.21875v3}{\svName{WildSpeech-Bench}} & 2025 & \bmA & \bmSpeech & Natural speech QA & 1,100 queries & \bmYes & \bmYes & \bmNo & \bmNo & \bmNo & \bmNo & \bmNo & \bmNo & \bmNo & \bmNo \\
\href{https://proceedings.iclr.cc/paper_files/paper/2026/hash/5b0f168359c170e6c8d2d7be9a713be4-Abstract-Conference.html}{\svName{EchoMind}} & 2026 & \bmA\hspace{.12em}\bmT & \bmSpeech\hspace{.12em}\bmT & Vocal cues and empathy & 1,137 scripts & \bmYes & \bmYes & \bmNo & \bmNo & \bmNo & \bmNo & \bmNo & \bmNo & \bmNo & \bmNo \\
\href{https://proceedings.iclr.cc/paper_files/paper/2026/hash/34e278fbbd7d6d7d788c98065988e1a9-Abstract-Conference.html}{\svName{MMSU}} & 2026 & \bmA\hspace{.12em}\bmT & \bmT & Speech understanding & 5,000 MCQs & \bmYes & \bmNo & \bmNo & \bmNo & \bmNo & \bmNo & \bmNo & \bmNo & \bmNo & \bmNo \\
\href{https://aclanthology.org/2026.tacl-1.18/}{\svName{VoiceBench}} & 2026 & \bmA & \bmT & Spoken instructions & 6,783 prompts & \bmYes & \bmNo & \bmNo & \bmNo & \bmNo & \bmNo & \bmNo & \bmNo & \bmNo & \bmNo \\
\svBand{16}{2}{Audiovisual understanding}{}
\href{https://arxiv.org/abs/2505.17862v2}{\svName{Daily-Omni}} & 2025 & \bmAVT & \bmT & Cross-modal QA & 1,197 MCQs & \bmYes & \bmNo & \bmNo & \bmNo & \bmNo & \bmNo & \bmNo & \bmNo & \bmNo & \bmNo \\
\href{https://plnguyen2908.github.io/AV-SpeakerBench-project-page/}{\svName{AV-SpeakerBench}} & 2026 & \bmAVT & \bmT & Speaker grounding & 3,212 MCQs & \bmYes & \bmNo & \bmNo & \bmNo & \bmNo & \bmNo & \bmNo & \bmNo & \bmNo & \bmNo \\
\href{https://arxiv.org/abs/2603.19217v1}{\svName{LVOmniBench}} & 2026 & \bmAVT & \bmT & Long-video QA & 1,014 MCQs & \bmYes & \bmNo & \bmNo & \bmNo & \bmNo & \bmNo & \bmNo & \bmNo & \bmNo & \bmNo \\
\href{https://arxiv.org/abs/2609.21392}{\svName{ODU-Bench}} & 2026 & \bmAVT & \bmT & Requests and intent & 2,078 scenes & \bmYes & \bmNo & \bmNo & \bmNo & \bmNo & \bmNo & \bmYes & \bmNo & \bmNo & \bmNo \\
\href{https://proceedings.iclr.cc/paper_files/paper/2026/hash/df5e4da78dfbbfbfad3fcff0c2ce3bd7-Abstract-Conference.html}{\svName{OmniVideoBench}} & 2026 & \bmAVT & \bmT & Joint use of AV cues & 1,000 QA pairs & \bmYes & \bmNo & \bmNo & \bmNo & \bmNo & \bmNo & \bmNo & \bmNo & \bmNo & \bmNo \\
\href{https://proceedings.iclr.cc/paper_files/paper/2026/hash/73bd5afe39a24881b1e5268efc899aaf-Abstract-Conference.html}{\svName{QIVD}} & 2026 & \bmAVT & \bmT & QA and answer timing & 2,900 QA pairs & \bmYes & \bmNo & \bmNo & \bmNo & \bmYes & \bmNo & \bmNo & \bmNo & \bmNo & \bmNo \\
\href{https://doi.org/10.1109/icassp55912.2026.11463959}{\svName{StreamingBench}} & 2026 & \bmAVT & \bmT & Video QA and alerts & 4,250 MCQs, 250 alerts & \bmYes & \bmNo & \bmNo & \bmNo & \bmYes & \bmYes & \bmYes & \bmNo & \bmNo & \bmNo \\
\href{https://proceedings.iclr.cc/paper_files/paper/2026/hash/55dc32df563a35bf406717fb52c118d5-Abstract-Conference.html}{\svName{WorldSense}} & 2026 & \bmAVT & \bmT & Audiovisual reasoning & 3,172 MCQs & \bmYes & \bmNo & \bmNo & \bmNo & \bmNo & \bmNo & \bmNo & \bmNo & \bmNo & \bmNo \\
\svBand{16}{4}{Spoken dialogue and response quality}{}
\href{https://arxiv.org/abs/2508.18240v2}{\svName{MTalk-Bench}} & 2025 & \bmA & \bmSpeech & Multi-turn dialogue & 270 samples & \bmYes & \bmYes & \bmNo & \bmNo & \bmNo & \bmNo & \bmYes & \bmNo & \bmNo & \bmNo \\
\href{https://aclanthology.org/2025.findings-emnlp.933/}{\svName{URO-Bench}} & 2025 & \bmA & \bmSpeech\hspace{.12em}\bmT & Spoken dialogue & 7,329 items, 40 sets & \bmYes & \bmYes & \bmNo & \bmNo & \bmYes & \bmNo & \bmYes & \bmNo & \bmNo & \bmNo \\
\href{https://aclanthology.org/2026.acl-long.1654/}{\svName{Audio MultiChallenge}} & 2026 & \bmA\hspace{.12em}\bmT & \bmSpeech\hspace{.12em}\bmT & Dialogue consistency & 452 dialogues & \bmYes & \bmNo & \bmNo & \bmNo & \bmNo & \bmNo & \bmYes & \bmNo & \bmNo & \bmNo \\
\href{https://arxiv.org/abs/2604.11594v2}{\svName{HumDial-EIBench}} & 2026 & \bmA & \bmSpeech\hspace{.12em}\bmT & Emotion and empathy & 1,077 items, 4 tasks & \bmYes & \bmYes & \bmNo & \bmNo & \bmNo & \bmNo & \bmYes & \bmNo & \bmNo & \bmNo \\
\href{https://aclanthology.org/2026.acl-long.1615/}{\svName{S2S-Arena}} & 2026 & \bmA & \bmSpeech & Expressive replies & 1,243 samples & \bmYes & \bmYes & \bmNo & \bmNo & \bmNo & \bmNo & \bmNo & \bmNo & \bmNo & \bmNo \\
\href{https://arxiv.org/abs/2607.05365v1}{\svName{SPEARBench}} & 2026 & \bmA & \bmSpeech & Reply naturalness & 5,419 dialogues & \bmNo & \bmYes & \bmNo & \bmYes & \bmYes & \bmNo & \bmNo & \bmNo & \bmNo & \bmNo \\
\svBand{16}{8}{Turn-taking and interruption handling}{}
\href{https://www.isca-archive.org/interspeech_2025/peng25b_interspeech.html}{\svName{FD-Bench}} & 2025 & \bmA & \bmSpeech & User interruptions & 293 dialogues & \bmYes & \bmNo & \bmNo & \bmYes & \bmYes & \bmNo & \bmNo & \bmNo & \bmNo & \bmNo \\
\href{https://doi.org/10.1109/ASRU65441.2025.11433838}{\svName{FDB v1.0}} & 2025 & \bmA & \bmSpeech & Pause, turn, overlap & 727 samples, 4 tasks & \bmYes & \bmNo & \bmNo & \bmYes & \bmYes & \bmNo & \bmNo & \bmNo & \bmNo & \bmNo \\
\href{https://arxiv.org/abs/2509.22243v1}{\svName{FLEXI}} & 2025 & \bmA & \bmSpeech & Turn-taking and alerts & 1,200 cases, 6 scenarios & \bmYes & \bmNo & \bmNo & \bmYes & \bmYes & \bmYes & \bmNo & \bmNo & \bmNo & \bmNo \\
\href{https://proceedings.iclr.cc/paper_files/paper/2025/hash/82f68b38747c406672f7f9f6bab86775-Abstract-Conference.html}{\svName{Talking Turns}} & 2025 & \bmA & \bmSpeech & Turn coordination & 7 h 40 min, 11 users & \bmNo & \bmNo & \bmNo & \bmYes & \bmYes & \bmNo & \bmNo & \bmNo & \bmNo & \bmNo \\
\href{https://arxiv.org/abs/2609.31948v2}{\svName{Duplex-MPE}} & 2026 & \bmA & \bmSpeech & Selective response & 2,000 paired cases & \bmYes & \bmNo & \bmNo & \bmYes & \bmYes & \bmNo & \bmNo & \bmNo & \bmNo & \bmNo \\
\href{https://arxiv.org/abs/2610.17738v1}{\svName{DuplexAct}} & 2026 & \bmA & \bmSpeech & Action and follow-through & 4,691 cases, 8 actions & \bmYes & \bmNo & \bmNo & \bmYes & \bmYes & \bmYes & \bmNo & \bmNo & \bmNo & \bmNo \\
\href{https://arxiv.org/abs/2609.39446v1}{\svName{DuplexAct-Bench}} & 2026 & \bmA & \bmSpeech & Contextual turn-taking & 1,290 trials, 6 behaviors & \bmYes & \bmYes & \bmNo & \bmYes & \bmYes & \bmYes & \bmNo & \bmNo & \bmNo & \bmNo \\
\href{https://doi.org/10.1109/ICASSP55912.2026.11463576}{\svName{FDB v1.5}} & 2026 & \bmA & \bmSpeech & Overlap handling & 499 utterances, 4 types & \bmYes & \bmYes & \bmNo & \bmYes & \bmYes & \bmNo & \bmNo & \bmNo & \bmNo & \bmNo \\
\href{https://aclanthology.org/2026.acl-short.4/}{\svName{FDB v2}} & 2026 & \bmA & \bmSpeech & Staged dialogue & 200 cases, 4 task families & \bmYes & \bmNo & \bmNo & \bmYes & \bmYes & \bmNo & \bmYes & \bmNo & \bmNo & \bmNo \\
\href{https://arxiv.org/abs/2604.21406v2}{\svName{HumDial-FDBench}} & 2026 & \bmA & \bmSpeech & Yield or continue & 5,000 items, 2 groups & \bmYes & \bmNo & \bmNo & \bmYes & \bmYes & \bmNo & \bmNo & \bmNo & \bmNo & \bmNo \\
\href{https://arxiv.org/abs/2606.19595v2}{\svName{IHBench}} & 2026 & \bmA\hspace{.12em}\bmT & \bmSpeech\hspace{.12em}\bmT & Workflow recovery & 428 interruptions & \bmYes & \bmNo & \bmNo & \bmNo & \bmNo & \bmNo & \bmYes & \bmYes & \bmNo & \bmNo \\
\href{https://arxiv.org/abs/2603.16859v4}{\svName{SocialOmni}} & 2026 & \bmAVT & \bmT & Speaker and turn entry & 2,000 Who, 200 core & \bmYes & \bmNo & \bmNo & \bmYes & \bmNo & \bmNo & \bmNo & \bmNo & \bmNo & \bmNo \\
\bottomrule
\end{tabular*}
\par\vskip4pt{\raggedright\fontsize{8}{9.7}\selectfont \bmA\ audio\quad\bmV\ image/video in\quad\bmT\ text, files or UI\quad\bmSpeech\ speech\quad\svVideoOut\ video out\quad\bmMotion\ facial motion\quad\bmAction\ tool/action\par \bmYes\ scored in at least one task\qquad\bmNo\ no documented criterion\hfill Ref. yr: year of the cited source\par}
\endgroup
\end{minipage}
\par\vspace{4pt minus 3pt}

\noindent In \chTerm{7}{audio and speech understanding} tasks, models answer spoken questions, reason about environmental sounds, and interpret vocal cues such as intonation~\citep{chen2026voicebench,zhou2026echomind,ch7mmau,ch7mmsu}.
For \chTerm{2}{audiovisual understanding}, Daily-Omni measures how answer accuracy changes when either the audio or the video is withheld~\citep{zhou2025dailyomni}.
Other tasks ask models to infer user intent~\citep{ch7odu} or identify who is speaking on screen~\citep{ch7avspeaker}.
Benchmarks for \chTerm{4}{spoken dialogue and response quality} assess the consistency, emotional appropriateness, and vocal delivery of replies~\citep{jiang2026s2sarena,gosai2026audiomultichallenge,wang2026humdialei,thebaud2026spearbench}.
In full-duplex dialogue, a key test of \chTerm{8}{\mbox{turn-taking} and interruption handling} is whether the assistant keeps speaking through a backchannel but yields when the user tries to take the floor~\citep{avoverlap,wang2026humdial,avfullbench}.\par
\clearpage

\noindent\begin{minipage}{\linewidth}
\begingroup
\captionsetup{type=table}\ContinuedFloat\captionsetup{list=false}
\caption{Capabilities evaluated by interaction benchmarks \textit{(continued)}.}
\label{review:tab:interaction-coverage-cont}

\svCells\centering\fontsize{7.5}{8.75}\selectfont\setlength{\tabcolsep}{1.30pt}\renewcommand{\arraystretch}{1.012}
\begin{tabular*}{\linewidth}{@{}l@{\extracolsep{\fill}\hskip 3.8pt}cccll*{10}{w{c}{9.5pt}}@{}}
\toprule
\multicolumn{6}{c}{\bmZone{Benchmark and task setting}} & \multicolumn{3}{c}{\bmZone{Response}} & \multicolumn{3}{c}{\bmZone{Dialogue}} & \multicolumn{2}{c}{\bmZone{Context}} & \multicolumn{2}{c}{\bmZone{Action}}\\
\cmidrule(r){1-6}\cmidrule(lr){7-9}\cmidrule(lr){10-12}\cmidrule(lr){13-14}\cmidrule(l){15-16}
\bmHead{Benchmark} & \bmHead{Ref. yr} & \bmHead{In} & \bmHead{Out} & \bmHead{Task} & \bmHead{Scope} & \bmVert{Content} & \bmVert{Voice} & \bmVert{Visual} & \bmVert{Floor} & \bmVert{Time} & \bmVert{Initiative} & \bmVert{Memory} & \bmVert{Resume} & \bmVert{Call} & \bmVert{State} \\
\midrule
\svBand{16}{2}{Streaming and proactive interaction}{}
\href{https://doi.org/10.1109/cvpr52734.2025.01763}{\svName{OmniMMI}} & 2025 & \bmAVT & \bmT & Dialogue and alerts & 2,290 queries & \bmYes & \bmNo & \bmNo & \bmYes & \bmYes & \bmYes & \bmYes & \bmNo & \bmNo & \bmNo \\
\href{https://doi.org/10.1109/cvpr52734.2025.01761}{\svName{OVO-Bench}} & 2025 & \bmVT & \bmT & Video QA and timing & 2,814 QA pairs & \bmYes & \bmNo & \bmNo & \bmNo & \bmYes & \bmYes & \bmYes & \bmNo & \bmNo & \bmNo \\
\href{https://arxiv.org/abs/2507.09313v2}{\svName{ProactiveVideoQA}} & 2025 & \bmAVT & \bmT & Timed video replies & 1,427 examples & \bmYes & \bmNo & \bmNo & \bmNo & \bmYes & \bmYes & \bmNo & \bmNo & \bmNo & \bmNo \\
\href{https://arxiv.org/abs/2612.11004v3}{\svName{AV-DuplexBench}} & 2026 & \bmAV & \bmSpeech & Hold, yield or alert & 845 clips & \bmYes & \bmNo & \bmNo & \bmYes & \bmYes & \bmYes & \bmNo & \bmNo & \bmNo & \bmNo \\
\href{https://arxiv.org/abs/2612.02084v1}{\svName{Charades (online)}} & 2026 & \bmAV & \bmSpeech & Action boundaries & \bmNo & \bmNo & \bmNo & \bmNo & \bmNo & \bmYes & \bmYes & \bmNo & \bmNo & \bmNo & \bmNo \\
\href{https://arxiv.org/abs/2610.28405v1}{\svName{DIVE}} & 2026 & \bmAVT & \bmSpeech & Intervene and respond & 525 instances & \bmYes & \bmNo & \bmNo & \bmYes & \bmYes & \bmYes & \bmNo & \bmNo & \bmNo & \bmNo \\
\href{https://arxiv.org/abs/2610.05775v2}{\svName{InteractionBench}} & 2026 & \bmVT & \bmT & Triggers and updates & 1,060 interactions & \bmYes & \bmNo & \bmNo & \bmNo & \bmYes & \bmYes & \bmYes & \bmNo & \bmNo & \bmNo \\
\href{https://storage.googleapis.com/gweb-uniblog-publish-prod/documents/liveav-bench__evaluating_real-time_audio-visual_full-duplex_assistants.pdf}{\svName{LiveAV-Bench}} & 2026 & \bmAV & \bmSpeech & Dialogue and alerts & 861 tapes, 1,944 moments & \bmYes & \bmNo & \bmNo & \bmYes & \bmYes & \bmYes & \bmNo & \bmNo & \bmNo & \bmNo \\
\href{https://arxiv.org/abs/2610.35439v1}{\svName{Omni-InteractScope}} & 2026 & \bmAVT & \bmT\hspace{.12em}\bmAction & Timed interventions & 1,788 scored targets & \bmYes & \bmNo & \bmNo & \bmNo & \bmYes & \bmYes & \bmYes & \bmNo & \bmYes & \bmNo \\
\href{https://arxiv.org/abs/2611.02835v2}{\svName{Omni-Life}} & 2026 & \bmAVT & \bmSpeech\hspace{.12em}\bmT & Intervention and QA & 400 videos, 1,600 QA & \bmYes & \bmNo & \bmNo & \bmYes & \bmYes & \bmYes & \bmNo & \bmNo & \bmNo & \bmNo \\
\href{https://arxiv.org/abs/2605.17360v3}{\svName{Omni-StreamingEval}} & 2026 & \bmAVT & \bmT & Commentary and alerts & 660 videos & \bmYes & \bmNo & \bmNo & \bmNo & \bmYes & \bmYes & \bmNo & \bmNo & \bmNo & \bmNo \\
\href{https://doi.org/10.18653/2026.emnlp-main.490}{\svName{OmniInteract}} & 2026 & \bmAV & \bmSpeech & Alerts and resumption & 1,430 response slots & \bmYes & \bmNo & \bmNo & \bmYes & \bmYes & \bmYes & \bmNo & \bmYes & \bmNo & \bmNo \\
\href{https://arxiv.org/abs/2605.18577}{\svName{OmniPro}} & 2026 & \bmAVT & \bmT & Probes and live replies & 2,700 samples & \bmYes & \bmNo & \bmNo & \bmNo & \bmYes & \bmYes & \bmYes & \bmNo & \bmNo & \bmNo \\
\svBand{16}{9}{Audiovisual generation}{}
\href{https://doi.org/10.1109/fg59268.2024.10581935}{\svName{REACT 2024}} & 2024 & \bmAV & \bmMotion\hspace{.12em}\svVideoOut & Listener reactions & 806 test clips, 2 tracks & \bmNo & \bmNo & \bmYes & \bmNo & \bmNo & \bmNo & \bmNo & \bmNo & \bmNo & \bmNo \\
\href{https://proceedings.neurips.cc/paper_files/paper/2025/hash/6600458132d025c68a01e82081597b32-Abstract-Conference.html}{\svName{MoChaBench}} & 2025 & \bmA\hspace{.12em}\bmT & \svVideoOut & Talking characters & 200 examples & \bmNo & \bmNo & \bmYes & \bmNo & \bmNo & \bmNo & \bmNo & \bmNo & \bmNo & \bmNo \\
\href{https://arxiv.org/abs/2606.07935v1}{\svName{REACT 2026}} & 2026 & \bmAV & \bmMotion\hspace{.12em}\svVideoOut & Listener reactions & 4 facial reaction tasks & \bmNo & \bmNo & \bmYes & \bmNo & \bmNo & \bmNo & \bmNo & \bmNo & \bmNo & \bmNo \\
\href{https://www.boson.ai/blog/realtime-avatar-bench}{\svName{Realtime Avatar Bench}} & 2026 & \bmAV & \bmSpeech\hspace{.12em}\svVideoOut & Avatar playback & 632 shared clips & \bmNo & \bmNo & \bmYes & \bmNo & \bmYes & \bmNo & \bmNo & \bmNo & \bmNo & \bmNo \\
\href{https://arxiv.org/abs/2610.28402v4}{\svName{StreamEval}} & 2026 & \bmAVT & \bmSpeech\hspace{.12em}\svVideoOut & Avatar interaction & 120 of 300 cases & \bmYes & \bmNo & \bmYes & \bmYes & \bmYes & \bmNo & \bmYes & \bmNo & \bmNo & \bmNo \\
\href{https://arxiv.org/abs/2605.30256v2}{\svName{VideoFDB}} & 2026 & \bmAV & \bmSpeech\hspace{.12em}\svVideoOut & Video calls & 226 test cases & \bmYes & \bmYes & \bmYes & \bmYes & \bmYes & \bmNo & \bmNo & \bmNo & \bmNo & \bmNo \\
\svBand{16}{10}{Multimodal memory}{}
\href{https://arxiv.org/abs/2612.18117v1}{\svName{Beyond Recall}} & 2026 & \bmVT & \bmT & Multimodal recall & 1,269 questions & \bmYes & \bmNo & \bmNo & \bmNo & \bmNo & \bmNo & \bmYes & \bmNo & \bmNo & \bmNo \\
\href{https://arxiv.org/abs/2610.27581v1}{\svName{DuplexLedger}} & 2026 & \bmA & \bmSpeech & Spoken fact updates & 219 of 1,094 sessions & \bmYes & \bmNo & \bmNo & \bmYes & \bmYes & \bmNo & \bmYes & \bmNo & \bmNo & \bmNo \\
\href{https://doi.org/10.18653/v1/2026.acl-long.1892}{\svName{Mem-Gallery}} & 2026 & \bmVT & \bmT & Multimodal recall & 1,711 pairs (487 visual) & \bmYes & \bmNo & \bmNo & \bmNo & \bmNo & \bmNo & \bmYes & \bmNo & \bmNo & \bmNo \\
\href{https://arxiv.org/abs/2605.14906v1}{\svName{MemLens}} & 2026 & \bmVT & \bmT & Multisession memory & 789 questions & \bmYes & \bmNo & \bmNo & \bmNo & \bmNo & \bmNo & \bmYes & \bmNo & \bmNo & \bmNo \\
\href{https://arxiv.org/abs/2606.07402v2}{\svName{M$^3$Test}} & 2026 & \bmVT & \bmT & File and dialogue QA & 5,150 questions & \bmYes & \bmNo & \bmNo & \bmNo & \bmNo & \bmNo & \bmYes & \bmNo & \bmNo & \bmNo \\
\href{https://arxiv.org/abs/2608.05703v1}{\svName{StreamArena}} & 2026 & \bmAVT & \bmT & Streaming assistance & 3,646 tasks & \bmYes & \bmNo & \bmNo & \bmNo & \bmYes & \bmYes & \bmYes & \bmNo & \bmNo & \bmNo \\
\href{https://arxiv.org/abs/2609.32607v1}{\svName{VoxMem}} & 2026 & \bmA\hspace{.12em}\bmT & \bmT & Recall from speech & 3,196 instances & \bmYes & \bmNo & \bmNo & \bmNo & \bmNo & \bmNo & \bmYes & \bmNo & \bmNo & \bmNo \\
\svBand{16}{6}{Tool use and task execution}{}
\href{https://huggingface.co/datasets/FunAudioLLM/SpeechFCEval}{\svName{SpeechFCEval}} & 2025 & \bmA & \bmAction & Function calling & 1,914 requests & \bmNo & \bmNo & \bmNo & \bmNo & \bmNo & \bmNo & \bmNo & \bmNo & \bmYes & \bmNo \\
\href{https://www.isca-archive.org/interspeech_2026/pahwa26_interspeech.html}{\svName{Audio2Tool}} & 2026 & \bmA & \bmAction & Spoken tool requests & $\sim$30k queries (16,843 public) & \bmNo & \bmNo & \bmNo & \bmNo & \bmNo & \bmNo & \bmYes & \bmNo & \bmYes & \bmNo \\
\href{https://arxiv.org/abs/2612.04598v1}{\svName{AudioAgentBench}} & 2026 & \bmA & \bmSpeech\hspace{.12em}\bmAction & Tool use across turns & 221 turns, 6 tasks & \bmYes & \bmNo & \bmNo & \bmNo & \bmYes & \bmNo & \bmYes & \bmNo & \bmYes & \bmNo \\
\href{https://www.liquid.ai/blog/audio-fc-v1.0}{\svName{AudioFC}} & 2026 & \bmA & \bmT\hspace{.12em}\bmAction & Call or clarify & 1,000 scenarios & \bmYes & \bmNo & \bmNo & \bmNo & \bmNo & \bmNo & \bmYes & \bmNo & \bmYes & \bmNo \\
\href{https://proceedings.mlr.press/v306/mao26b.html}{\svName{BFCL Audio}} & 2026 & \bmA\hspace{.12em}\bmT & \bmAction & Function calling & 6.2K tasks, 2 suites & \bmNo & \bmNo & \bmNo & \bmNo & \bmNo & \bmNo & \bmNo & \bmNo & \bmYes & \bmYes \\
\href{https://arxiv.org/abs/2612.32416v2}{\svName{DuplexCUA-Bench}} & 2026 & \bmA\hspace{.12em}\bmT & \bmSpeech\hspace{.12em}\bmAction & Voice-guided GUI & 421 Web/lang., 274 macOS & \bmYes & \bmNo & \bmNo & \bmYes & \bmYes & \bmNo & \bmYes & \bmYes & \bmYes & \bmYes \\
\href{https://arxiv.org/abs/2612.14354v1}{\svName{DuplexWorld-Omni}} & 2026 & \bmAV & \bmSpeech\hspace{.12em}\bmAction & Live environments & 360 tasks & \bmYes & \bmYes & \bmNo & \bmYes & \bmYes & \bmYes & \bmYes & \bmNo & \bmYes & \bmYes \\
\href{https://aclanthology.org/2026.findings-emnlp.2182/}{\svName{EVA-Bench}} & 2026 & \bmA & \bmSpeech\hspace{.12em}\bmAction & Service calls & 213 scenarios & \bmYes & \bmYes & \bmNo & \bmYes & \bmYes & \bmNo & \bmYes & \bmNo & \bmYes & \bmYes \\
\href{https://arxiv.org/abs/2604.04847v1}{\svName{FDB v3}} & 2026 & \bmA & \bmSpeech\hspace{.12em}\bmAction & Disfluent requests & 100 clips, 4 domains & \bmYes & \bmNo & \bmNo & \bmYes & \bmYes & \bmNo & \bmNo & \bmNo & \bmYes & \bmNo \\
\href{https://arxiv.org/abs/2611.12118v1}{\svName{Joi-Bench-Task}} & 2026 & \bmA & \bmSpeech\hspace{.12em}\bmAction & Task coordination & 140 cases & \bmYes & \bmNo & \bmNo & \bmYes & \bmYes & \bmNo & \bmYes & \bmYes & \bmYes & \bmNo \\
\href{https://github.com/OpenBMB/MiniCPM-o/blob/main/docs/OmniLiveAct.md}{\svName{OmniLiveAct}} & 2026 & \bmAV & \bmSpeech\hspace{.12em}\bmAction & Timed tool use & 100 tasks, 194 actions & \bmYes & \bmNo & \bmNo & \bmNo & \bmYes & \bmYes & \bmYes & \bmNo & \bmYes & \bmNo \\
\href{https://artificialanalysis.ai/methodology/speech-to-speech-benchmarking}{\svName{Speech Agent Arena}} & 2026 & \bmA & \bmSpeech\hspace{.12em}\bmAction & Live paired calls & 35 scenarios, 15 with tools & \bmNo & \bmNo & \bmNo & \bmNo & \bmNo & \bmNo & \bmNo & \bmNo & \bmYes & \bmNo \\
\href{https://openreview.net/forum?id=69MeTLVKze}{\svName{When2Call (TTS)}} & 2026 & \bmA & \bmAction & Call or abstain & 300 prompts, 6 TTS & \bmNo & \bmNo & \bmNo & \bmNo & \bmNo & \bmNo & \bmNo & \bmNo & \bmYes & \bmNo \\
\href{https://arxiv.org/abs/2611.34920v1}{\svName{$\mu$-Bench}} & 2026 & \bmA & \bmSpeech\hspace{.12em}\bmAction & Shared voice agent & 800 cases & \bmYes & \bmNo & \bmNo & \bmYes & \bmNo & \bmNo & \bmYes & \bmYes & \bmYes & \bmYes \\
\href{https://artificialanalysis.ai/methodology/speech-to-speech-benchmarking}{\svName{$\tau$-Entity}} & 2026 & \bmA & \bmSpeech\hspace{.12em}\bmAction & Entity capture & 200 tasks & \bmYes & \bmNo & \bmNo & \bmNo & \bmNo & \bmNo & \bmNo & \bmNo & \bmYes & \bmYes \\
\href{https://proceedings.mlr.press/v306/ray26a.html}{\svName{$\tau$-Voice}} & 2026 & \bmA & \bmSpeech\hspace{.12em}\bmAction & Service calls & 278 orig., 150 AA (v2.0) & \bmYes & \bmNo & \bmNo & \bmYes & \bmYes & \bmNo & \bmNo & \bmNo & \bmYes & \bmYes \\
\bottomrule
\end{tabular*}
\par\vskip4pt{\raggedright\fontsize{8}{9.7}\selectfont \bmA\ audio\quad\bmV\ image/video in\quad\bmT\ text, files or UI\quad\bmSpeech\ speech\quad\svVideoOut\ video out\quad\bmMotion\ facial motion\quad\bmAction\ tool/action\par \bmYes\ scored in at least one task\qquad\bmNo\ no documented criterion\hfill{AA: Artificial Analysis}\quad Ref. yr: year of the cited source\par Voice and Visual: output quality\quad Floor: turn control\quad Time: timing\quad Resume: task resumption\quad State: external task state\par}
\endgroup
\end{minipage}
\par\vspace{4pt minus 3pt}

\noindent \chTerm{2}{Streaming and proactive interaction} benchmarks test when an event warrants a response and when the assistant should remain silent~\citep{avduplexbench,escobar2026liveavbench,ch7omnipro,ch7interactionbench}.
Benchmarks for \chTerm{9}{audiovisual generation} assess how closely lip movements track speech~\citep{avmocha,boson2026avatar} and how appropriately a listener reacts to the speaker~\citep{avreact24,avvideofdb}.
Tests of \chTerm{10}{multimodal memory} cover recall across turns and sessions, including whether a model uses the latest information after an update~\citep{li2026duplexledger,bei2026memgallery,ren2026memlens,xiao2026voxmem}.
In \chTerm{6}{tool use and task execution}, evaluation can extend from checking the function name and arguments to verifying that the assistant completes a task after the user changes the request~\citep{pahwa2026audio2tool,lin2026fdb3,ray2026tauvoice,pan2026duplexcua}.\par
\clearpage

\subsection{Evaluation Protocols and Metrics}
\label{review:sec:7-3}
\definecolor{chSevenCheck}{HTML}{13804D}
\definecolor{uaCross}{HTML}{868E95}
\newcommand{\uaNo}{\textcolor{uaCross}{\raisebox{.048em}{\scalebox{.76}{\faTimes}}}}
\newcommand{\uaHeading}[1]{\raisebox{.90em}[0pt][0pt]{\bmHead{#1}}}
\setlength{\parskip}{3pt minus 2pt}

\noindent Table~\ref{review:tab:benchmark-directory} compares how the benchmarks in Section~\ref{review:sec:7-2} structure interactions, what they measure, and how they assign scores. We first examine how models receive input and whether their responses shape subsequent user turns.\par

\noindent \textbf{Evaluation settings.} In \emph{offline} evaluation, models receive complete requests or video segments ending at the query time~\citep{avsocial53,yan2026omniinteractscope}. In \emph{online} evaluation, models process incoming signals and respond as the interaction unfolds~\citep{avomniinteract,yan2026omniinteractscope}. For tasks with follow-up turns, Table~\ref{review:tab:benchmark-directory} shows whether the assistant can influence \emph{when} the user speaks, \emph{what} the user says, or both. Some tests replay a fixed sequence of user utterances~\citep{liu2026audioagentbench}. Others trigger a prerecorded interruption as the assistant speaks~\citep{li2026duplexledger} or supply missing details when the assistant asks for clarification~\citep{mao2026bfclaudio}. The automated examiner in FDB~v2 adapts both the timing and the content of its follow-up questions to the assistant's answers~\citep{lin2026fdb2}.\par
\noindent\begin{minipage}{\linewidth}
\begingroup
\captionsetup{type=table}
\caption{Evaluation protocols, metrics and scoring methods.}
\label{review:tab:benchmark-directory}

\svCells\centering\fontsize{7.40}{8.95}\selectfont\addfontfeatures{LetterSpace=-0.6}\spaceskip=.25em\relax\setlength{\tabcolsep}{1.15pt}\renewcommand{\arraystretch}{1.01}
\begin{tabular*}{\linewidth}{@{}w{l}{90.45pt}@{\hskip 3.05pt}w{c}{21.4pt}@{\hskip 2.0pt}w{c}{23.1pt}@{\hskip 2.8pt}w{c}{26.6pt}@{\hskip 2.35pt}w{l}{66.2pt}@{\hskip 3.5pt}w{l}{115.4pt}@{\extracolsep{\fill}\hskip 1.9pt}*{4}{c}cc@{}}
\toprule
\multicolumn{2}{@{}c@{}}{} & \multicolumn{2}{@{}c@{}}{\makebox[0pt][c]{\hspace{-2pt}\bmZone{User adaptation}}} & \multicolumn{2}{@{}c@{}}{} & \multicolumn{4}{c}{\bmZone{Scoring methods}} & \multicolumn{2}{c}{\bmZone{Links}}\\
\cmidrule(l{.35pt}r{3pt}){3-4}\cmidrule(lr){7-10}\cmidrule(l){11-12}
\uaHeading{Benchmark} & \uaHeading{Mode} & \bmHead{Timing} & \bmHead{Content} & \uaHeading{Interaction protocol} & \uaHeading{Selected measures} & \sSeven{Rule} & \sSeven{Signal} & \sSeven{LM} & \sSeven{Human} & \bmHead{Data} & \bmHead{Code} \\
\midrule
\svBand{12}{7}{Audio and speech understanding}{}
\href{https://huggingface.co/blog/big-bench-audio-release}{\svName{Big Bench Audio}}~\citep{hillsmith2024bigbenchaudio} & Offline & \bmNo & \bmNo & Speech or text QA & Answer accuracy & \bmNo & \bmNo & \bmYes & \bmNo & \href{https://huggingface.co/datasets/ArtificialAnalysis/big_bench_audio}{\svDirect{Public}} & \bmNo \\
\href{https://proceedings.iclr.cc/paper_files/paper/2025/hash/d36f208919582785db965fe648b9fe59-Abstract-Conference.html}{\svName{MMAU}}~\citep{ch7mmau} & Offline & \bmNo & \bmNo & Multiple-choice QA & Answer accuracy & \bmYes & \bmNo & \bmNo & \bmNo & \href{https://huggingface.co/datasets/gamma-lab-umd/MMAU-test}{\svDirect{Public}} & \href{https://github.com/Sakshi113/MMAU}{\bmYes} \\
\href{https://huggingface.co/datasets/baichuan-inc/OpenAudioBench}{\svName{OpenAudioBench}}~\citep{ch7openaudiobench} & Offline & \bmNo & \bmNo & Single reply & Answer correctness and quality & \bmNo & \bmNo & \bmYes & \bmNo & \href{https://huggingface.co/datasets/baichuan-inc/OpenAudioBench}{\svDirect{Public}} & \href{https://huggingface.co/datasets/baichuan-inc/OpenAudioBench/tree/main/tasks}{\bmYes} \\
\href{https://arxiv.org/abs/2506.21875v3}{\svName{WildSpeech-Bench}}~\citep{ch7wildspeech} & Offline & \bmNo & \bmNo & Single reply & Answer score, UTMOS, listening & \bmNo & \bmYes & \bmYes & \bmYes & \href{https://huggingface.co/datasets/tencent/WildSpeech-Bench}{\svDirect{Public}} & \href{https://github.com/Tencent/WildSpeech-Bench}{\bmYes} \\
\href{https://proceedings.iclr.cc/paper_files/paper/2026/hash/5b0f168359c170e6c8d2d7be9a713be4-Abstract-Conference.html}{\svName{EchoMind}}~\citep{zhou2026echomind} & Offline & \bmNo & \bmNo & Same text, new tone & Accuracy, empathy, voice quality & \bmYes & \bmYes & \bmYes & \bmYes & \href{https://huggingface.co/datasets/hlt-cuhksz/EchoMind}{\svDirect{Public}} & \href{https://github.com/hlt-cuhksz/EchoMind}{\bmYes} \\
\href{https://proceedings.iclr.cc/paper_files/paper/2026/hash/34e278fbbd7d6d7d788c98065988e1a9-Abstract-Conference.html}{\svName{MMSU}}~\citep{ch7mmsu} & Offline & \bmNo & \bmNo & Multiple-choice QA & Answer accuracy & \bmYes & \bmNo & \bmNo & \bmNo & \href{https://huggingface.co/datasets/ddwang2000/MMSU}{\svDirect{Public}} & \href{https://github.com/souyang/MMSU_Bench}{\bmYes} \\
\href{https://aclanthology.org/2026.tacl-1.18/}{\svName{VoiceBench}}~\citep{chen2026voicebench} & Offline & \bmNo & \bmNo & Single reply & Accuracy, constraint checks & \bmYes & \bmNo & \bmYes & \bmNo & \href{https://huggingface.co/datasets/hlt-lab/voicebench}{\svDirect{Public}} & \href{https://github.com/MatthewCYM/VoiceBench}{\bmYes} \\
\svBand{12}{2}{Audiovisual understanding}{}
\href{https://arxiv.org/abs/2505.17862v2}{\svName{Daily-Omni}}~\citep{zhou2025dailyomni} & Offline & \bmNo & \bmNo & Multiple-choice QA & Answer accuracy & \bmYes & \bmNo & \bmNo & \bmNo & \href{https://huggingface.co/datasets/liarliar/Daily-Omni}{\svDirect{Public}} & \href{https://github.com/Lliar-liar/Daily-Omni}{\bmYes} \\
\href{https://plnguyen2908.github.io/AV-SpeakerBench-project-page/}{\svName{AV-SpeakerBench}}~\citep{ch7avspeaker} & Offline & \bmNo & \bmNo & Multiple-choice QA & Answer accuracy & \bmYes & \bmNo & \bmNo & \bmNo & \href{https://huggingface.co/datasets/plnguyen2908/AV-SpeakerBench}{\svDirect{Public}} & \href{https://github.com/plnguyen2908/AV-SpeakerBench}{\bmYes} \\
\href{https://arxiv.org/abs/2603.19217v1}{\svName{LVOmniBench}}~\citep{tao2026lvomnibench} & Offline & \bmNo & \bmNo & Multiple-choice QA & Answer accuracy & \bmYes & \bmNo & \bmNo & \bmNo & \href{https://huggingface.co/datasets/KD-TAO/LVOmniBench}{\svLimited{Request}} & \href{https://github.com/KD-TAO/LVOmniBench}{\bmYes} \\
\href{https://arxiv.org/abs/2609.21392}{\svName{ODU-Bench}}~\citep{ch7odu} & Offline & \bmNo & \bmNo & Final-turn intent & Demand F1, key point coverage & \bmYes & \bmNo & \bmYes & \bmNo & \href{https://huggingface.co/datasets/qc316/odubench}{\svDirect{Public}} & \href{https://huggingface.co/datasets/qc316/odubench/tree/main/evaluation}{\bmYes} \\
\href{https://proceedings.iclr.cc/paper_files/paper/2026/hash/df5e4da78dfbbfbfad3fcff0c2ce3bd7-Abstract-Conference.html}{\svName{OmniVideoBench}}~\citep{li2026omnivideobench} & Offline & \bmNo & \bmNo & Choice or free reply & Accuracy by question type & \bmYes & \bmNo & \bmNo & \bmNo & \href{https://huggingface.co/datasets/NJU-LINK/OmniVideoBench}{\svLimited{Request}} & \href{https://github.com/NJU-LINK/OmniVideoBench}{\bmYes} \\
\href{https://proceedings.iclr.cc/paper_files/paper/2026/hash/73bd5afe39a24881b1e5268efc899aaf-Abstract-Conference.html}{\svName{QIVD}}~\citep{pourreza2026qivd} & Both & \bmNo & \bmNo & ASR vs. gold text & Accuracy, answer-time MAE & \bmYes & \bmNo & \bmYes & \bmNo & \href{https://huggingface.co/datasets/Qualcomm-AI-Research/QIVD}{\svDirect{Public}} & \bmNo \\
\href{https://doi.org/10.1109/icassp55912.2026.11463959}{\svName{StreamingBench}}~\citep{lin2024streamingbench} & Offline & \bmNo & \bmNo & QA and \href{https://arxiv.org/pdf/2411.03628v1\#page=6}{polling} & Answer and event timing accuracy & \bmYes & \bmNo & \bmNo & \bmNo & \href{https://huggingface.co/datasets/mjuicem/StreamingBench}{\svDirect{Public}} & \href{https://github.com/THUNLP-MT/StreamingBench}{\bmYes} \\
\href{https://proceedings.iclr.cc/paper_files/paper/2026/hash/55dc32df563a35bf406717fb52c118d5-Abstract-Conference.html}{\svName{WorldSense}}~\citep{hong2026worldsense} & Offline & \bmNo & \bmNo & Multiple-choice QA & Answer accuracy & \bmYes & \bmNo & \bmNo & \bmNo & \href{https://huggingface.co/datasets/honglyhly/WorldSense}{\svDirect{Public}} & \bmNo \\
\svBand{12}{4}{Spoken dialogue and response quality}{}
\href{https://arxiv.org/abs/2508.18240v2}{\svName{MTalk-Bench}}~\citep{du2025mtalk} & Offline & \bmNo & \uaNo & Scripted user turns & Paired preference and rubric scores & \bmNo & \bmNo & \bmYes & \bmYes & \href{https://huggingface.co/datasets/FreedomIntelligence/MTalk-Bench}{\svDirect{Public}} & \href{https://github.com/FreedomIntelligence/MTalk-Bench}{\bmYes} \\
\href{https://aclanthology.org/2025.findings-emnlp.933/}{\svName{URO-Bench}}~\citep{yan2025urobench} & Offline & \bmNo & \uaNo & Single- or multi-turn & Task success, UTMOS, latency & \bmYes & \bmYes & \bmYes & \bmNo & \href{https://huggingface.co/datasets/Honggao/URO-Bench}{\svDirect{Public}} & \href{https://github.com/Ruiqi-Yan/URO-Bench}{\bmYes} \\
\href{https://aclanthology.org/2026.acl-long.1654/}{\svName{Audio MultiChallenge}}~\citep{gosai2026audiomultichallenge} & Offline & \bmNo & \bmNo & Final reply only & Pass rate and rubric score & \bmNo & \bmNo & \bmYes & \bmNo & \href{https://huggingface.co/datasets/ScaleAI/audiomc}{\svDirect{Public}} & \bmNo \\
\href{https://arxiv.org/abs/2604.11594v2}{\svName{HumDial-EIBench}}~\citep{wang2026humdialei} & Offline & \bmNo & \bmNo & Choice or free reply & Accuracy, verbal and vocal empathy & \bmYes & \bmNo & \bmYes & \bmYes & \href{https://huggingface.co/datasets/ASLP-lab/HumDial-EIBench}{\svDirect{Public}} & \href{https://github.com/ASLP-lab/HumDial-EIBench}{\bmYes} \\
\href{https://aclanthology.org/2026.acl-long.1615/}{\svName{S2S-Arena}}~\citep{jiang2026s2sarena} & Offline & \bmNo & \bmNo & Paired replies & Pairwise preference & \bmNo & \bmNo & \bmYes & \bmYes & \href{https://huggingface.co/datasets/FreedomIntelligence/S2S-Arena}{\svLimited{Partial}} & \bmNo \\
\href{https://arxiv.org/abs/2607.05365v1}{\svName{SPEARBench}}~\citep{thebaud2026spearbench} & Both & \bmNo & \bmNo & Single reply & Speech quality, latency, stance & \bmYes & \bmYes & \bmYes & \bmNo & \href{https://thomasthebaud.github.io/SPEAR-benchmark-website/\#add-model}{\svDirect{Public}} & \bmNo \\
\svBand{12}{8}{Turn-taking and interruption handling}{}
\href{https://www.isca-archive.org/interspeech_2025/peng25b_interspeech.html}{\svName{FD-Bench}}~\citep{avfdbench} & Online & \uaNo & \uaNo & Audio replay & Interruption success, delay, quality & \bmYes & \bmNo & \bmYes & \bmNo & \href{https://huggingface.co/datasets/pengyizhou/FD-Bench-Audio-Input}{\svDirect{Public}} & \href{https://github.com/pengyizhou/FD-Bench}{\bmYes} \\
\href{https://doi.org/10.1109/ASRU65441.2025.11433838}{\svName{FDB v1.0}}~\citep{avfullbench} & Online & \uaNo & \uaNo & Audio replay & Takeover, delays, response quality & \bmYes & \bmNo & \bmYes & \bmNo & \href{https://github.com/DanielLin94144/Full-Duplex-Bench/blob/main/v1_v1.5/dataset/README.md}{\svLimited{Mixed}} & \href{https://github.com/DanielLin94144/Full-Duplex-Bench}{\bmYes} \\
\href{https://arxiv.org/abs/2509.22243v1}{\svName{FLEXI}}~\citep{ge2025flexi} & Online & \uaNo & \uaNo & Audio replay & Turn shifts, latency, hazard detection & \bmYes & \bmNo & \bmYes & \bmNo & \href{https://huggingface.co/datasets/qibai/FLEXI}{\svDirect{Public}} & \href{https://github.com/ChristineCHEN274/FLEXI}{\bmYes} \\
\href{https://proceedings.iclr.cc/paper_files/paper/2025/hash/82f68b38747c406672f7f9f6bab86775-Abstract-Conference.html}{\svName{Talking Turns}}~\citep{arora2025talkingturns} & Online & \bmYes & \bmYes & Human dialogue & Turn gaps, overlap, appropriateness & \bmYes & \bmYes & \bmNo & \bmNo & \bmNo & \bmNo \\
\href{https://arxiv.org/abs/2609.31948v2}{\svName{Duplex-MPE}}~\citep{ma2026duplexmpe} & Online & \bmYes & \uaNo & Group replay & Onset, accuracy, silence, yielding & \bmYes & \bmNo & \bmYes & \bmNo & \href{https://huggingface.co/datasets/ChengqianMa/Duplex-MPE}{\svDirect{Public}} & \href{https://github.com/step-out/Duplex-MPE}{\bmYes} \\
\href{https://arxiv.org/abs/2610.17738v1}{\svName{DuplexAct}}~\citep{dong2026duplexact} & Online & \bmYes & \uaNo & Fixed or cued replay & Execution, follow-through, timing & \bmYes & \bmNo & \bmYes & \bmNo & \href{https://huggingface.co/datasets/LincolnD/DuplexAct}{\svLimited{Request}} & \bmNo \\
\href{https://arxiv.org/abs/2609.39446v1}{\svName{DuplexAct-Bench}}~\citep{xing2026duplexact} & Online & \bmYes & \uaNo & Turn-taking cues & Timing, content and prosody & \bmYes & \bmNo & \bmYes & \bmNo & \href{https://huggingface.co/datasets/KeyueXing/DuplexAct-Bench}{\svDirect{Public}} & \href{https://github.com/Alita-xky/DuplexAct-Bench}{\bmYes} \\
\href{https://doi.org/10.1109/ICASSP55912.2026.11463576}{\svName{FDB v1.5}}~\citep{avoverlap} & Online & \uaNo & \uaNo & Audio replay & Overlap behavior, delays, prosody & \bmYes & \bmYes & \bmYes & \bmNo & \href{https://github.com/DanielLin94144/Full-Duplex-Bench/blob/main/v1_v1.5/dataset/README.md}{\svDirect{Public}} & \href{https://github.com/DanielLin94144/Full-Duplex-Bench}{\bmYes} \\
\href{https://aclanthology.org/2026.acl-short.4/}{\svName{FDB v2}}~\citep{lin2026fdb2} & Online & \bmYes & \bmYes & Simulated dialogue & Fluency, adherence, task success & \bmNo & \bmNo & \bmYes & \bmNo & \href{https://github.com/DanielLin94144/Full-Duplex-Bench/blob/main/v2/prompts_staged_200.json}{\svDirect{Public}} & \href{https://github.com/DanielLin94144/Full-Duplex-Bench}{\bmYes} \\
\href{https://arxiv.org/abs/2604.21406v2}{\svName{HumDial-FDBench}}~\citep{hu2026window,wang2026humdial} & Online & \bmYes & \uaNo & Fixed or cued replay & Yielding, false stops, delays & \bmYes & \bmNo & \bmYes & \bmNo & \href{https://huggingface.co/datasets/ASLP-lab/HumDial-FDBench}{\svDirect{Public}} & \href{https://github.com/ASLP-lab/HumDial-FDBench}{\bmYes} \\
\href{https://arxiv.org/abs/2606.19595v2}{\svName{IHBench}}~\citep{salimi2026ihbench} & Offline & \bmNo & \bmNo & Reply after a cutoff & Task advancement, recovery quality & \bmNo & \bmNo & \bmYes & \bmNo & \href{https://huggingface.co/datasets/bosonai/IHBench}{\svDirect{Public}} & \href{https://github.com/boson-ai/ihbench}{\bmYes} \\
\href{https://arxiv.org/abs/2603.16859v4}{\svName{SocialOmni}}~\citep{avsocial53} & Offline & \bmNo & \bmNo & Turn decision, reply & Attribution, entry F1, reply quality & \bmYes & \bmNo & \bmYes & \bmNo & \href{https://huggingface.co/datasets/alexisty/SocialOmni}{\svDirect{Public}} & \href{https://github.com/MAC-AutoML/SocialOmni}{\bmYes} \\
\bottomrule
\end{tabular*}
\endgroup
\end{minipage}
\par\vspace{5pt minus 2pt}

\noindent \textbf{Evaluation metrics.} Benchmarks assess response quality, timing, and task completion. Timing can be measured directly or used as a condition for success. FDB v1.5~\citep{avoverlap} distinguishes two types of delay during overlapping speech. \emph{Stop latency} measures how long the assistant continues speaking after the user starts. \emph{Response latency} measures the interval from the end of the user's utterance to the start of the assistant's next reply. Other benchmarks require an action to occur within a specified time window. LiveAV-Bench~\citep{escobar2026liveavbench} applies this criterion to spoken alerts and OmniLiveAct~\citep{ch7omniliveact} to tool calls.\par
\clearpage

\noindent\begin{minipage}{\linewidth}
\begingroup
\captionsetup{type=table}\ContinuedFloat\captionsetup{list=false}
\caption{Evaluation protocols, metrics and scoring methods \textit{(continued)}.}
\label{review:tab:benchmark-directory-cont}

\svCells\centering\fontsize{7.40}{8.95}\selectfont\addfontfeatures{LetterSpace=-0.6}\spaceskip=.25em\relax\setlength{\tabcolsep}{1.15pt}\renewcommand{\arraystretch}{1.01}
\begin{tabular*}{\linewidth}{@{}w{l}{90.45pt}@{\hskip 3.05pt}w{c}{21.4pt}@{\hskip 2.0pt}w{c}{23.1pt}@{\hskip 2.8pt}w{c}{26.6pt}@{\hskip 2.35pt}w{l}{66.2pt}@{\hskip 3.5pt}w{l}{115.4pt}@{\extracolsep{\fill}\hskip 1.9pt}*{4}{c}cc@{}}
\toprule
\multicolumn{2}{@{}c@{}}{} & \multicolumn{2}{@{}c@{}}{\makebox[0pt][c]{\hspace{-2pt}\bmZone{User adaptation}}} & \multicolumn{2}{@{}c@{}}{} & \multicolumn{4}{c}{\bmZone{Scoring methods}} & \multicolumn{2}{c}{\bmZone{Links}}\\
\cmidrule(l{.35pt}r{3pt}){3-4}\cmidrule(lr){7-10}\cmidrule(l){11-12}
\uaHeading{Benchmark} & \uaHeading{Mode} & \bmHead{Timing} & \bmHead{Content} & \uaHeading{Interaction protocol} & \uaHeading{Selected measures} & \sSeven{Rule} & \sSeven{Signal} & \sSeven{LM} & \sSeven{Human} & \bmHead{Data} & \bmHead{Code} \\
\midrule
\svBand{12}{2}{Streaming and proactive interaction}{}
\href{https://doi.org/10.1109/cvpr52734.2025.01763}{\svName{OmniMMI}}~\citep{wang2025omnimmi} & Both & \uaNo & \bmYes & Follow-ups, alerts & QA, alert timing, silence & \bmYes & \bmNo & \bmYes & \bmNo & \href{https://huggingface.co/datasets/bigai-nlco/OmniMMI}{\svDirect{Public}} & \href{https://github.com/OmniMMI/OmniMMI}{\bmYes} \\
\href{https://doi.org/10.1109/cvpr52734.2025.01761}{\svName{OVO-Bench}}~\citep{li2025ovobench} & Both & \bmNo & \bmNo & Timed QA, probes & Accuracy by task, timeliness & \bmYes & \bmNo & \bmYes & \bmNo & \href{https://huggingface.co/datasets/JoeLeelyf/OVO-Bench}{\svDirect{Public}} & \href{https://github.com/JoeLeelyf/OVO-Bench}{\bmYes} \\
\href{https://arxiv.org/abs/2507.09313v2}{\svName{ProactiveVideoQA}}~\citep{wang2025proactivevideoqa} & Both & \bmNo & \bmNo & Self-timed or polled & Quality over time (PAUC) & \bmYes & \bmNo & \bmYes & \bmNo & \href{https://huggingface.co/datasets/wangyueqian/ProactiveVideoQA}{\svDirect{Public}} & \href{https://github.com/yellow-binary-tree/ProactiveVideoQA}{\bmYes} \\
\href{https://arxiv.org/abs/2612.11004v3}{\svName{AV-DuplexBench}}~\citep{avduplexbench} & Online & \uaNo & \uaNo & AV replay & Overall score, switch and hold rates & \bmYes & \bmNo & \bmYes & \bmNo & \href{https://huggingface.co/datasets/SeerRay-Lab/AV_DuplexBench}{\svDirect{Public}} & \href{https://github.com/SeerRay-Lab/AV-DuplexBench}{\bmYes} \\
\href{https://arxiv.org/abs/2612.02084v1}{\svName{Charades (online)}}~\citep{xu2026sage,sigurdsson2016charades} & Online & \bmNo & \bmNo & Action boundaries & Mean temporal IoU & \bmYes & \bmNo & \bmNo & \bmNo & \bmNo & \bmNo \\
\href{https://arxiv.org/abs/2610.28405v1}{\svName{DIVE}}~\citep{chen2026dive} & Online & \uaNo & \uaNo & Event-based replies & Entry, timing and reply quality & \bmYes & \bmNo & \bmYes & \bmNo & \bmNo & \bmNo \\
\href{https://arxiv.org/abs/2610.05775v2}{\svName{InteractionBench}}~\citep{ch7interactionbench} & Both & \bmNo & \bmNo & Alerts, localization & Content, timing, silence & \bmYes & \bmNo & \bmYes & \bmNo & \href{https://huggingface.co/datasets/InteractionBench/InteractionBench}{\svDirect{Public}} & \href{https://github.com/Espere-1119-Song/InteractionBench}{\bmYes} \\
\href{https://storage.googleapis.com/gweb-uniblog-publish-prod/documents/liveav-bench__evaluating_real-time_audio-visual_full-duplex_assistants.pdf}{\svName{LiveAV-Bench}}~\citep{escobar2026liveavbench} & Online & \uaNo & \uaNo & AV replay & Natural, Smart and Fast scores & \bmYes & \bmNo & \bmYes & \bmNo & \href{https://huggingface.co/datasets/google/liveav-bench}{\svLimited{Partial}} & \href{https://github.com/google-deepmind/liveav_bench}{\bmYes} \\
\href{https://arxiv.org/abs/2610.35439v1}{\svName{Omni-InteractScope}}~\citep{yan2026omniinteractscope} & Both & \bmNo & \bmNo & Probes or streaming & Tools, timing and response quality & \bmYes & \bmNo & \bmYes & \bmNo & \href{https://huggingface.co/datasets/Darden7/Omni-InteractScope}{\svLimited{Partial}} & \href{https://github.com/YinsongYan/Omni-InteractScope}{\bmYes} \\
\href{https://arxiv.org/abs/2611.02835v2}{\svName{Omni-Life}}~\citep{hong2026omnilife} & Both & \uaNo & \uaNo & QA and alerts & QA accuracy, alerts and silence & \bmYes & \bmNo & \bmYes & \bmNo & \href{https://huggingface.co/datasets/mengze-hong/omni-life}{\svDirect{Public}} & \href{https://github.com/todayai-labs/omni-life}{\bmYes} \\
\href{https://arxiv.org/abs/2605.17360v3}{\svName{Omni-StreamingEval}}~\citep{he2026omnistreamingeval} & Online & \bmNo & \bmNo & Narration and alerts & Grounding, event $F_1$ at 5 s & \bmYes & \bmNo & \bmYes & \bmNo & \href{https://huggingface.co/datasets/Hothan/Omni-DuplexEval}{\svDirect{Public}} & \href{https://github.com/OpenBMB/Omni-DuplexEval}{\bmYes} \\
\href{https://doi.org/10.18653/2026.emnlp-main.490}{\svName{OmniInteract}}~\citep{avomniinteract} & Online & \uaNo & \uaNo & Self-timed replies & IA-QTF1, IDS and NCCS & \bmYes & \bmNo & \bmYes & \bmNo & \href{https://huggingface.co/datasets/lucky-lance/OmniInteract}{\svDirect{Public}} & \href{https://github.com/Lucky-Lance/OmniInteract}{\bmYes} \\
\href{https://arxiv.org/abs/2605.18577}{\svName{OmniPro}}~\citep{ch7omnipro} & Both & \bmNo & \bmNo & Probes or self-timing & Paired accuracy, joint F1 & \bmYes & \bmNo & \bmYes & \bmNo & \href{https://huggingface.co/datasets/RuixiangZhao/OmniPro}{\svDirect{Public}} & \href{https://github.com/RuixiangZhao/OmniPro}{\bmYes} \\
\svBand{12}{9}{Audiovisual generation}{}
\href{https://doi.org/10.1109/fg59268.2024.10581935}{\svName{REACT 2024}}~\citep{avreact24} & Both & \bmNo & \bmNo & Listener reactions & Correlation, realism and diversity & \bmNo & \bmYes & \bmNo & \bmNo & \href{https://github.com/reactmultimodalchallenge/baseline_react2024/blob/main/README.md\#L47-L52}{\svLimited{Request}} & \href{https://github.com/reactmultimodalchallenge/baseline_react2024/blob/main/evaluate.py}{\bmYes} \\
\href{https://proceedings.neurips.cc/paper_files/paper/2025/hash/6600458132d025c68a01e82081597b32-Abstract-Conference.html}{\svName{MoChaBench}}~\citep{avmocha} & Offline & \bmNo & \bmNo & Prescribed speech & Lip sync, motion and text alignment & \bmNo & \bmYes & \bmNo & \bmYes & \href{https://huggingface.co/datasets/CongWei1230/MoChaBench}{\svDirect{Public}} & \href{https://github.com/congwei1230/MoChaBench}{\bmYes} \\
\href{https://arxiv.org/abs/2606.07935v1}{\svName{REACT 2026}}~\citep{avreact26} & Both & \bmNo & \bmNo & Listener reactions & Reaction fit, diversity, realism & \bmNo & \bmYes & \bmNo & \bmNo & \href{https://github.com/reactmultimodalchallenge/baseline_react2026/blob/main/EULA_MARS\%20dataset.pdf}{\svLimited{Request}} & \href{https://github.com/reactmultimodalchallenge/baseline_react2026/blob/main/framework/utils/compute_metrics.py}{\bmYes} \\
\href{https://www.boson.ai/blog/realtime-avatar-bench}{\svName{Realtime Avatar Bench}}~\citep{boson2026avatar} & Online & \bmNo & \bmNo & Stop and restart & Lip sync, quality, playback latency & \bmYes & \bmYes & \bmNo & \bmNo & \bmNo & \bmNo \\
\href{https://arxiv.org/abs/2610.28402v4}{\svName{StreamEval}}~\citep{avstreameval} & Online & \uaNo & \uaNo & Dialogue, acting & Turn success, identity, lip sync & \bmYes & \bmYes & \bmYes & \bmNo & \href{https://huggingface.co/datasets/StreamEval/StreamEval}{\svDirect{Public}} & \href{https://github.com/StreamEval/StreamEval}{\bmYes} \\
\href{https://arxiv.org/abs/2605.30256v2}{\svName{VideoFDB}}~\citep{avvideofdb} & Online & \uaNo & \uaNo & User-side replay & Turn-taking and audiovisual affect & \bmYes & \bmNo & \bmYes & \bmNo & \href{https://huggingface.co/datasets/nvidia/video-full-duplex-benchmark}{\svLimited{Request}} & \bmNo \\
\svBand{12}{10}{Multimodal memory}{}
\href{https://arxiv.org/abs/2612.18117v1}{\svName{Beyond Recall}}~\citep{wang2026beyondrecall} & Offline & \bmNo & \bmNo & Full or indexed QA & Evidence coverage, QA accuracy & \bmYes & \bmNo & \bmYes & \bmNo & \href{https://huggingface.co/datasets/Moritze-Chenyu/BeyondRecall}{\svDirect{Public}} & \href{https://github.com/Moritze-Chenyu/BeyondRecall}{\bmYes} \\
\href{https://arxiv.org/abs/2610.27581v1}{\svName{DuplexLedger}}~\citep{li2026duplexledger} & Online & \bmYes & \uaNo & Cued fact updates & Fact coverage, overlap, stop delay & \bmYes & \bmNo & \bmNo & \bmNo & \href{https://huggingface.co/datasets/dontdef/DuplexLedger}{\svDirect{Public}} & \href{https://github.com/lyx-researcher/DuplexLedger}{\bmYes} \\
\href{https://doi.org/10.18653/v1/2026.acl-long.1892}{\svName{Mem-Gallery}}~\citep{bei2026memgallery} & Offline & \bmNo & \bmNo & Incremental memory & Evidence recall and answer F1 & \bmYes & \bmNo & \bmYes & \bmNo & \href{https://huggingface.co/datasets/Ethan-Bei/Mem-Gallery}{\svDirect{Public}} & \href{https://github.com/YuanchenBei/Mem-Gallery}{\bmYes} \\
\href{https://arxiv.org/abs/2605.14906v1}{\svName{MemLens}}~\citep{ren2026memlens} & Offline & \bmNo & \bmNo & Multisession QA & Accuracy by task and history length & \bmNo & \bmNo & \bmYes & \bmNo & \href{https://huggingface.co/datasets/xiyuRenBill/MEMLENS}{\svDirect{Public}} & \href{https://github.com/xrenaf/MEMLENS}{\bmYes} \\
\href{https://arxiv.org/abs/2606.07402v2}{\svName{M$^3$Test}}~\citep{huang2026m3exam} & Offline & \bmNo & \bmNo & Evidence or retrieval & EM, F1, BLEU-1 and LLM judge & \bmYes & \bmNo & \bmYes & \bmNo & \href{https://huggingface.co/datasets/EverM0re/M3test}{\svDirect{Public}} & \bmNo \\
\href{https://arxiv.org/abs/2608.05703v1}{\svName{StreamArena}}~\citep{zhang2026streamarena} & Both & \uaNo & \uaNo & Recall and alerts & Answers, recall and alert timing & \bmYes & \bmNo & \bmYes & \bmNo & \href{https://huggingface.co/datasets/hkuzxc/StreamArena}{\svDirect{Public}} & \href{https://github.com/JIA-Lab-research/StreamArena}{\bmYes} \\
\href{https://arxiv.org/abs/2609.32607v1}{\svName{VoxMem}}~\citep{xiao2026voxmem} & Offline & \bmNo & \bmNo & One final query & Accuracy by acoustic evidence & \bmNo & \bmNo & \bmYes & \bmNo & \href{https://huggingface.co/datasets/AudioMemory/voxmembench}{\svDirect{Public}} & \href{https://github.com/swagshaw/voxmem}{\bmYes} \\
\svBand{12}{6}{Tool use and task execution}{}
\href{https://huggingface.co/datasets/FunAudioLLM/SpeechFCEval}{\svName{SpeechFCEval}}~\citep{tongyi2025funaudiochat,ch7speechfceval} & Offline & \bmNo & \bmNo & Parallel calls allowed & Function and argument accuracy & \bmYes & \bmNo & \bmNo & \bmNo & \href{https://huggingface.co/datasets/FunAudioLLM/SpeechFCEval}{\svDirect{Public}} & \bmNo \\
\href{https://www.isca-archive.org/interspeech_2026/pahwa26_interspeech.html}{\svName{Audio2Tool}}~\citep{pahwa2026audio2tool} & Offline & \bmNo & \bmNo & Ordered tool calls & Tool and argument accuracy & \bmYes & \bmNo & \bmNo & \bmNo & \href{https://huggingface.co/datasets/RVtech/Audio2Tool}{\svDirect{Public}} & \href{https://github.com/audio2tool/Audio2Tool}{\bmYes} \\
\href{https://arxiv.org/abs/2612.04598v1}{\svName{AudioAgentBench}}~\citep{liu2026audioagentbench} & Online & \bmNo & \uaNo & State kept or reset & Replies, memory, calls, latency & \bmYes & \bmNo & \bmYes & \bmNo & \href{https://github.com/Design-Arena/audio-agent-bench\#benchmarks}{\svDirect{Public}} & \href{https://github.com/Design-Arena/audio-agent-bench}{\bmYes} \\
\href{https://www.liquid.ai/blog/audio-fc-v1.0}{\svName{AudioFC}}~\citep{liquid2026audiofc} & Offline & \bmNo & \bmNo & Chained tool calls & Decision and argument correctness & \bmYes & \bmNo & \bmYes & \bmNo & \href{https://huggingface.co/datasets/LiquidAI/audio-fc}{\svDirect{Public}} & \href{https://github.com/Liquid4All/audio-fc}{\bmYes} \\
\href{https://proceedings.mlr.press/v306/mao26b.html}{\svName{BFCL Audio}}~\citep{mao2026bfclaudio} & Offline & \bmNo & \bmYes & User clarification & Call match and execution effects & \bmYes & \bmNo & \bmNo & \bmNo & \bmNo & \bmNo \\
\href{https://arxiv.org/abs/2612.32416v2}{\svName{DuplexCUA-Bench}}~\citep{pan2026duplexcua} & Online & \bmYes & \uaNo & GUI corrections & Recovery, actions and task success & \bmYes & \bmNo & \bmYes & \bmNo & \href{https://huggingface.co/datasets/cybopal/full-duplex-cua-bench}{\svLimited{Request}} & \href{https://github.com/cybopal/full-duplex-cua-bench}{\bmYes} \\
\href{https://arxiv.org/abs/2612.14354v1}{\svName{DuplexWorld-Omni}}~\citep{bhosale2026duplexworld} & Online & \bmYes & \bmYes & Live environment & {\addfontfeatures{LetterSpace=-1.95}Stage success, turn-taking, UTMOSv2} & \bmYes & \bmYes & \bmYes & \bmNo & \href{https://huggingface.co/datasets/CentificResearchLab/duplex-world-omni}{\svDirect{Public}} & \href{https://github.com/duplexworld/duplexworld-benchmark}{\bmYes} \\
\href{https://aclanthology.org/2026.findings-emnlp.2182/}{\svName{EVA-Bench}}~\citep{bogavelli2026evabench} & Online & \bmYes & \bmYes & Simulated calls & Task and experience pass@1 & \bmYes & \bmNo & \bmYes & \bmNo & \href{https://huggingface.co/datasets/ServiceNow-AI/eva-bench}{\svDirect{Public}} & \href{https://github.com/ServiceNow/eva}{\bmYes} \\
\href{https://arxiv.org/abs/2604.04847v1}{\svName{FDB v3}}~\citep{lin2026fdb3} & Online & \bmNo & \bmNo & Simulated tools & Pass@1, reply grade, call delay & \bmYes & \bmNo & \bmYes & \bmNo & \href{https://drive.google.com/file/d/1SO_4MTazWQ_jvCx0dtmpQ-t40bdd07yz/view?usp=sharing}{\svDirect{Public}} & \href{https://github.com/DanielLin94144/Full-Duplex-Bench}{\bmYes} \\
\href{https://arxiv.org/abs/2611.12118v1}{\svName{Joi-Bench-Task}}~\citep{he2026joibenchtask} & Online & \bmYes & \bmYes & Mid-task changes & Resumption, item omissions & \bmYes & \bmNo & \bmYes & \bmNo & \bmNo & \bmNo \\
\href{https://github.com/OpenBMB/MiniCPM-o/blob/main/docs/OmniLiveAct.md}{\svName{OmniLiveAct}}~\citep{ch7omniliveact} & Online & \uaNo & \uaNo & Event-driven calls & Task and action pass@1 & \bmYes & \bmNo & \bmYes & \bmNo & \href{https://huggingface.co/datasets/openbmb/OmniLiveAct}{\svDirect{Public}} & \href{https://huggingface.co/datasets/openbmb/OmniLiveAct/tree/main/code}{\bmYes} \\
\href{https://artificialanalysis.ai/methodology/speech-to-speech-benchmarking}{\svName{Speech Agent Arena}}~\citep{aa2026speech} & Online & \bmYes & \bmYes & Paired human calls & Preference Elo, tool task success & \bmNo & \bmNo & \bmYes & \bmYes & \bmNo & \bmNo \\
\href{https://openreview.net/forum?id=69MeTLVKze}{\svName{When2Call (TTS)}}~\citep{laskar2026texttovoice,ross2025when2call} & Offline & \bmNo & \bmNo & Call or abstain & Binary call F1 & \bmYes & \bmNo & \bmNo & \bmNo & \href{https://huggingface.co/datasets/nvidia/When2Call}{\svLimited{Partial}} & \href{https://github.com/talkiq/dialpad-ai-research/blob/main/toolvoice/scripts/evaluation/evaluate_when2call.py}{\bmYes} \\
\href{https://arxiv.org/abs/2611.34920v1}{\svName{$\mu$-Bench}}~\citep{lin2026mubench} & Online & \bmYes & \bmYes & Simulated group & Joint success and coordination & \bmYes & \bmNo & \bmYes & \bmNo & \href{https://huggingface.co/datasets/linqihao/mu-bench}{\svDirect{Public}} & \href{https://github.com/lqh1106/mu-bench}{\bmYes} \\
\href{https://artificialanalysis.ai/methodology/speech-to-speech-benchmarking}{\svName{$\tau$-Entity}}~\citep{aa2026speech,ray2026tauelicitation} & Online & \bmYes & \bmYes & Simulated callbacks & Crossed pass$^3$ & \bmYes & \bmNo & \bmNo & \bmNo & \href{https://github.com/sierra-research/tau2-bench/tree/main/data/tau2/domains/intake}{\svDirect{Public}} & \href{https://github.com/sierra-research/tau2-bench/blob/main/docs/elicitation.md}{\bmYes} \\
\href{https://proceedings.mlr.press/v306/ray26a.html}{\svName{$\tau$-Voice}}~\citep{ray2026tauvoice,aa2026speech} & Online & \bmYes & \bmYes & Simulated calls & Pass@1 by domain, final state & \bmYes & \bmNo & \bmYes & \bmNo & \href{https://github.com/sierra-research/tau2-bench/tree/main/data}{\svDirect{Public}} & \href{https://github.com/sierra-research/tau2-bench}{\bmYes} \\
\bottomrule
\end{tabular*}
\endgroup
\end{minipage}
\par\vspace{5pt minus 2pt}

\noindent \textbf{Scoring methods.} The benchmarks in Table~\ref{review:tab:benchmark-directory} use four main scoring methods. Programmed rules can check whether a tool call specifies the expected function and arguments~\citep{pahwa2026audio2tool}. Signal analysis measures properties such as pitch~\citep{avoverlap} and audiovisual synchrony~\citep{boson2026avatar}. Language models grade replies against a rubric~\citep{gosai2026audiomultichallenge}, while human raters compare anonymized calls~\citep{aa2026speech}. A single task can combine multiple methods. In $\tau$-Voice~\citep{ray2026tauvoice}, a rule checks whether the final database state matches the user's goal. If the assistant must also convey specific information, a language model checks whether the reply includes it.\par

\clearpage
\endgroup

%% file: 07-open-problems.tex
\section{Challenges and Future Directions}
\label{sec:chapter-8}
\label{sec:chapter-7}%

Despite rapid advances in real-time interaction models, a range of fundamental challenges remain. These challenges become increasingly complex as full-duplex interaction expands from speech to continuous audiovisual input and output and coordinates ongoing dialogue with external task execution. In this section, we discuss open challenges and future research directions across full-duplex speech interaction, audiovisual interaction, and agentic interaction.

\subsection{Full-Duplex Interaction Dynamics}
\label{sec:8-1}

\textbf{Fundamental Challenges in Full-Duplex Interaction.} Basic real-time interaction capabilities remain fragile in full-duplex speech models. Speech and multimodal models still struggle to distinguish brief backchannels from genuine interruptions, filter out bystander speech, and maintain stable turn-taking under acoustic or visual interference. Determining when and how to respond under these conditions remains a fundamental challenge for full-duplex interaction.

\textbf{Real-Time Calibration.} Reasoning while listening enables models to begin processing a request before the user finishes speaking, thereby reducing response latency. However, subsequent speech may change the meaning of the request or invalidate earlier reasoning. A deeper challenge thus lies in real-time cognitive calibration. Models must determine which responses, such as brief acknowledgments, can be produced immediately and which aspects of a request require further reasoning before committing to a conclusion.

\textbf{Real-Time Response.} While full-duplex speech models have achieved relatively low response latency, maintaining comparable responsiveness in full-duplex interaction with continuous audiovisual input and output remains a substantial challenge. Visual cues such as gaze can help disambiguate user intentions during overlapping speech, yet waiting for these cues may introduce additional latency. Balancing the benefits of incorporating additional perceptual information against the cost of delaying a response becomes increasingly important as audiovisual interaction scenarios grow more complex.

\textbf{Proactive Interaction.} User interruptions provide an explicit signal for the model to yield the floor. Proactive interaction, in contrast, requires real-time interaction models to decide whether and when to take the initiative based on events in the environment, the user's current conversational state, and changes in task status. Making such decisions remains particularly challenging across speech, multimodal, and agentic interaction. The ability to take appropriate initiative is a defining aspect of interactive intelligence and a key determinant of interaction quality.

\subsection{Naturalness and Audiovisual Expression}
\label{sec:8-2}

\textbf{Naturalness and Expressive Control.} Speech naturalness and visual realism are essential to the quality of full-duplex interaction. Current interaction models still struggle to provide fine-grained control over speaking rate, prosody, emotion, and turn-taking style, and to maintain consistent expressive behavior over extended interactions. In human conversation, vocal intonation, facial expressions, gaze, and gestures jointly convey a speaker's intentions and level of understanding. Achieving similar naturalness in interaction models requires temporal and semantic coherence across linguistic content, vocal delivery, and nonverbal behavior.

\textbf{Audiovisual Expression.} Maintaining such coherence becomes more challenging when models must adapt their behavior in real time. For example, when interrupted, an assistant should stop speaking promptly while bringing its facial movements and gestures to a natural close. While listening, it should provide appropriate nonverbal feedback. These expressive cues can help users recognize misunderstandings and intervene to correct them. As interactive world models advance, audiovisual generation also extends to shared virtual environments that evolve in response to user actions and instructions. Future research should explore how streaming audiovisual generation can adapt to continuous user input while preserving cross-modal coherence, and how to evaluate the naturalness and appropriateness of these adjustments.

\subsection{Agentic Interaction}
\label{sec:8-3}

\textbf{Frontend–Backend Coordination.} Agentic interaction requires models to coordinate ongoing dialogue with external task execution. Whether a frontend model invokes tools directly or delegates tasks to backend agents, both user intentions and task status may evolve during execution. For example, an assistant may acknowledge a revised instruction while a backend agent continues to act on the original request. Maintaining consistency between conversational responses and external actions becomes particularly challenging when multiple tasks proceed concurrently or earlier actions have already affected the external environment. Future interaction models should adapt pending actions to the user's latest instructions while accounting for the consequences of completed actions and the dependencies among them. Equally important is the ability to accurately communicate task progress and outcomes throughout an interaction, which is critical to the practical utility of personal agents.

\textbf{Real-Time Computer Use.} The emergence of Skydive highlights the importance of action as a core capability of real-time interaction models. Skydive can continuously listen to the user and monitor the screen while operating a shared interface, enabling natural interaction throughout task execution. Accurate computer use is a prerequisite for effective interaction in this setting. Models must correctly interpret interface elements and understand the user's intentions for greater responsiveness to translate into improved interaction quality. Another challenge lies in balancing perceptual accuracy and computational efficiency. Processing visual input at a fixed high frame rate can waste computational resources during routine operations, whereas coarse temporal sampling may cause models to miss critical changes in task status or safety-relevant events. Future models should dynamically allocate computational resources to perception and reasoning, particularly when environmental changes may influence subsequent decisions. Evaluation should also account for the time and effort users spend supervising task execution, redirecting agents, and recovering from errors.

%% file: 09-conclusion.tex
\section{Conclusion}
\label{sec:chapter-9}

This survey brings together spoken dialogue, audiovisual perception and generation, and interactive agents within a unified framework for real-time interaction. Across these settings, models must decide when to respond, when to take the initiative, and how to adapt their communication and actions as user intent evolves. Our analysis highlights the need to coordinate perception, reasoning, generation, and execution, supported by time-aligned data and benchmarks that capture how interactions unfold. Recent advances in live audiovisual understanding and interactive task execution point toward a closer form of human--AI collaboration. As humans and AI increasingly share the same visual and working environment, each can observe the other's actions and respond as tasks progress. An important next step is to enable users to move naturally between seeking guidance, delegating work, and taking back control without having to restate their goals. Ultimately, progress in interaction models should be measured by how effectively people and AI can accomplish tasks together.